\documentclass{pas}

\usepackage{multirow}
\usepackage{amsfonts}

\def\sectionautorefname{Section}

\usepackage{etoolbox}
\makeatletter
\patchcmd{\hyper@makecurrent}{%
    \ifx\Hy@param\Hy@chapterstring
        \let\Hy@param\Hy@chapapp
    \fi
}{%
    \iftoggle{inappendix}{
        \@checkappendixparam{chapter}%
        \@checkappendixparam{section}%
        \@checkappendixparam{subsection}%
        \@checkappendixparam{subsubsection}%
        \@checkappendixparam{paragraph}%
        \@checkappendixparam{subparagraph}%
    }{}%
}{}{\errmessage{failed to patch}}

\newcommand*{\@checkappendixparam}[1]{%
    \def\@checkappendixparamtmp{#1}%
    \ifx\Hy@param\@checkappendixparamtmp
        \let\Hy@param\Hy@appendixstring
    \fi
}
\makeatletter

\newtoggle{inappendix}
\togglefalse{inappendix}

\apptocmd{\appendix}{\toggletrue{inappendix}}{}{\errmessage{failed to patch}}

\begin{document}

\lefttitle{Publications of the Astronomical Society of Australia}
\righttitle{Cambridge Author}

\jnlPage{1}{4}
\jnlDoiYr{2021}
\doival{10.1017/pasa.xxxx.xx}

\articletitt{Research Paper}

\title{On-orbit commissioning of the SpIRIT-HERMES GRB monitoring campaign: data and lessons learned}

\author{\gn{Matthew} \sn{Thomas}$^{1}$}
\author{\gn{Michele} \sn{Trenti}$^{1}$}
\author{\gn{Riccardo} \sn{Campana}$^{2,3}$}
\author{\gn{Yuri} \sn{Evangelista}$^{4,5}$}
\author{\gn{Fabrizio} \sn{Fiore}$^{6}$}
\author{\gn{Robert} \sn{Mearns}$^{1}$}
\author{\gn{Miguel} \sn{Ortiz del Castillo}$^{1}$}
\author{\gn{Yijie} \sn{Tao}$^{1}$}
\author{\gn{Alejandro} \sn{Guzm{\'a}n}$^{7}$}
\author{\gn{Paul} \sn{Hedderman}$^{7}$}
\author{\gn{Jack} \sn{McRobbie}$^{1}$}
\author{\gn{Giulia} \sn{Baroni}$^{6}$}
\author{\gn{Giuseppe} \sn{Dilillo}$^{8,9}$}
\author{\gn{Wladimiro} \sn{Leone}$^{10,6,11}$}
\author{\gn{Simon} \sn{Barraclough}$^{1}$}
\author{\gn{Giuseppe} \sn{Bertuccio}$^{12}$}
\author{\gn{Luciano} \sn{Burderi}$^{10}$}
\author{\gn{Sarah} \sn{Caddy}$^{1}$}
\author{\gn{Francesco} \sn{Ceraudo}$^{4,5}$}
\author{\gn{Airlie} \sn{Chapman}$^{13}$}
\author{\gn{Marco} \sn{Citossi}$^{6}$}
\author{\gn{Giovanni} \sn{Della Casa}$^{4,5}$}
\author{\gn{Tiziana} \sn{Di Salvo}$^{11}$}
\author{\gn{Tommaso} \sn{Fagotto}$^{14,6}$}
\author{\gn{Marco} \sn{Feroci}$^{4,5}$}
\author{\gn{Mauro} \sn{Fiorini}$^{15}$}
\author{\gn{Massimo} \sn{Gandola}$^{12,16}$}
\author{\gn{Marco} \sn{Grassi}$^{17}$}
\author{\gn{Omar} \sn{Hammad}$^{16,18}$}
\author{\gn{Sifan} \sn{Huang}$^{1}$}
\author{\gn{Piero} \sn{Malcovati}$^{17}$}
\author{\gn{Ezequiel} \sn{J. Marchesini}$^{2}$}
\author{\gn{Filippo} \sn{Mele}$^{12,4}$}
\author{\gn{Guifr\'{e}} \sn{Molera Calv\'{e}s}$^{19}$}
\author{\gn{David} \sn{Novel}$^{16,18}$}
\author{\gn{Andr{\'a}s} \sn{P{\'a}l}$^{20}$}
\author{\gn{Giancarlo} \sn{Pepponi}$^{16,18}$}
\author{\gn{Matteo} \sn{Perri}$^{8,9}$}
\author{\gn{Antonino} \sn{Picciotto}$^{16,18}$}
\author{\gn{Simonetta} \sn{Puccetti}$^{21}$}
\author{\gn{Jakub} \sn{Ripa}$^{22}$}
\author{\gn{Andrea} \sn{Sanna}$^{10}$}
\author{\gn{Andrea} \sn{Vacchi}$^{23,24}$}
\author{\gn{Norbert} \sn{Werner}$^{22}$}
\author{\gn{Gianluigi} \sn{Zampa}$^{24}$}
\author{ \gn{Nicola} \sn{Zampa}$^{24}$}

\affil{$^{1}$School of Physics, The University of Melbourne, Parkville, VIC 3010, Australia.}
\affil{$^{2}$INAF/OAS, Via Piero Gobetti 101, Bologna, I-40129, Italy.}
\affil{$^{3}$INFN Sezione di Bologna, Viale Berti Pichat 6/2, 40127 Bologna, Italy.}
\affil{$^{4}$INAF/IAPS, Via del Fosso del Cavaliere 100, 00133 Roma, Italy.}
\affil{$^{5}$INFN Sezione di Roma Tor Vergata, Via della Ricerca Scientifica 1, 00133 Roma, Italy.}
\affil{$^{6}$INAF/Osservatorio Astronomico di Trieste, via G. Tiepolo 11, I-34124 Trieste, Italy.}
\affil{$^{7}$Institut f\"ur Astronomie und Astrophysik T\"ubingen, Eberhard Karls Universit\"at T\"ubingen, Sand 1, 72076 T\"ubingen, Germany.}
\affil{$^{8}$Istituto Nazionale di Astrofisica – Osservatorio Astronomico di Roma, Via Frascati 33, 00078 Roma, Italy.}
\affil{$^{9}$Agenzia Spaziale Italiana – Space Science Data Center, Via del Politecnico, 00133 Roma, Italy.}
\affil{$^{10}$Universit\`a degli Studi di Cagliari, SP Monserrato–Sestu km 0.7, 09042 Monserrato, Sardinia, Italy.}
\affil{$^{11}$University of Palermo, Dipartimento di Fisica e Chimica “E. Segr\`e”, Via Archirafi subcampus., Via Archirafi 36, 90123 Palermo, Italy.}
\affil{$^{12}$Department of Electronics, Information and Bioengineering (DEIB), Politecnico di Milano, 22100 Como, Italy.}
\affil{$^{13}$Department of Mechanical Engineering, The University of Melbourne, Parkville, VIC 3010, Australia.}
\affil{$^{14}$Universit\`a degli Studi di Trieste, Trieste, Italy.}
\affil{$^{15}$Istituto Nazionale di Astrofisica – Sezione di Milano “G. Occhialini”, Via Alfonso Corti 12, I-20133 Milano, Italy.}
\affil{$^{16}$Fondazione Bruno Kessler, Via Sommarive 18, I-38123 Trento, Italy.}
\affil{$^{17}$Department of Electrical, Computer and Biomedical Engineering, University of Pavia, 27100 Pavia, Italy.}
\affil{$^{18}$TIFPA – INFN, Via Sommarive 14, I-38123 Trento, Italy.}
\affil{$^{19}$School of Natural Sciences, University of Tasmania, 7005 Hobart, Tasmania, Australia.}
\affil{$^{20}$Konkoly Observatory, Research Centre for Astronomy and Earth Sciences, Konkoly-Thege M. \'ut 15–17, 1121 Budapest, Hungary.}
\affil{$^{21}$ASI – Agenzia Spaziale Italiana, Via del Politecnico snc, 00133 Roma, Italy.}
\affil{$^{22}$Department of Theoretical Physics and Astrophysics, Faculty of Science, Masaryk University, Kotlarska 267/2, 611 37 Brno, Czech Republic.}
\affil{$^{23}$Department of Mathematics, Computer Science and Physics, University of Udine, Via delle Scienze 206, 33100 Udine, Italy.}
\affil{$^{24}$INFN – Istituto Nazionale di Fisica Nucleare, Area di Ricerca, Padriciano 99, 34149 Trieste, Italy.}

\corresp{M. Thomas, Email: matthewt3@unimelb.edu.au}

\history{(Received xx xx xxxx; revised xx xx xxxx; accepted xx xx xxxx)}

\begin{abstract}

    The current era of observational Gamma-Ray Burst (GRB) astronomy is witnessing the emergence of small form-factor nano-satellite missions as promising and relatively low-cost, all-sky high-energy transient monitors to supplement and eventually replace large flagship observatories. In this paper we present the results from the GRB monitoring campaign performed by the SpIRIT nano-satellite mission using the HERMES X-ray/gamma-ray instrument. During an $\approx 11.5$ week monitoring campaign between 14 October 2025 and 3 January 2026, the SpIRIT mission was able to perform a cumulative $\sim 185$ hours of HERMES observations, with an average on-orbit duty cycle of $\approx 16\%$ during nominal operations. This duty cycle was achieved despite software and hardware anomalies increasing the operational complexity of SpIRIT's GRB science mission. Challenges faced during the in-orbit execution of this observing campaign highlight the importance of data management considerations at all levels of mission design, including the uplink/downlink budget, internal file transfer speeds between satellite subsystems and payloads, and the overall file storage capacity on the spacecraft. While these considerations are secondary to achieving `first light' or a capability demonstration of a scientific payload, which was the key objective of the SpIRIT mission, without proper consideration these elements can greatly impact the long-term scientific performance of a small satellite mission that aims to achieve the status of `astronomical observatory'. This paper is accompanied by a dataset of $\approx 11.5$ hours of downlinked X-ray/gamma-ray ($3-2000\;$keV) background data, which provides a valuable resource to characterise the long-term performance of the HERMES instrument in orbit. The data also exhibits a number of features associated with low-energy charged particles trapped at low altitudes within Earth's magnetic field, which has value beyond astrophysics research. 
    
\end{abstract}

\maketitle

\section{Introduction} \label{sec: Introduction}

    The Space Industry Responsive Intelligent Thermal (SpIRIT) nano-satellite was a 6U ($1$U $= 1\;$`Unit'$\;= 10 \times 10 \times 10\;$cm$^3$) Australian CubeSat mission led by The University of Melbourne (Principal Investigator: Michele Trenti) in cooperation with the Italian Space Agency, launched in December 2023 into a $510\;$km polar sun-synchronous orbit. The SpIRIT mission had the broad goals of strengthening international partnerships and demonstrating the performance of new technologies in orbit \citep{Trenti_2024}. SpIRIT hosted several scientific and technological payloads, including a novel power management system for small satellite platforms \citep{castillo_2025}, an on-board edge computing platform, `Loris', based on a commercial Graphics Processing Unit customised for space applications \citep{del_Castillo_2024b,Joukhadar_2025}, a thermal management system based on a Stirling cycle cooler and deployable radiators \citep{del_Castillo_2024} and a satellite communications module designed for low latency communications with mission control \citep{Mearns_2024}. 
    
    The primary astronomy payload on board SpIRIT was the Italian High Energy Rapid Modular Ensemble of Satellites (HERMES) instrument \citep{Evangelista_2020a}, an advanced X-ray and gamma-ray detector designed to advance our understanding of gamma-ray bursts (GRBs). In the domain of GRB science, SpIRIT joined a growing ensemble of nano-satellite pathfinder missions striving towards the collective goal of a distributed-aperture infrastructure in low Earth orbit for the task of GRB localisation and multi-messenger follow-up. These missions include GRBAlpha and GRBBeta \citep{Pal_2020, Pal_2023, Ripa_2026, Dafcikova_2026} and VZLUSAT-2 \citep{Munz_2024, Ripa_2026, Dafcikova_2026} as part of the CAMELOT constellation concept \citep{Werner_2018}, BurstCube \citep{Martinez_Castellanos_2024}, the GRID pathfinder satellites \citep{Wang_2021b, Wang_2023, Wang_2024}, the HERMES Technological and Scientific pathfinder constellation \citep{Sanna_2020, Thomas_2023, Ghirlanda_2024}, EIRSAT-1 \citep{Murphy_2021}, and BlackCAT \citep{Colosimo_2024}, with a number of other mission concepts in preparation including 3U-TRANSAT for GRB triangulation \citep{Godet_2022B, Heloret_2024}, COMCUBE-S for GRB polarimetry \citep{Franel_2026}, and the SkyHopper mission concept for infrared afterglow follow-up observations \citep{Trenti_2021, Adams_2022, Thomas_2022}. Among this cohort of small form-factor detectors, the HERMES instrument is optimised for precise photon timing capabilities ($<400\;$ns photon timing uncertainty) and an extended spectral coverage towards the low-energy X-ray spectrum ($E \sim 3$ to $2000\;$keV, \citealt{Campana_2024}) to contribute to the time resolved study of the GRB prompt emission spectrum, thus representing a higher level of ambition, and operational challenges, compared to an instrument focused only on transient detection. 
    
    SpIRIT's main mission objective was the scientific demonstration of the HERMES instrument performance in orbit. SpIRIT was further envisioned to operate alongside the $6-$element HERMES Technological $+$ Scientific Pathfinder constellation for demonstration of the triangulation of GRB transients \citep{Fiore_2020}, but to date SpIRIT remains the only satellite hosting an HERMES detector that has carried out a transient monitoring campaign, which is presented in this paper.

    The HERMES instrument on board SpIRIT achieved first light on January 16th, 2024 \citep{Fiore_2025b}, after which followed a series of early commissioning and calibration operations to validate the health of the instrument \citep{Baroni_2026}. In December 2024 SpIRIT began attempting observations of the Crab nebula to demonstrate the photon timing capabilities of the payload. Following the successful execution of these observations in April 2025 (see \citealt{Leone_2026} for the results and data analysis), the SpIRIT mission shifted its operational focus to implementing a high cadence GRB monitoring campaign with the HERMES instrument to demonstrate its use as a GRB monitor. 
    
    As expected in a technology demonstration mission with essentially all subsystems lacking flight heritage, SpIRIT experienced various anomalies that, while non critical, complicated the execution of an extended transient monitoring campaign. This is a typical challenge faced by nano-satellite missions once they reach orbit. The constrained budgets, the rapid development timescales, and the waiving of strict reliability checks all contribute to a high likelihood of failure for CubeSat missions. For context, during the years $2000-2018$ approximately $25\%$ of CubeSat missions experienced total mission loss, with a further $\sim 10\%$ achieving only partial success due to the failure of one or more non-critical on board payloads \citep{Guo_2014, Villela_2019, Jacklin_2019, Foo_2025}. These statistics highlight the need for operational flexibility in designing and executing nano-satellite operations to ensure that the key goals of the mission can be accomplished in such a failure-prone environment.

    This paper presents the development and results from the SpIRIT-HERMES GRB monitoring campaign and discusses lessons learned for use of nano-satellites as space telescopes. \autoref{sec: SpIRIT nano-satellite} describes the design of the SpIRIT nano-satellite platform, and \autoref{sec: SpIRIT HERMES Instrument and Data} details the relevant aspects of the HERMES instrument and data products. \autoref{sec: SpIRIT Operations} provides an overview of the SpIRIT mission operations infrastructure and discusses the challenges faced during the delivery of a GRB monitoring campaign. \autoref{sec: Designing the GRB Monitoring Campaign} provides an overview of the GRB search campaign design, describing the mitigation strategy for each of these challenges and how this impacted the mission's targeted duty cycle of observations. \autoref{sec: Results} presents the results from the $\approx 11.5$ week observing campaign performed by the mission, which ran between 14 October 2025 and 3 January 2026, highlighting the success of the robust mission architecture and providing a brief overview of the key discoveries of the mission. \autoref{sec: Future prospects Loris edge processing} outlines the potential of SpIRIT's Loris payload to facilitate SpIRIT's GRB observing campaign, and discusses the next steps in developing this technology into a flexible edge computing platform for the in-orbit processing of astronomical data. Finally, we present our conclusions in \autoref{sec: Conclusion}, where we highlight the key takeaways for delivering a high-cadence GRB monitoring campaign on board a resource-constrained nano-satellite mission. Additional details on SpIRIT operational procedures and encountered anomalies, data cleaning and supporting calculations are included in the appendices.
    
\section{The SpIRIT nano-satellite} \label{sec: SpIRIT nano-satellite}

    The SpIRIT 6U nano-satellite was designed primarily as a robust technology demonstrator mission, hosting a number of novel payloads on their first flight in orbit. These included the HERMES instrument (discussed in detail in \autoref{sec: SpIRIT HERMES Instrument and Data}), alongside:
    
    \begin{itemize}
    
        \item The Themis active cooling system \citep{del_Castillo_2024}, intended to thermally manage (both actively and passively) the HERMES instrument to maintain a temperature of $\approx -15^{\circ}\,\mathrm{C}$ to reduce background noise in the instrument and minimise the effects of radiation damage to the detector.
        \item The \textit{Loris} imaging and edge-computing platform \citep{del_Castillo_2024b, Joukhadar_2025}, which was primarily intended to service SpIRIT's suite of visible cameras and perform AI-on-the-edge operations, while also serving as a general-purpose Python computing environment for on-board data processing and reduction activities. The applications of this payload to SpIRIT's GRB science mission are discussed in \autoref{sec: Future prospects Loris edge processing}.
        \item The Mercury payload \citep{Mearns_2024}, designed to provide Global Navigation Satellite Systems timing information (GNSS; also referred to as Global Positioning System, `GPS', timing) to the HERMES instrument, as well as supporting low-latency communications with the ground via the Iridium telecommunications network. Due to a number of in-flight anomalies, discussed in \autoref{sec: GPS Timing}, GNSS timing information could not be consistently provided to HERMES for the duration of the observing campaign.
        \item A commercial S-band radio for high throughput data downlink, and an experimental propulsion system.
    \end{itemize}
    
     To manage this payload suite, the Payload Management System (PMS) served as a control interface between SpIRIT's platform and all other payloads \citep{castillo_2025}, managing the diverse power needs and communications protocols of each payload into a simple and robust interface to simplify platform integration and increase the resilience of the mission to on-orbit anomalies. 
     
     The main platform computer on SpIRIT was responsible for managing power generation (via solar panels) and battery health, the Attitude Determination and Control System (ADCS), UHF radio communications and the platform file system.

    \begin{figure}
        \centering
        \includegraphics[width=0.8\linewidth]{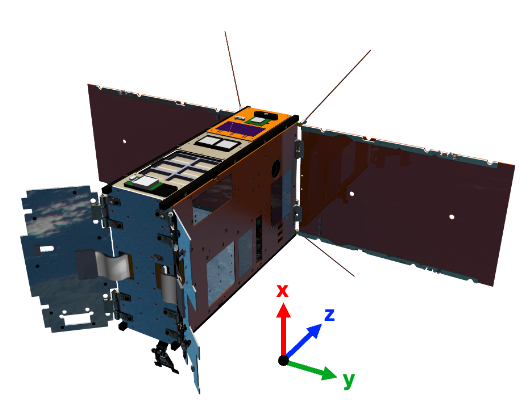}
        \caption{Diagram of the SpIRIT nano-satellite body-frame vectors. The HERMES instrument is mounted on the $+X$ face of the satellite, and the Solar panels point in the $+Z$ direction.}
        \label{fig:Spirit body frame diagram}
    \end{figure}
        
\section{SpIRIT-HERMES: Instrument Overview and Data Format} \label{sec: SpIRIT HERMES Instrument and Data}

    The HERMES payload is an innovative and compact ($\sim1$U, $1.6\;$kg mass) X-ray/gamma-ray spectrometer sensitive from $\sim 3$ to $2000\;$keV and capable of sub-microsecond photon timing precision ($<400\;$ns). The payload adopts a \textit{siswich} (`silicon sandwich') architecture, in which Silicon Drift Detectors (SDDs) served to both directly detect X-rays while simultaneously monitoring scintillator crystals for optical photons produced by gamma-ray interactions with the crystal \citep{Evangelista_2020a, Evangelista_2024}. Charge pulses from the SDDs are readout by a custom-designed Application Specific Integrated Circuit (ASIC) named LYRA, which performs fast signal processing using an innovative, radiation-hardened low-power and low-noise distributed multi-chip architecture \citep{Gandola_2019, Grassi_2020, Gandola_2021, Ceraudo_2022}. 
    
    Nominally, the HERMES instrument consists of four identical quadrants which sum to yield a peak on-axis effective area of $\sim 50\;$cm$^2$ across its full energy range, with a dependence on burst energy and off-axis angle discussed in \citet{Campana_2020, Campana_2022, Campana_2024}. HERMES contains two switchable SD cards for data storage, which are used to store scientific data products as well as relevant logs and configuration files for payload operations. Due to a fault in one quadrant that occurred prior to the delivery of the instrument to Australia, the payload on board SpIRIT operated with only three active quadrants, reducing its effective area by 25\%. The effective specifications for the HERMES instrument on SpIRIT are presented in \autoref{tab: HERMES Instrument Specs}.
    
    The HERMES instrument on board SpIRIT represents the first time the payload has been tested in orbit, and the reader is directed to \citet{Fiore_2025b, Leone_2026, Baroni_2026} for the commissioning and early calibration operations of the instrument. Further details about HERMES payload operations on board SpIRIT are discussed in depth in \autoref{sec: HERMES Operations}.

    \begin{table}
        \centering
        \begin{tabular}{c|c}
            Parameter & Value \\
            \hline \hline
            Effective area (X-mode) & $32.9\;$cm$^2$ \\
            Effective area (S-mode) & $27.6\;$cm$^2$ \\
            Lower energy threshold & $2.1\;$keV \\
            Energy resolution X-mode ($5.9\;$keV) & $390 \pm 4\;$eV \\
            Energy resolution S-mode ($662\;$keV) & $4.86\% \pm 0.02\%$ \\
        \end{tabular}
        \caption{Specifications for the HERMES instrument which flew on board the SpIRIT nano-satellite. Payload performance values measured at $0^\circ$C during ground calibration campaigns. Table modified from \citet{Dilillo_2024}.}
        \label{tab: HERMES Instrument Specs}
    \end{table}

    \subsection{Scientific Ratemeter (SRA) Data} \label{sec: SRA data format}
    
        Each time the HERMES instrument finishes an observation it creates a Scientific Ratemeter (SRA) file, containing light curves of the entire observation recorded by each of the four detector quadrants (with only three quadrants containing meaningful data on SpIRIT) binned into $100\;$ms time bins and split across three nominal energy bands (Low: $3-10\;$keV; Mid: $10-100\;$keV; High: $100-2000\;$keV) based on an on-ground calibration applied on board using a look-up table implemented in the HERMES instrument firmware \citep{Dilillo_2024}. 

        SRA files are named with their GPS second of acquisition (encoded as an 8-character hexadecimal number; see \autoref{tab: SRA Table}). On SpIRIT however, due to issues with on-board epoch setting and GPS timing, the reported HERMES filenames are not aligned with UTC time. Instead, the true start time of each observation should be read from \autoref{tab: SRA Table}, which determines the absolute start time of each observation from payload telemetry logs (when available). The timing uncertainty involved in this process and the challenges in setting the date on HERMES are discussed further in \autoref{sec: GPS Timing}.
        
    \subsection{Photon List (PHR / PHF / CAL) Data} \label{sec: photon lists}
    
        During observations, the HERMES instrument produces one Raw Photon List (PHR) and Filtered Photon List (PHF) file every second, which contain the arrival time and energy of each individual photon alongside additional detector-specific metadata (e.g., detector quadrant). Specifically, PHR files encode the full band photon lists, while PHF are filtered to a configurable energy range by applying the same configurable on-board look-up table used to separate SRA data into three energy bands \citep{Dilillo_2024}.
        
        As with SRA files, each photon list file is named with the GPS second of its acquisition (expressed as an 8-character hexadecimal number), and a new file is created at the rising edge of a new second. Since they encode time-variable data, the size of photon list files is variable and depends only on the total number of counts recorded during that second. 

        The instrument can alternatively be set into Calibration (CAL) mode, producing only raw photon list files (named CAL files) at a rate of one file per second without producing an SRA file. This was the mode used for the Crab pulsar observations \citep{Leone_2026}, but was not used for the GRB monitoring campaign and so will not be discussed further here.
    
\section{SpIRIT Operations} \label{sec: SpIRIT Operations}

    All science operations on board SpIRIT were developed, tested and executed by the SpIRIT Mission Operations Centre (MOC) at the University of Melbourne, Australia, with HERMES payload operations developed and commissioned in collaboration with the research teams from the Istituto Nazionale di Astrofisica (INAF) and the University of T{\"u}bingen. Science operations were executed via a script-based programming language, with operation scripts (and any supporting configuration files) being uploaded to the spacecraft in advance of a given operation and scheduled for execution at a specific time. Due to the restricted uplink bandwidth of the UHF link (\autoref{sec: Ground Segment}), SpIRIT operations were scheduled 48 hours in advance to allow sufficient time to uplink the required files. In an effort to minimise pressure on the UHF link budget, most operation scripts were designed to accept small timestamped configuration files to encode variable behaviour into the execution of each operation without requiring a unique script for each individual operation. Despite its flexibility, SpIRIT's scripting engine had access to a finite amount of program memory, requiring significant optimisations for complex HERMES telecommanding sequences and often requiring operations to be split across multiple scripts in order to run successfully.
        
    \begin{figure*}
        \centering
        \includegraphics[width=\linewidth]{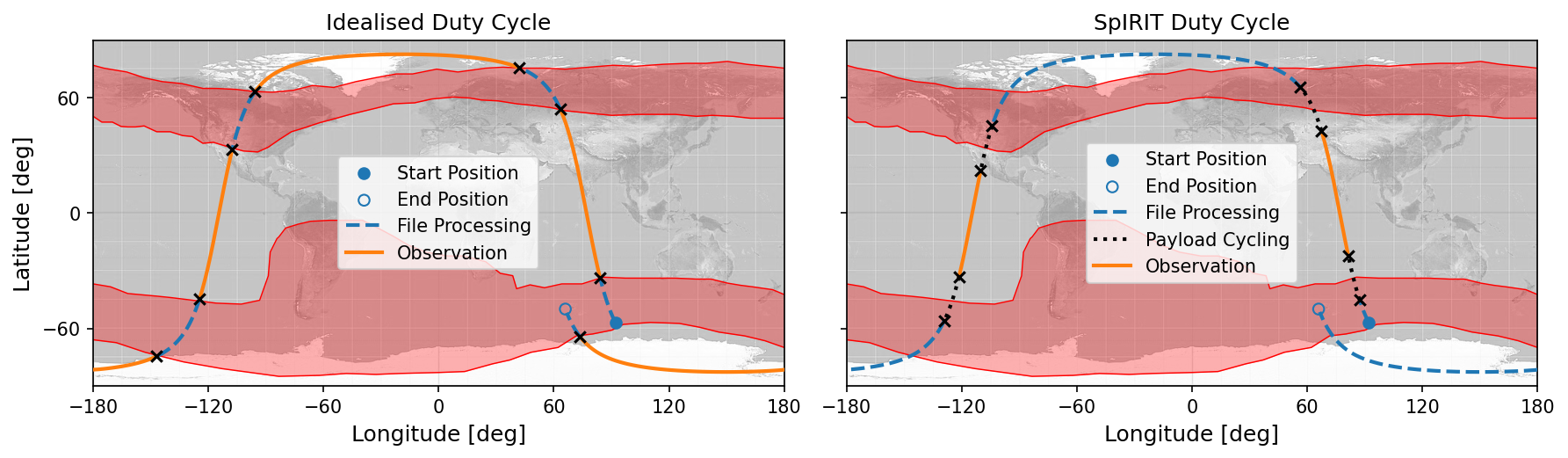}
        \caption{Comparison of SpIRIT's `ideal' usage as a GRB monitor (\textit{left}), where it can observe whenever it is outside the electron belts, against a realistic duty cycle (\textit{right}) which incorporates the HERMES state machine transition times and file offloading operation considerations. \textit{Red shaded region}: electron belt contours used for operations planning denoting the boundary of the electron belts and South Atlantic Anomaly.}
        \label{fig:Graphical Duty Cycle}
    \end{figure*}
    
    \subsection{Ground Segment} \label{sec: Ground Segment}

        The primary means of downlinking data from SpIRIT was a UHF ground station in Peterborough, South Australia ($32.964132\;S$, $138.848453\;E$), which was capable of file uplink and downlink operations as the spacecraft passed overhead. These file transfers were scheduled using a priority queue which would commence automatically during ground station passes, with the option of human intervention for emergency transfers or changes to the queue. This UHF link was primarily designed to support the overall platform health monitoring and telecommand activities, and so science data throughput was limited to approximately $150\;$kB downlink / $30\;$kB uplink per day. 
        
        SpIRIT also carried an S-band radio payload designed for high throughput data downlink operations, but the commissioning of this payload was delayed by several emergent platform anomalies (discussed in \autoref{sec: On-orbit performance}). As a result, no S-band transmissions were used for the HERMES observing campaign presented in this work.

    \subsection{On-orbit performance} \label{sec: On-orbit performance}

        Science operations on SpIRIT had to be revised in response to software and hardware anomalies which emerged following the launch of the satellite. Additionally, the mission's rapid timeline to launch resulted in reduced time for end-to-end testing of key science operations scripts, payloads and capabilities. These time pressures meant that several key functions were tested for the first time in orbit, and all aspects of the GRB monitoring framework were developed and commissioned while in orbit. The following section provides a brief outline for each of these anomalies and mitigation strategies employed. Each issue is discussed in detail in Appendices \ref{sec: PMS Upsets} to \ref{sec: file management}. 

        \begin{itemize}
            \item \textbf{PMS Upsets} (\autoref{sec: PMS Upsets}): frequent, unpredictable reboots of the SpIRIT PMS ($\approx 1$ every 6 minutes) which cut power to all on-board payloads. Each upset required an emergency shutdown of HERMES before attempting to return to OBS mode, resulting in the loss of $\approx 200\;$s of potential observing time per upset.
            
            \item \textbf{Pointing strategy} (\autoref{sec: Platform Dipole Pointing Stability}): due to a residual magnetic dipole on the SpIRIT satellite \citep{Ruixin_2026}, the HERMES GRB campaign observations were carried out in `SUN-ROLL' pointing mode, where the satellite would orient its solar panels ($+Z$ direction, \autoref{fig:Spirit body frame diagram}) towards the Sun and roll freely about the $+Z$ axis to dump angular momentum into Earth's magnetic field.

            \item \textbf{GPS Timing} (\autoref{sec: GPS Timing}): The Mercury payload, designed to deliver accurate GPS timing information to HERMES, was not fully commissioned by the time of the observing campaign, resulting in inaccurate timestamps for all SRA files. Instead, the timing of each observation is inferred from payload telemetry (when available), carrying an absolute uncertainty in each observation start time of $\pm 2\;$s. When telemetry is unavailable, the uncertainty is $\pm 255\;$s. The start time of each downlinked observation is presented in \autoref{tab: SRA Table}.
            
            \item \textbf{File System Management Procedures} (\autoref{sec: Platform File System}): In December 2025 SpIRIT began experiencing anomalies associated with storing an excessive number of files on the platform. These anomalies resulted from conservative file deletion scripts, scoped for early commissioning operations, which did not scale efficiently for high-cadence operations. Mitigation involved storing all payload telemetry in datestamped folders to enable efficient deletion of data once it was more than 1 week old.

            \item \textbf{File Transfer Procedures} (\autoref{sec: file management}): SpIRIT faced a number of challenges associated with the transfer of data between different on-board subsystems. These included: a $3.5\;$kB/s data transfer rate from HERMES to the platform computer via the PMS (requiring polar transit time to be devoted to file transfer operations); anomalies and known limitations in both HERMES and the PMS software which limited the maximum duration of a single observation to $15$ minutes; the increased complexity of photon list offloading operations due to design limitations in the PMS software; and an increase in the downlink size of all HERMES science observations due to the data encoding schemes across subsystems.
        \end{itemize}

        At one point SpIRIT also experienced corruption to one of its on-board operational scripts in between operations, resulting in the unsafe operation of the HERMES instrument inside the electron belts (see \autoref{sec: A2 emergency shutdown failure}). After this event, an integrity check was implemented at the beginning of all HERMES operations scripts to ensure that all on-board software was valid and matched the expected contents of the file.
        
\section{GRB Search Campaign Design} \label{sec: Designing the GRB Monitoring Campaign}

    The HERMES data collection strategy implemented on board SpIRIT aimed to maximise the duty cycle of HERMES observations from polar low Earth orbit on SpIRIT, subject to the anomalies and constraints described in \autoref{sec: On-orbit performance}.

    The internal high voltages of the HERMES instrument make it risky to power the detector while transiting trapped particle regions, as interactions with charged particles may induce critical damage to the detector electronics. Therefore, HERMES data collection operations are conducted only during `safe windows' outside of Earth's polar electron belts and the South Atlantic Anomaly (SAA). To plan operations around these regions, SpIRIT MOC made use of the electron belt contours derived from the GRBAlpha mission \citep{Pal_2023} to serve as a rough guide for planning observations (\autoref{fig:Graphical Duty Cycle}, red shaded regions). This model for the electron belts affords the SpIRIT mission a maximum observational duty cycle of $\sim 61\%$ (estimated by averaging over three days of SpIRIT's orbit, propagated from the TLE at epoch 2025-10-15), assuming it was able to observe at all times while it was outside these regions. 
    
    Due to a combination of internal file transfer speeds (\autoref{sec: file management}), HERMES state machine cycling times, and the decision to clear the HERMES SD cards after every observation (\autoref{sec: HERMES Operations}), transits over the poles were devoted to file processing activities, and observations were only attempted while SpIRIT was passing over the equator in between the electron belts. Furthermore, the operational decision to limit the duration of any single observation to $\Delta t < 15$ minutes (\autoref{sec: HERMES Operations}) resulted in a maximum targeted observational duty cycle of $\approx 30\%$. In practice this theoretical maximum was rarely achieved; on SpIRIT, roughly one orbit per day was devoted to general payload activities (aligned with SAA transits where possible), and a $2$ hour window was regularly kept clear to allow short-notice emergency operations scheduling to address platform or payload health issues.
    
    The majority of HERMES data collection operations took place in SUN-ROLL pointing mode (defined in \autoref{sec: Platform Dipole Pointing Stability}), meaning that HERMES would have a fraction of its field of view occulted by the Earth limb (\autoref{fig:SUN-ROLL Unocculted Sky}). In this mode the platform would regularly alternate between periods of fixed pointing and controlled rotation around the spacecraft $Z$ axis. We note that this pointing strategy (required to manage the residual magnetic dipole of the satellite) impacted SpIRIT's effectiveness as a GRB monitor by reducing the fraction of the sky observed by the instrument.

    Operations to transfer data from HERMES onto the SpIRIT platform were scheduled between observing runs while SpIRIT was over the poles. Due to the decision to avoid over-populating the HERMES SD cards (\autoref{sec: HERMES Operations}), all further observations would be blocked until the photon list files could be deleted from the SD cards. After these files were erased, SRA files were transferred onto the SpIRIT platform computer and a simple file integrity check was performed to confirm the correct offloading of the data. An in-depth discussion on HERMES payload operations and file handling is presented in \autoref{app: HERMES Operations Planning and Execution}.

    As discussed in \autoref{sec: HERMES Operations}, the on-board GRB triggering algorithm was never activated on the HERMES instrument to avoid potential risks that could arise from the payload state machine architecture. The constrained downlink budget of the mission prevented SRA data from being inspected on the ground (though attempts were underway to achieve this via S-band downlink). Instead, the operations staff at SpIRIT MOC would monitor the General Coordinates Network\footnote{\url{https://gcn.nasa.gov/}} (GCN) for GRB alerts disseminated by other instruments. Every ground station pass, basic telemetry from each observation was downlinked to monitor payload health and report the times that the instrument was in OBS mode, which was used to identify SRA files which might align with other GRB alerts on the GCN. If a GRB occurred while HERMES was in OBS mode, SpIRIT's orbital position was checked to see if the burst was occulted by the Earth, and the pointing telemetry and observation data was requested for downlink if there was a possibility that the burst could have been detected. In the absence of any prospective GRBs, SRA files were either downlinked in response to a payload anomaly to evaluate the health of the payload, or otherwise retrieved intermittently as part of ongoing data collection efforts.

\section{Results} \label{sec: Results}

    \begin{figure*}
        \centering
        \includegraphics[width=0.7\linewidth]{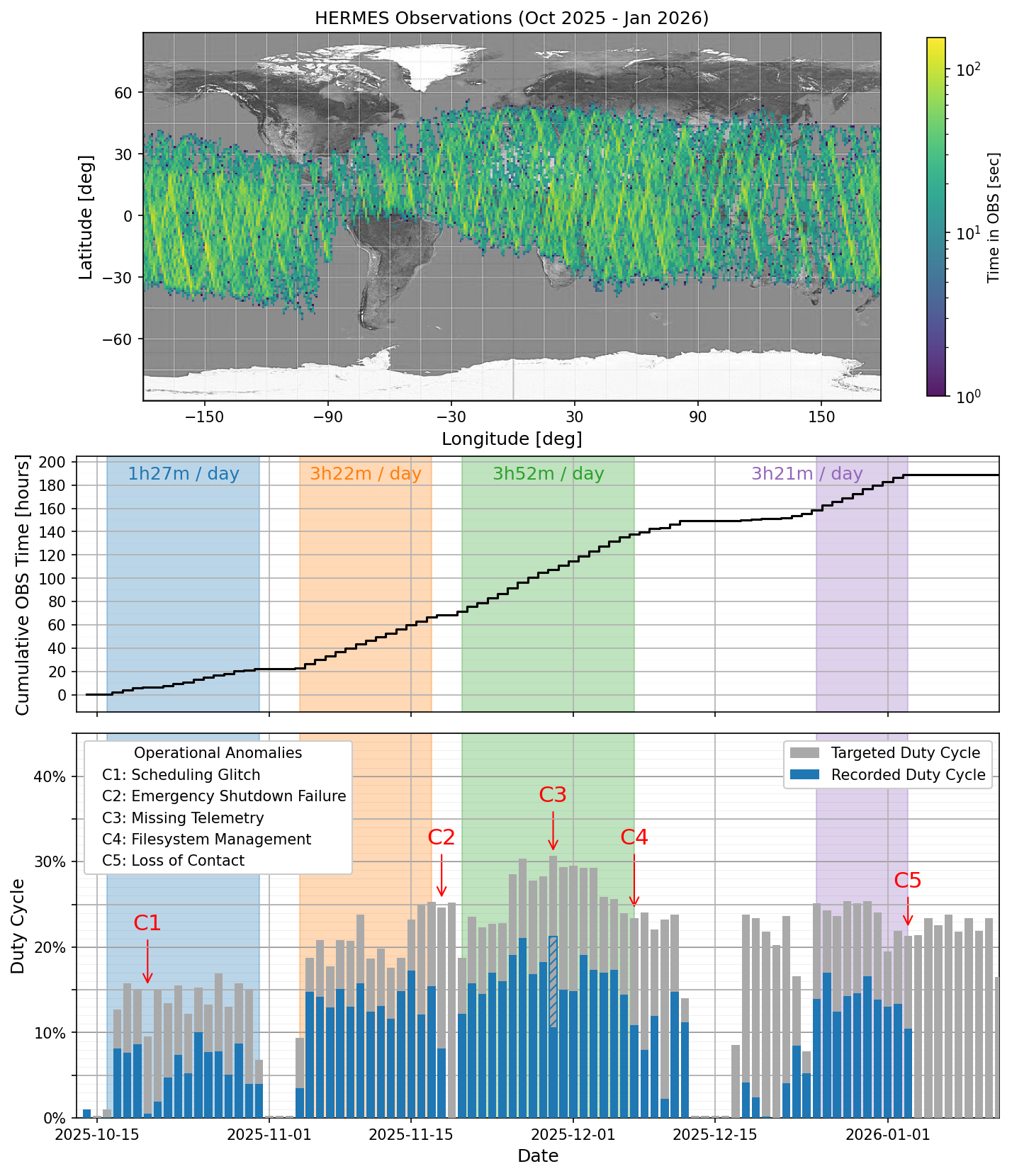}
        \caption{\textit{Top}: Time spent in OBS mode over the 11.5 week GRB monitoring campaign, projected onto the ground track of the satellite. \textit{Middle}: Cumulative time spent in OBS mode with the HERMES instrument. The shaded colours denote regions of stable operations scheduling, annotated with the average daily rate of data collection. \textit{Bottom}: Duty cycle of HERMES data collection operations (time spent in OBS as a fraction of the day) for each day of operations. The grey bars indicate the targeted duty cycle, and the blue bars denote the amount of data which was actually recorded. Red annotations in the lower figure denote interruptions and anomalies which impacted the delivery of the OBS campaign. Anomalies $C1$ to $C5$ are discussed in detail in \autoref{sec: A1 Scheduling Glitch} to \autoref{sec: A6: Loss of Contact}.}
        \label{fig:Daily Duty Cycle Cumulative OBS Duration}
    \end{figure*}

    SpIRIT commenced high-cadence HERMES observation attempts in mid-October 2025, beginning an $\sim 11.5$ week observing campaign which ran with high cadence (i.e. only minor interruptions) until January 3 2026 when contact was lost with the spacecraft. Over the duration of the campaign the instrument performed $\gtrsim 180$ hours of observations across $>2300$ individual observations, experiencing $>1600$ PMS upsets while maintaining a state of good overall health. The HERMES payload operated reliably at an average temperature of $\approx -14.5^{\circ} \pm 2.8^{\circ}\,\mathrm{C}$, and over the duration of the campaign the SpIRIT mission was able to downlink approximately $11.5$ hours of SRA data to the ground via UHF radio link. \autoref{tab: SRA Table} provides a record of all SRA files downlinked over the course of the mission; 104 files downlinked over the course of the OBS campaign (after 14 October 2025), and 13 files downlinked prior to this campaign, recorded during the instrument and campaign commissioning phases (some of which are analysed in more detail in \citealt{Baroni_2026}). All SRA light curves are available for public access and analysis upon request. Each file contains the raw and smoothed light curve data (smoothed using the procedure defined in \autoref{sec: SRA Data Filtering and Analysis and Caveats}), alongside the time that each data point was nominally observed (with uncertainty) and the latitude, longitude and height of the spacecraft at each time.
    
    Over the 11.5 week observing campaign four GCN notices were published for GRBs which occurred while HERMES was in OBS mode. Of these four;
    
    \begin{itemize}
        \item Two bursts were occulted by the Earth. One burst occurred very close to the Earth limb from SpIRIT's orbital perspective (SRA 5642557A: GRB 251114B), but the burst occurred at an incident angle $\geq 90^\circ$ from the HERMES boresight, and upon downlinking the data no transient signal was observed.
        
        \item The other two occurred on the 28th and 30th December (GRB 251228A and GRB 251230A) during a time where the mission control room was minimally staffed. The data from 28th December had been requested for downlink, and was in the downlink queue at the time that contact was lost with the platform.    
    \end{itemize}
    
    In addition to these four events, one potential GRB detection (Fermi GRB 251211548) was missed by SpIRIT MOC as it was published as a subthreshold Fermi GBM trigger\footnote{\url{https://heasarc.gsfc.nasa.gov/w3browse/fermi/fermigtrig.html} \citep{Gruber_2014, von_Kienlin_2014, Bhat_2016, von_Kienlin_2020}} (Trigger bn251211548, reliability $= 0.4627$), and at this time staff were only monitoring the GCN for GRB alerts. Regardless, the detection of this particular event by SpIRIT was likely disrupted by a PMS upset, which occurred $\sim 20\;$s before the GRB trigger time, meaning that even if HERMES was still observing at this time, the data may have been corrupted by the unexpected loss of power to the HERMES instrument.

    This number of GRB coincidence events and the lack of a positive detection is in line with theoretical expectations for the campaign duration. \citet{Ghirlanda_2024} estimates that SpIRIT should detect $84 + 8 = 92$ long $+$ short GRBs per year with a $50\%$ duty cycle of observations and while zenith-pointing the instrument, corresponding to a GRB discovery rate of $\approx 6.42 \times 10^{-3}$ GRBs hr$^{-1}$ sr$^{-1}$. This is slightly higher than the equivalent Fermi GBM discovery rate ($\sim 240$ GRBs per year with an $\sim 85\%$ observing duty cycle, observing $\approx 9\;$sr \citep{von_Kienlin_2020} $= 3.44 \times 10^{-3}$ GRBs hr$^{-1}$ sr$^{-1}$) due to the estimated increased low-energy sensitivity of HERMES compared to Fermi GBM. Assuming that approximately $33\%$ of SpIRIT's field of view is occulted by the Earth (\autoref{fig:SUN-ROLL Unocculted Sky}), yielding a sky coverage of roughly 2sr, across the $\approx 185$ hours of observations we roughly expect to observe $185\;\text{hr} \times 2\;\text{sr} \times 3.44\;(6.42) \times 10^{-3}$ GRBs hr$^{-1} = 1.4\;(2.6)$ GRBs over the entire 2025 observing campaign. These figures are in good alignment with the two unocculted concurrent GRBs which occurred during the SpIRIT campaign, and indicates a strong possibility that SpIRIT recorded a GRB without another instrument triggering and posting a notice to the GCN, highlighting the need for on-board data processing for the efficient detection of GRB transients. 

    The detailed findings from this first observing campaign with the HERMES instrument are presented below. For completeness, we include all ratemeter data collected over the course of the mission, including SRA files collected over the course of instrument commissioning throughout 2024 and 2025.
    
    \subsection{Observing Duty Cycle} \label{sec: HERMES Duty Cycle}
        
        \autoref{fig:Daily Duty Cycle Cumulative OBS Duration} presents the cumulative amount of time that HERMES spent in OBS mode over the 11.5 week observing campaign, alongside the daily duty cycle of HERMES data collection activities (targeted and achieved). Beginning with a $\sim 2$ week reduced cadence commissioning period to incrementally test different aspects of the operational framework in October 2025, the SpIRIT mission gradually increased the targeted duty cycle of HERMES operations (grey bars, \autoref{fig:Daily Duty Cycle Cumulative OBS Duration}) up to the nominal $25$-$30\%$ duty cycle allowed by the low Earth Sun-synchronous orbit and the restriction to observe outside regions of high charged particle flux (as discussed in \autoref{sec: GRB Monitoring Campaign Commissioning}). 
        
        Due to the prevalence of PMS upsets, the mission was able to achieve a $\sim 16\%$ duty cycle for HERMES data collection activities, compared to a maximum of $\sim 30$\% duty cycle under ideal conditions. PMS upsets also incurred a hidden cost on both the SpIRIT MOC staff and the mission downlink budget. The extra complexity of developing robust scripts capable of managing and recovering from PMS upsets in SpIRIT's memory-constrained scripting engine required a substantial time investment from mission operations staff, which contributed to the delayed development of photon list offloading scripts and consequently impacted the overall scientific output of the mission. PMS upsets also increased the size of the daily HERMES telemetry by a factor of $\sim 2-3$, requiring additional housekeeping to be recorded each time the payload restarted (i.e., synchronising HERMES and platform clocks, repeated logging of payload health telemetry) and increasing the number of state transitions which needed to be logged and monitored.
        
        Beyond the consistent pressure from PMS upsets, the HERMES observing campaign experienced several interruptions due to orbital anomalies and resource constraints, as annotated in \autoref{fig:Daily Duty Cycle Cumulative OBS Duration}. These anomalies are explained in detail in \autoref{app: Interruptions to observations anomalies}. Outside of these interruptions (and despite the resulting stress on the payload, since several of the anomalies resulted in the unsafe operations of the HERMES payload) the HERMES detector on SpIRIT performed remarkably well for the mission class, with good efficiency sustained over time. This observing campaign demonstrates the robust and resilient nature of the HERMES instrument, capable of sustaining nominal operations despite its harsh radiation environment in low Earth polar orbit and an operations framework which stress-tested the instrument through thousands of emergency reboots and frequent state cycling beyond the initially expected concept of operations. All these elements are very useful for future missions, providing both reassurance on the hardware design and invaluable lessons learned on the operational framework needed for an astronomical space observatory that aims to carry out high-cadence observations. 

    \subsection{SRA Ratemeter Dataset} \label{sec: ratemeter dataset}

\begin{figure*}
            \centering
            \includegraphics[width=0.9\linewidth]{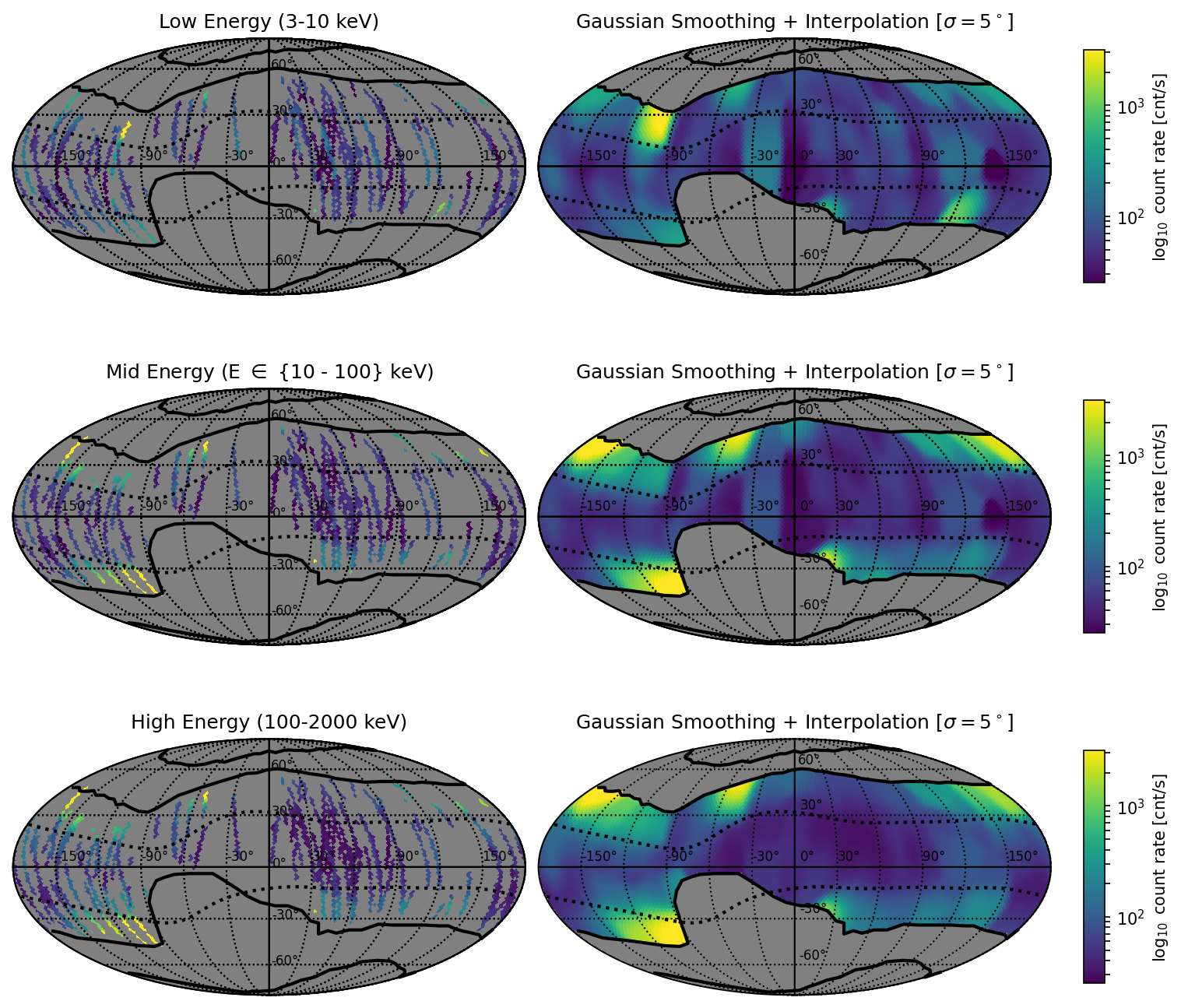}
            \caption{Particle background, extra-galactic X-ray, and secondary (albedo) X-ray background radiation and integrated galactic discrete-source and diffuse emission as measured in three energy bands of the HERMES detector on board SpIRIT (Low: $3-10$ keV, Mid: $10 - 100$ keV, and High: $100-2000$ keV). These count rates are interpolated from sparse SRA ratemeter data using a Gaussian-weighted interpolation and smoothing method. The left column shows the raw data collected from each observation, and the right column presents the results of the interpolation. The \textit{dotted black lines} in the right column denote lines of constant geomagnetic latitude, $lat_M = \pm 25^\circ$ (calculated at an altitude of $425\;$km, the approximate altitude of SpIRIT in late 2025), and the \textit{solid black lines} denote the electron belt contours derived from GRBAlpha data. All maps employ an equal-area Mollweide geographical projection, and the graticules represent lines of latitude and longitude on Earth.}
            \label{fig:Interpolated Background Maps}
        \end{figure*}

        Over the lifetime of the SpIRIT mission a total of $117$ SRA ratemeter files were downlinked from the satellite, containing approximately $11.5$ hours of on-orbit background data across three energy bands between $3-2000\;$keV. The left column of \autoref{fig:Interpolated Background Maps} shows the count rate and location of each of these observations mapped onto the ground track of the satellite. The solid black lines on this figure denotes the approximate boundaries of the electron belts and SAA derived using data from the GRBAlpha mission. 

        \begin{figure}
            \centering
            \includegraphics[width=\linewidth]{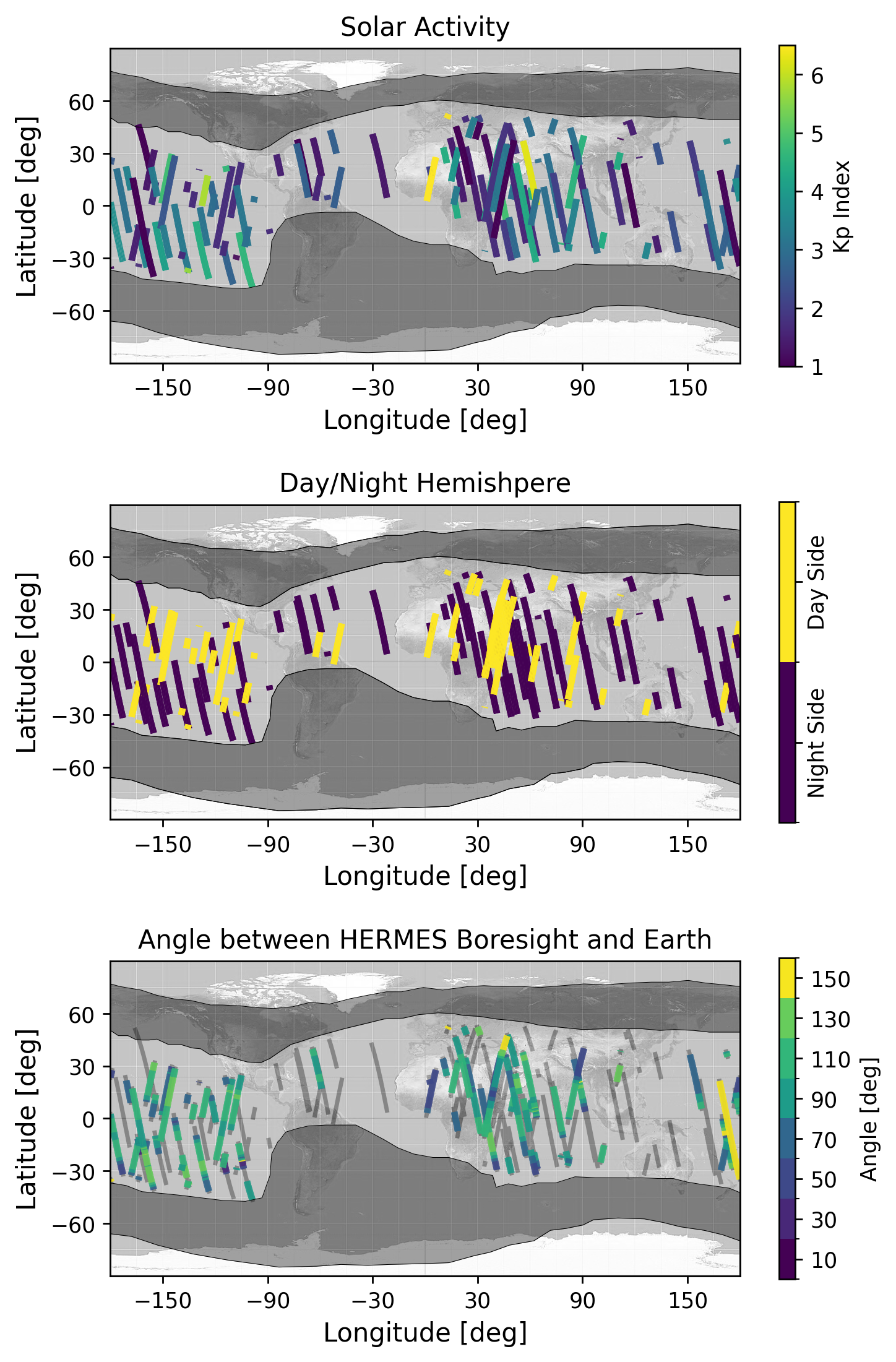}
            \caption{The ground track of the SpIRIT satellite against planetary K index, $K_p$ (\textit{upper}); satellite illumination status (\textit{middle}); and the angle between the HERMES boresight and the centre of Earth (\textit{lower}). Dark shaded regions denote the location of the electron belts and SAA as derived from the GRBAlpha mission. Grey lines in the bottom panel denote regions where attitude data is unavailable.}
            \label{fig:belt parameter examination}
        \end{figure}

        In order to interpolate our SRA data to un-sampled regions of the sky, we employ a Gaussian-weighted interpolation and smoothing scheme: for all $(lat, lon)$ coordinates (including points where data is available), its value was computed using the Gaussian-weighted average of all data points:

        \begin{equation}
            F(lat, lon) = \frac{ \sum_i w_i F_i}{\sum_i{w_i}},
        \end{equation}

        where points $i$ denote all recorded SRA data points, $F_i$ is the recorded count rate at data point $i$, and $w_i$ is the location-dependent Gaussian weight of point $i$:
        
        \begin{equation}
            w_i = e ^{-0.5 (\theta / 5^\circ)^2}
        \end{equation}

        where $\theta$ is the angular separation between $(lat, lon)$ and the recorded data point $i$. Here the weights are computed with a standard deviation of $5^\circ$. The results from this final smoothing and interpolation procedure are presented in the right hand column of \autoref{fig:Interpolated Background Maps}. 

        We find that the results from the observing campaign are broadly consistent with the ten observations performed in $2024$ \citep{Baroni_2026}, with the detector recording an average background count rate on the order of $\mathcal{O}\sim 1-2\;$cnt s$^{-1}$ cm$^{-2}$ in all three energy bands when it is far from the electron belts (under the approximation that each energy band has an effective area of $30\;$cm$^2$). We note that the apparent increase in count rate at $lon = -30^\circ$ and $120^\circ$ are influenced by low spatial sampling around those regions, leading to the smoothed data being dominated by a small number of data points.
        
        The background rate maps presented in \autoref{fig:Interpolated Background Maps} show potential indications of enhanced charged particle contamination extending to lower absolute geomagnetic latitudes than expected from the adopted electron belt contours derived from the GRBAlpha mission. The magnitude of this difference ($\approx 15^\circ$ in latitude) is much greater than GRBAlpha's recorded variations in the size of the electron belts as a function of Solar activity \citep{Munz_2024}, but the regions at which SpIRIT observes a substantial increase in background counts aligns closely with lines of $\pm 25^\circ$ in geomagnetic latitude (dotted black line, \autoref{fig:Interpolated Background Maps}, calculated using the dipole approximation for Earth's magnetic field at an altitude of $425\;$km). This is evidence that these observations are indeed associated with charged particles interacting with Earth's magnetic field. These boundaries enclose several observations where SpIRIT's Mid and High energy count rate increases substantially while the Low energy band increases less rapidly, as well as two observations where the counts in the Low energy band greatly exceed those in the Mid and High channels by a factor of $\sim 10\times$ (at $lat, lon \approx \{ (30^\circ, -100^\circ), (-30^\circ, 140^\circ) \}$).

        To investigate the origin of these anomalous observations, we examine three potential influencing factors: solar activity, whether SpIRIT was illuminated by Sunlight or in eclipse, and the orientation of the HERMES instrument. \autoref{fig:belt parameter examination} presents each of these variables as a function of satellite ground track for all downlinked SRA data.
        
        To track Solar activity we make use of the planetary K index, $K_p$, calculated at the time of each observation using data from GFZ German Research Centre for Geosciences \citep{Matzka_2021}. From \autoref{fig:belt parameter examination} we observe no obvious correlation with $K_p$ index, with increased count rates being recorded at both very low and very high values of geomagnetic activity. 
        
        Similarly, we see no substantial variations in the onset latitude of the belts when SpIRIT is on the day side of the Earth compared to the night side.

        We also examine the angle between the HERMES boresight and the Earth, to see whether there is some clear link between the orientation of the HERMES instrument and the increased count rate. As expected from the SUN-ROLL strategy, HERMES is usually oriented at an angle of $\sim 90^\circ \pm 30^\circ$ from the Earth, and is rarely pointing its detector at angles $\gtrsim 150^\circ$ (purely Zenith pointing, towards space). In comparison, GRBAlpha had no active attitude control and so its data represent a more uniform sampling over all spatial directions. As such, SpIRIT may be preferentially sampling a trapped charged particle population moving within Earth's magnetic field, instead of directly sampling particles originating from space or the Sun.

        One final possible contributor to these anomalous observations is the difference in orbital altitude between the two spacecraft. The GRBAlpha orbital background data published in \citet{Munz_2024} was recorded in late 2023 / early 2024, when GRBAlpha was at an orbital altitude of $\sim 550\;$km, whereas SpIRIT was at $\approx 425\;$km altitude in the final months of $2025$. This difference in orbital altitude could be indicative of the fact that the two instruments may be sampling different populations of trapped particles at different depths in Earth's magnetic field. 
        
        The sparse spatial and temporal sampling of the SpIRIT dataset prevent any robust inferences to be drawn about this conclusion, however we highlight this as a potentially interesting area for future study on the energetic particle background environment at low altitudes below $\sim 450\;$km. 

    \subsection{`False Alarm' burst} \label{sec: trapped particle non-detection false alarm}

\begin{figure}
            \centering
            \includegraphics[width=\linewidth]{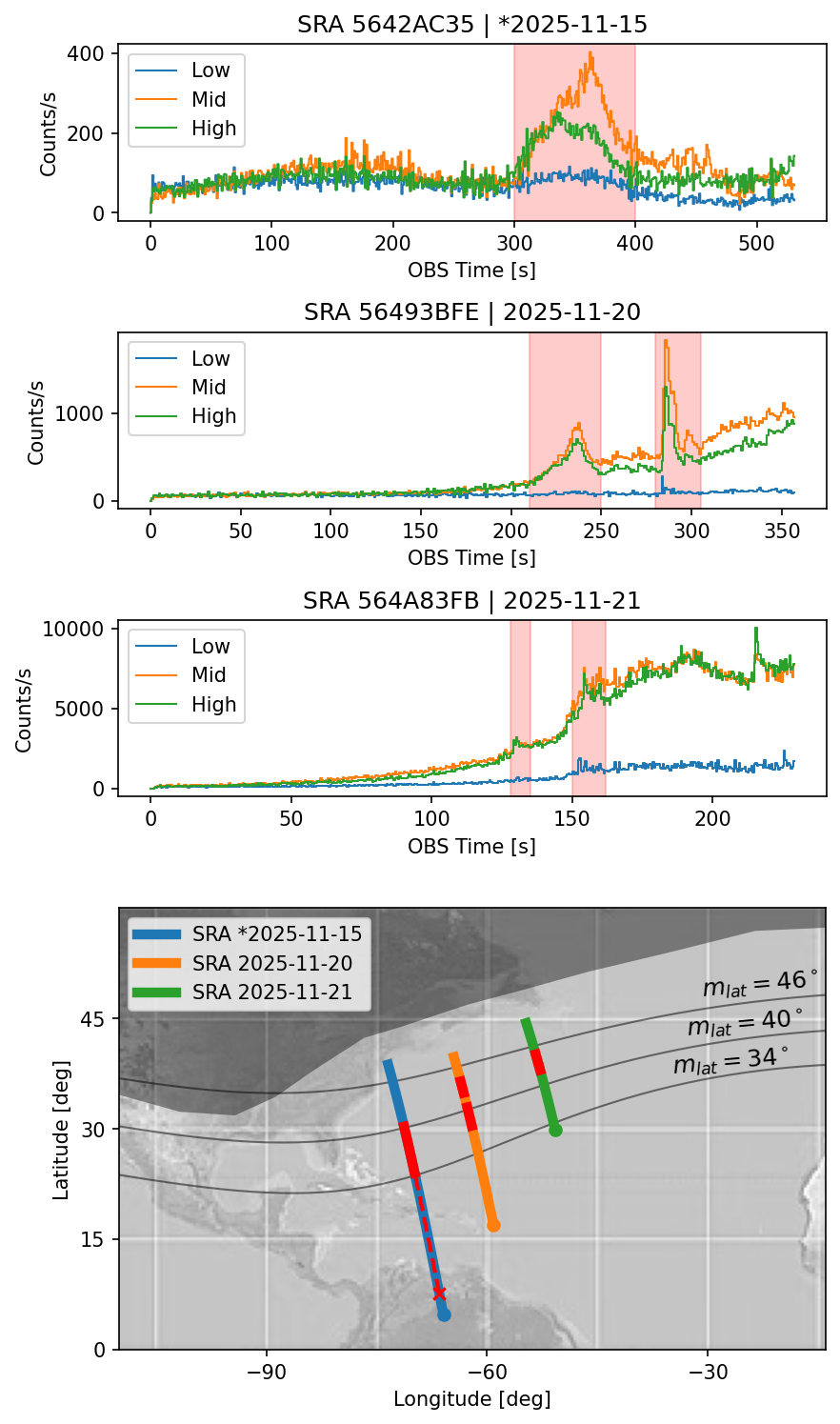}
            \caption{Comparison of three SRA observations recorded on the 15th, 20th and 21st November 2025, each of which show evidence for a transient signal as SpIRIT approached the electron belts. The red shaded regions on each of the light curves are represented as red lines on the satellite ground track (bottom panel). The dashed red line denotes the timing uncertainty on SRA 5642AC35, as the telemetry file was not available for this burst, and the observation has an asymmetric timing uncertainty of ($+0/-255\;$s), bounded above by the operational electron belt entry time. The solid black lines in the bottom panel denote lines of equal magnetic latitude (annotated), and the dark shaded region denotes the electron belt model from GRBAlpha.}
            \label{fig:False Alarm Comparison Plot}
        \end{figure}

        As part of an ongoing instrument health monitoring campaign, SpIRIT MOC downlinked SRA 56493BFE, an observation from November 20, 2025, which contained a multi-peak transient feature similar to the signal from a GRB (middle panel, \autoref{fig:False Alarm Comparison Plot}). While the transient signal exhibited the fast-rise, exponential decay behaviour typical to GRB light curves, the lack of counts in the Low energy band made it very unlikely that the source was indeed of cosmic origin, as long GRB spectra typically show significant emission at $E \lesssim 10$ keV (e.g., \citealt{Piran_2005, Kumar_2015}). Fermi GBM was not recording data at the time of this event, and no other instruments reported the detection of a transient signal via the GCN at this time.

        One potential explanation for this transient signal is that it was caused by trapped charged particles in Earth's magnetic field, potentially deposited by a coronal mass ejection associated with the intense Solar flare recorded on November 11, 2025 \citep{Sigismondi_2025}. To investigate this hypothesis, additional observations were downlinked from similar spatial locations recorded around the time of the event of interest (from the 15th and 21st of November). In the latter of these observations (third panel, \autoref{fig:False Alarm Comparison Plot}) we see a very similar, albeit weaker, multi-peaked transient signal appearing as SpIRIT begins to enter the electron belts (inferred from the increasing background rate measurements). Observations which took place further West over the mainland U.S.A. were also examined, but no transient features or evidence of the electron belts were observed. 

        We note that the properties of the transient signal are not consistent between each observation. The ratio between the Mid and High energy counts appears to be approximately $2:1$ in 2025-11-15 and 2025-11-20, but reduces to $\sim 1:1$ on 2025-11-21. 2025-11-20 appears to show the strongest peaks, exceeding $\gtrsim 1000\;$cnt s$^{-1}$ in the Mid energy band, whereas both other observations appear to peak at $\sim 400-500\;$cnt s$^{-1}$. Finally, the bottom panel of \autoref{fig:False Alarm Comparison Plot} shows the ground track of each observation alongside lines of equal magnetic latitude. We observe that the transient features do not present at a consistent magnetic latitude, but instead appear to drift towards higher magnetic latitudes as SpIRIT moves East over the SAA. In the absence of an independent detection, we conclude that these transient signals are most likely associated with trapped charged particles in Earth's magnetic field, and leave further analysis for a future work. 

    \subsection{Short-Duration Transient Search}\label{sec:Short-Duration Transient Search}

        While there are no obvious long GRBs observable in the downlinked SRA dataset, the possibility remains that there is a short GRB transient signal contained entirely within a one/two consecutive $100\;$ms time bins of the data. Due to the prevalence of noise spikes in the detector (see discussion in \autoref{sec: SRA Data Filtering and Analysis and Caveats}) and the challenges in estimating a false-alarm probability for concurrent noise spikes due to correlations between detector quadrants (\autoref{sec: Correlated Noise Spikes}), here we manually investigate the six SRA files which feature spikes in $n \geq 6$ out of $9$ Quadrant/Energy band ($Q/E$) light curves. These events are listed in \autoref{tab:Large Concurrency Events}, and consist of four $n = 6$ events, one $n = 7$ event, and one $n = 8$ event.  
        
        From a visual inspection we can manually rule out all $n = 6$ events as likely instrumental artefacts, as they spike in all energy bands but each exclude one detector quadrant entirely.

        \begin{table}[]
            \centering
            \caption{Six observations which show $n \geq 6$ $Q/E$ light curves spiking concurrently. $n_c$ denotes the number of concurrent spikes for that particular observation, and the spiking channels are separated by channel (Low, Mid, High) and by Quadrant (B, C, D). An `X' in a given cell denotes that a spike was recorded in that specific light curve at the time of the concurrent spike event. }
            \begin{tabular}{c|c|ccc|ccc|ccc}
             Observation&&&Low&&&Mid&&&High& \\
               &$n_c$&B&C&D&B&C&D&B&C&D\\
               \hline       
               SRA 561E144E & 8 & X & X & X & X & X & X &   & X & X \\
               SRA 56493BFE & 6 &   & X & X &   & X & X &   & X & X \\
               SRA 5662C0FB & 6 & X &   & X & X &   & X & X &   & X \\
               SRA 56665FFB & 7 & X & X & X &   &   & X & X & X & X \\
               SRA 566672FF & 6 & X & X &   & X & X &   & X & X &   \\
               SRA 56669EFF & 6 &   & X & X &   & X & X &   & X & X \\
               \hline
            \end{tabular}
            \label{tab:Large Concurrency Events}
        \end{table}
        
\begin{figure}
            \centering
            \includegraphics[width=\linewidth]{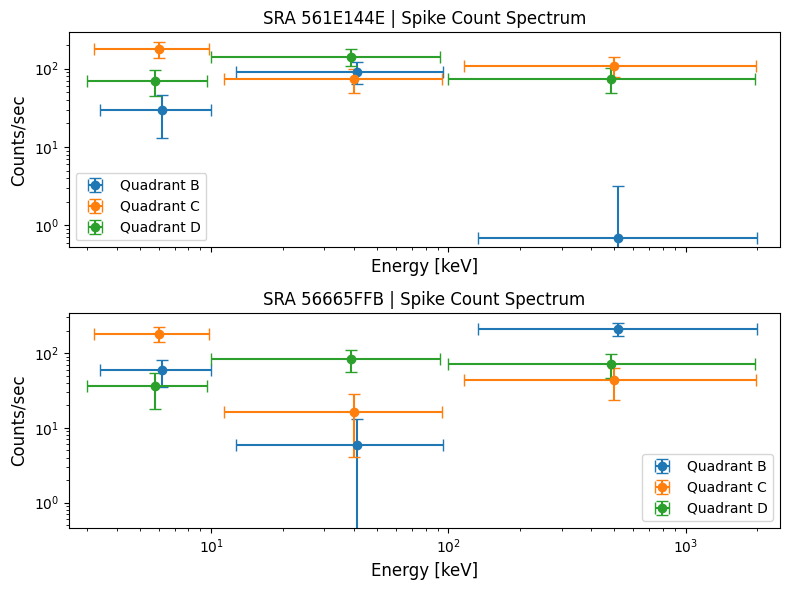}
            \caption{Count spectra of two events where $n \geq 7$ channels spiked simultaneously. The x-axis represents the nominal energy correspondence of the Low, Mid and High energy bands (with horizontal errorbars denoting the nominal bandpass), and the vertical errorbars denote the approximate $3\sigma$ variance of each data point (assuming Poisson uncertainties, $\sigma = \sqrt{\text{counts}}$). The data points within each energy band are offset slightly along the $x-$axis for data visualisation purposes.}
            \label{fig:Spike count spectra}
        \end{figure}

        For the remaining $n = 7$ and $n = 8$ events, we inspect the two light curves directly and find that the counts distributions in each energy band are inconsistent between detector quadrants (i.e., the counts observed in the Low energy bands in quadrant B and C differ by more than what is expected from purely Poisson noise, and likewise for the other energy intervals). The observed count spectra for these two events (\autoref{fig:Spike count spectra}) clearly demonstrates that the counts recorded by each quadrant within each of the Low, Mid and High energy band are inconsistent with originating from the same Poisson source. In the absence of the possibility that a detector glitch arrived on top of an astrophysical signal, it is unlikely that either of these events represents a physical signal incident on the detector. We note however that SRA 56665FFB was recorded while SpIRIT was passing over a strong thunderstorm\footnote{Meteorological conditions (surface temperature, wind speed, etc.) on 2025-12-12 04:00:00 were obtained from the operational ICON numerical weather prediction model \citep{Zangl_2015} of the Deutscher Wetterdienst (DWD), as visualised using the Ventusky web application.}, so there is a possibility that the spike in this observation represents a terrestrial gamma-ray flash. A closer analysis of the recorded data in light of the cause of these detector glitches is required to investigate this possibility in more detail.

    \section{Opportunities for Astronomical Data Processing on the Edge} \label{sec: Future prospects Loris edge processing}

        The \textit{Loris} payload on board SpIRIT was a Ubuntu-based Python computing environment running on an NVIDIA Jetson Nano \citep{del_Castillo_2024b}. While the payload was primarily designed for in-orbit satellite self-inspection and AI data processing of Earth observations, the SpIRIT PMS was able to mediate data transfer operations between Loris and all other payloads, meaning that Loris provided the means to perform edge-processing of HERMES scientific data on board. 
        
        Loris' Ubuntu-based computing environment made it a powerful and efficient tool for astronomical edge-processing applications. In the same way that the commercial space industry revolution has made space hardware more accessible to the astronomical community, having the on-board flexibility to run scripts written in a range of prevalent and accessible programming languages (e.g., \texttt{Python}, \texttt{R}, \texttt{C/C++}, etc.) allows astronomers to make use of their existing language expertise or payload data reduction scripts usually executed on the ground. Such an approach leverages the full capabilities of these open-source and feature rich data science tools without requiring additional software engineering expertise to implement complex data processing in a spacecraft-specific programming language that has intrinsic limitations if strict coding standards are adopted (e.g. \citealt{jpl2009coding}).

        One application of this framework on board SpIRIT emerged after the decision not to commission the inbuilt GRB trigger algorithm on HERMES (discussed in \autoref{sec: HERMES Operations}). During the final weeks of $2025$, an operations framework was being developed to stream HERMES data into Loris to run a GRB triggering script to inform whether operations should be paused to offload photon list files. The specific operational procedure was designed as follows:

        \begin{enumerate}
            \item Perform an observation with SpIRIT while transiting between electron belts over the equator.
            \item Transfer all SRA files generated by HERMES into PMS Flash memory ($4\;$kB/s transfer speeds from HERMES into Flash, $\lesssim 60\;$s for a $15-$minute observation).
            \item In parallel, boot the Loris payload ($\approx 60\;$s).
            \item Once all SRA files are in Flash and Loris is booted, transfer all SRA files from Flash onto Loris. This process is slower ($\approx 0.6\;$kB/s), so this would take $\sim 3.5\;$minutes for a $15$ minute observation.
            \item Run a GRB trigger script on Loris (execution time $<< 1$ second).
            \item Read the trigger summary in the scripting framework via a small shared memory buffer between SpIRIT and Loris ($<< 1$ second)
        \end{enumerate}

        This procedure could have been nominally implemented on board SpIRIT without changing the duty cycle of HERMES observations. The results of the triggering algorithm could either be used to inform intelligent file offloading scripts on board, or even simply be reported in ongoing payload telemetry as an observation of interest to be requested for high priority downlink. 
        
        To verify the potential of a GRB triggering algorithm on Loris with actual SRA data we performed a Monte Carlo simulation, analysing $\sim 10^4$ synthetic GRB lightcurves (sampled from a subset of the Fermi GBM catalog) which we injected into downlinked HERMES SRA data using a bespoke SRA data cleaning and GRB triggering algorithm written in the \texttt{Python} programming language designed for use on Loris\footnote{\url{https://github.com/peppedilillo/ht1/tree/main}} \citep{Dilillo_2024b}. Despite the prevalence of correlated noise spikes in the detector, we find that this algorithm was capable of recovering GRB-like signals with high efficiency when injected into real HERMES data under nominal background conditions (i.e., far from the electron belts). A detailed account on the Monte Carlo simulation framework is described in \autoref{app: Trigger Algorithm Verification Monte Carlo}.
        
        Beyond a re-implementation of the HERMES GRB triggering mechanism, Loris would also have extended the capabilities of a fully operational HERMES instrument in orbit. Due to the dynamic charged particle environment in low Earth orbit, changes in spacecraft attitude or position can cause transient signals in ratemeter data (or indeed, if the instrument slews over a known X-ray source like the Crab nebula, as in \citealt{Baroni_2026}). By combining raw HERMES data with attitude data from the spacecraft ADCS system and an understanding of the position of the spacecraft from the latest orbital elements, it would be possible to implement a more sophisticated burst trigger, robust against common false alarms and thus capable of making more efficient use of limited mission resources (namely downlink budget). If the Mercury payload had been fully commissioned on board SpIRIT, it would also have been possible to derive some first-order data products using Loris (i.e., GRB spectrum, T90, etc.), and rapidly transmit them to the ground as part of a first or second-order GRB alert data product via the Iridium telecommunications network.

        This in-principle demonstration of near-real time data processing is critical to enable next-generation constellations of distributed-aperture gamma ray monitors. The existing Inter-Planetary Network has clearly demonstrated the ability to precisely localise GRBs from time delays. However, its main limitation is the significant lag time in GRB identification (e.g., \citealt{Kozyrev_2022}), which makes it very challenging, if possible at all, to follow up their afterglows. Therefore, SpIRIT's on-board processing capabilities, albeit only proven on flight-equivalent hardware on the ground, make a significant step forward towards future nano-satellite constellations for high energy astrophysics that require real-time data analysis and dissemination. 
        
\section{Summary and Conclusions} \label{sec: Conclusion}

    Following an extended but successful commissioning period and the achievement of its main mission objective of scientific demonstration of the HERMES instrument \citep{Leone_2026}, the SpIRIT nano-satellite mission has also performed the first GRB monitoring campaign with the HERMES instrument in orbit. Over the $\approx 11.5$ week period from 14 October 2025 to 3 January 2026, SpIRIT collected a cumulative $\gtrsim 180$ hours in data collection mode, achieving an average $16\%$ duty cycle of observations and downlinking $\simeq 11.5$ hours of X-ray/gamma-ray background data for public analysis over the lifetime of the mission.

    This campaign clearly demonstrated the resilience and reliability of the HERMES instrument to operate in the harsh conditions of polar LEO, even beyond its nominal design specifications and concept of operations. In fact, the HERMES instrument continued to operate in good health after more than $1600$ emergency shutdowns in response to unexplained reboots of the SpIRIT PMS, and several operational anomalies which resulted in the instrument remaining powered while traversing the electron belts.

     The dataset of $11.5$ hours of X-ray/gamma-ray data downlinked and publicly released with this work provides an interesting resource to study the low altitude ($h \lesssim 450\;$km) low-energy ($\sim 3$ to $2000\;$ keV) background environment. HERMES observations on SpIRIT are suggestive of an increased abundance of charged particles at magnetic latitudes as high as $m_{lat} \approx \pm 25^\circ$, with most observations within these regions experiencing an excess of $E > 10\;$keV counts, and two observations showing instead a $10\times$ excess of low-energy ($3-10\;$keV) counts. Contact was lost with the SpIRIT satellite before the mission was able to conclusively detect its first GRB. A number of transient signals were identified in the data, but these were either identified as associated with charged particle contamination or as rare concurrent noise spikes occurring in the data.

    One of the key takeaways from the implementation of the HERMES observing campaign on board SpIRIT is the importance of performing day-in-the-life testing of operational procedures while the spacecraft is still physically accessible. Given the SpIRIT mission schedule constraints relative to the maturity of the HERMES payload flight software at the time of integration, many of the features which were required for a GRB monitoring campaign were launched in a minimum viable product state with limited testing. This resulted in the in-orbit development and verification of key aspects of the GRB search campaign, which required significant time investment.
    
    We also highlight the importance of data management considerations during systems design of small satellite missions. SpIRIT experienced data management constraints at multiple levels, both consciously selected due to funding constraints and unexpected in-orbit anomalies, including: a constrained data budget following delayed commissioning of the S-band radio for payload data downlink; limitations on the maximum number of individual files across the file system on the spacecraft; internal file transfer speeds requiring that HERMES devote a substantial fraction of its potential observing time to transfer data from payload to the main spacecraft file system. These issues are critical considerations in transitioning a space mission from the goals of `first light' (the key mission objective of SpIRIT-HERMES) to regular, high value science operations (a stretch objective that SpIRIT partially achieved before the end of the mission).

    Interestingly, SpIRIT demonstrated the value of general-purpose on board computing payloads like Loris as a valuable tool to resource-constrained satellite platforms for scientific edge processing and data reduction activities. The flexible edge-processing environment of Loris gives the ability to respond effectively to challenges and anomalies emerging in orbit. If contact had not been lost with the SpIRIT platform in early 2026, Loris would have played a critical role in contributing to an extended GRB monitoring campaign on board SpIRIT, highlighting the potential utility of such on-board computing systems for future nano-satellite mission applications. The successes and lessons learned from SpIRIT have informed the design of a new payload, \textit{RAVEN}, to demonstrate the execution of typical optical astronomy data reduction pipelines in orbit, motivated by the increasing demand for data downlink from new astronomy space telescope missions. \textit{RAVEN} has been integrated on the Gilmour Space Technologies ElaraSat MMS-2 for flight in 2027 and stands ready to continue the legacy of the SpIRIT mission in delivering autonomous astronomical edge computing operations in orbit.

    The results presented here on the GRB monitoring campaign, along with the commissioning of the instrument \citep{Baroni_2026} and the delivery of high quality scientific observations \citep{Leone_2026} show how SpIRIT broke new ground in managing complex scientific instrumentation hosted by resource-constrained nano-satellite missions, making the mission an effective scientific demonstrator for novel gamma and X-ray observations from space. This work and the experience acquired by the team sets the foundation for success in future flights of the HERMES instrument concept, and furthers the ambitions of a significant Australian contribution towards establishing a next-generation distributed-aperture all-sky GRB monitor in orbit. 

\section{Acknowledgements} \label{sec: Acknowledgements}

    This research received funding from the International Space Investment --- Expand Capability grant ISIEC00086 and the Moon to Mars --- Demonstrator Mission grant MTMDM00034 from the Australian Department of Industry, Science and Resources (Australian Space Agency). This project was partially supported by the Australian Research Council through grant award DP260100569. This research acknowledges support from ASI INAF Accordo Attuativo n. 2018-10-HH.1.2020 “HERMES–Technologic Pathfinder Attivit\`a scientifiche” and 2022-25-HH.0 “HERMES Pathfinder–Operazioni e sfruttamento scientifico”. JR thanks the support by the Czech Science Foundation (GACR) project No. 24-11487J. WL acknowledges fondazione di Sardegna support through the project “SMART-TIME: AI-Driven Timing and Radio Variability for Pulsars, GRBs \& Sgr A”. The HERMES instrument and S-band radio on SpIRIT have been provided by the Italian Space Agency through a collaboration with the University of Melbourne. We acknowledge the GFZ German Research Centre for Geosciences for their publicly available geomagnetic index dataset, which has been used in this work under the Creative Commons Attribution 4.0 International (CC BY 4.0)\footnote{\url{https://creativecommons.org/licenses/by/4.0/}} license.
    
\bibliographystyle{paslike}
\bibliography{references}

@ARTICLE{Trenti_2024,
    title = {{SpIRIT Mission: In-Orbit Results and Technology Demonstrations}},
    journal = {arXiv e-prints},
    volume = {1},
    pages = {arXiv:2407.14034},
    year = {2024},
    doi = {10.48550/arXiv.2407.14034},
    author = {{Trenti}, Michele and {Ortiz del Castillo}, Miguel and {Mearns}, Robert and {McRobbie}, Jack and {Therakam}, Clint and {Chapman}, Airlie and {Woods}, Andrew and {Morgan}, Jonathan and {Barraclough}, Simon and {Rodriguez Mallo}, Ivan and {Baroni}, Giulia and {Fiore}, Fabrizio and {Evangelista}, Yuri and {Campana}, Riccardo and {Guzman}, Alejandro and {Hedderman}, Paul},
    eid = {arXiv:2407.14034},
    archivePrefix = {arXiv},
    eprint = {2407.14034},
    primaryClass = {astro-ph.IM},
    adsurl = {https://ui.adsabs.harvard.edu/abs/2024arXiv240714034T},
}

@techreport{jpl2009coding,
  author      = {{Jet Propulsion Laboratory}},
  title       = {JPL Institutional Coding Standard for the C Programming Language},
  institution = {California Institute of Technology},
  year        = {2009},
  number      = {JPL DOCID D-60411, Version 1.0},
  month       = {March},
  type        = {Institutional Standard}
}

@article{Castillo_2025,
    title = {{The SpIRIT Payload Management System: A paradigm for smallsats multi payload integration}},
    journal = {Acta Astronautica},
    volume = {236},
    pages = {359-370},
    year = {2025},
    issn = {0094-5765},
    doi = {https://doi.org/10.1016/j.actaastro.2025.06.050},
    url = {https://www.sciencedirect.com/science/article/pii/S0094576525004023},
    author = {Miguel Ortiz {del Castillo} and Jack McRobbie and Andrew Woods and Robert Mearns and Jonathan Morgan and Michele Trenti and Simon Barraclough and Yijie Tao and Clint Therakam and Eric Schoof and Airlie Chapman and Fabrizio Fiore and Yuri Evangelista and Alejandro Guzman and Paul Hedderman},
    }

@inproceedings{Campana_2024,
    author = {R. Campana and Y. Evangelista and F. Fiore and A. Guzm{\'a}n and G. Baroni and G. Della Casa and G. Dilillo and P. Hedderman and E. J. Marchesini and G. Bertuccio and F. Ceraudo and E. Demenev and M. Fiorini and M. Grassi and P. Malcovati and F. Mele and P. Nogara and A. Nuti and M. Perri and S. Pirrotta and S. Pliego-Caballero and S. Puccetti and G. Sottile and F. Russo and S. Trevisan},
    title = {{Design and development of the HERMES Pathfinder payloads}},
    volume = {13093},
    booktitle = {{Space Telescopes and Instrumentation 2024: Ultraviolet to Gamma Ray}},
    editor = {Jan-Willem A. den Herder and Shouleh Nikzad and Kazuhiro Nakazawa},
    organization = {International Society for Optics and Photonics},
    publisher = {SPIE},
    pages = {130936F},
    year = {2024},
    doi = {10.1117/12.3018007},
    URL = {https://doi.org/10.1117/12.3018007}
    }

@ARTICLE{Fiore_2025b,
      title = {{HERMES Pathfinder \& SpIRIT: a progress report}}, 
      author={F. Fiore and M. Trenti and Y. Evangelista and R. Campana and G. Baroni and F. Ceraudo and M. Citossi and G. Della Casa and G. Dilillo and M. Feroci and M. Fiorini and G. Ghirlanda and C. Labanti and G. La Rosa and E. J. Marchesini and G. Morgante and L. Nava and P. Nogara and A. Nuti and M. Perri and F. Russo and G. Sottile and M. Lavagna. A. Colagrossi and S. Silvestrini and M. Quirino and M. Bechini and L. Bianchi and A. Brandonisio and F. De Cecio and A. Dottori and I. Troisi and G. Bertuccio and F. Mele and B. Negri and R. Bertacin and C. Grappasonni and R. Piazzolla and S. Pirrotta and S. Puccetti and M. Rinaldi and A. Tiberia and L. Burderi and A. Sanna and A. Riggio and C. Cabras and A. Tsvetkova and A. Santangelo and A. Guzman and P. Hedderman and S. Pliego Cagallero and C. Tenzer and A. Vacchi and N. Zampa and R. Crupi and P. Bellutti and E. Demenev and F. Ficorella and D. Novel and G. Pepponi and A. Picciotto and N. Zorzi and M. Grassi and P. Malcovati and T. Di Salvo and W. Leone and S. Trevisan and I Rashevskaya and A. Rachevski and G. Zampa and T. Chen and N. Gao and S. Xiong and S. Yi and S. Zhang and M. Ortiz del Castillo and R. Mearns and J. McRobbie and A. Chapman and M. Thomas and A. Woods and J. Morgan and S. Barraclough and N. Werner and J. Ripa and F. Munz and A. Pal and D. Gacnik and A. Hudrap and D. Selkan and G. Molera Calves},
      year={2025},
      journal = {arXiv e-prints},
      volume={1},
      pages={arxiv:2502.17952},
      archivePrefix={arXiv},
      primaryClass={astro-ph.IM},
      url={https://arxiv.org/abs/2502.17952}, 
}

@ARTICLE{Leone_2026,
    author = {{Leone}, Wladimiro and {Mearns}, R. and {di Salvo}, T. and {Burderi}, L. and {Thomas}, M. and {Trenti}, M. and {Fiore}, F. and {Marchesini}, E.~J. and {Campana}, R. and {Baroni}, G. and {Daf{\v{c}}{\'\i}kov{\'a}}, M. and {Anitra}, A. and {Evangelista}, Y. and {Sanna}, A. and {Puccetti}, S. and {Iaria}, R. and {Barraclough}, S. and {Ortiz del Castillo}, M. and {Bertacin}, R. and {Bellutti}, P. and {Bertuccio}, G. and {Chapman}, A. and {Cabras}, G. and {Ceraudo}, F. and {Chen}, T. and {Citossi}, M. and {Crupi}, R. and {Della Casa}, G. and {Demenev}, E. and {Dilillo}, G. and {Feroci}, M. and {Ficorella}, F. and {Fiorini}, M. and {Gao}, N. and {Guzman}, A. and {Hedderman}, P. and {Hudrap}, A. and {Labanti}, C. and {La Rosa}, G. and {Malcovati}, P. and {McRobbie}, J. and {Mele}, F. and {Calv{\'e}s}, G. Molera and {Morgan}, J. and {Morgante}, G. and {Negri}, B. and {Novel}, D. and {Nogara}, P. and {Nuti}, A. and {O'Brien}, E. and {Pepponi}, G. and {Perri}, M. and {Picciotto}, A. and {Piazzolla}, R. and {Pirrotta}, S. and {Caballero}, S. Pliego and {Rachevski}, A. and {Rashevskaya}, I. and {Riggio}, A. and {Russo}, F. and {Santangelo}, A. and {Sottile}, G. and {Tenzer}, C. and {Tao}, Y. and {Trevisan}, S. and {Vacchi}, A. and {Zampa}, G. and {Zampa}, N. and {Xiong}, S. and {Yi}, S. and {Woods}, A. and {Zhang}, S. and {Zorzi}, N.},
    title = {{CubeSats Reach the Millisecond X-Ray Domain: Crab Pulsar Timing with SpIRIT/HERMES}},
    journal = {\apj},
    year = 2026,
    month = apr,
    volume = {1001},
    number = {1},
    eid = {5},
    pages = {5},
    doi = {10.3847/1538-4357/ae5059},
    archivePrefix = {arXiv},
    eprint = {2603.09588},
    primaryClass = {astro-ph.HE},
    adsurl = {https://ui.adsabs.harvard.edu/abs/2026ApJ..1001....5L}
}

@InProceedings{Joukhadar_2025,
    author="Joukhadar, Zaher
    and Morgan, Jonathan
    and Bayliss, Christopher
    and Castillo, Miguel Ortiz del
    and McRobbie, Jack
    and Mearns, Robert
    and Ehinger, Krista A.
    and Rubinstein, Benjamin I. P.
    and Sinnott, Richard O.
    and Trenti, Michele
    and Bailey, James",
    editor="Gong, Mingming
    and Song, Yiliao
    and Koh, Yun Sing
    and Xiang, Wei
    and Wang, Derui",
    title="Designing an Adaptive AI System for Operation on Board the SpIRIT Nano-Satellite",
    booktitle="AI 2024: Advances in Artificial Intelligence",
    year="2025",
    publisher="Springer Nature Singapore",
    address="Singapore",
    pages="329--341",
    isbn="978-981-96-0348-0"
}

@ARTICLE{Thomas_2022,
    title = {{SkyHopper mission science case I: Identification of high redshift Gamma-Ray Bursts through space-based near-infrared afterglow observations}}, 
    volume={39}, 
    DOI={10.1017/pasa.2022.22}, 
    journal={Publications of the Astronomical Society of Australia}, 
    author={Thomas, M. and Trenti, M. and Greiner, J. and Skrutskie, M. and Forbes, Duncan A. and Klose, S. and Mack, K. J. and Mearns, R. and Metha, B. and Skafidas, E. and et al.}, 
    year={2022}, 
    pages={e032}}

@ARTICLE{Thomas_2023,
    title = {{Localisation of gamma-ray bursts from the combined SpIRIT+HERMES-TP/SP nano-satellite constellation}}, 
    volume={40}, 
    DOI={10.1017/pasa.2023.4}, 
    journal={Publications of the Astronomical Society of Australia}, 
    author={Thomas, M. and Trenti, M. and Sanna, A. and Campana, R. and Ghirlanda, G. and Řípa, J. and Burderi, L. and Fiore, F. and Evangelista, Y. and Amati, L. and et al.}, 
    year={2023}, 
    pages={e008}
    }

@article{Piran_2005,
    title = {{The physics of gamma-ray bursts}},
    author = {{Piran}, Tsvi},
    journal = {Rev. Mod. Phys.},
    volume = {76},
    issue = {4},
    pages = {1143--1210},
    numpages = {0},
    year = {2005},
    month = {Jan},
    publisher = {American Physical Society},
    doi = {10.1103/RevModPhys.76.1143},
    url = {https://link.aps.org/doi/10.1103/RevModPhys.76.1143}
}

@article{Kumar_2015,
   title = {{The physics of gamma-ray bursts \& relativistic jets}},
   volume={561},
   ISSN={0370-1573},
   url={http://dx.doi.org/10.1016/j.physrep.2014.09.008},
   DOI={10.1016/j.physrep.2014.09.008},
   journal={Physics Reports},
   publisher={Elsevier BV},
   author={Kumar, Pawan and Zhang, Bing},
   year={2015},
   month=feb, pages={1–109} }

@ARTICLE{Meegan_2009,
       author = {{Meegan}, Charles and {Lichti}, Giselher and {Bhat}, P.~N. and {Bissaldi}, Elisabetta and {Briggs}, Michael S. and {Connaughton}, Valerie and {Diehl}, Roland and {Fishman}, Gerald and {Greiner}, Jochen and {Hoover}, Andrew S. and {van der Horst}, Alexander J. and {von Kienlin}, Andreas and {Kippen}, R. Marc and {Kouveliotou}, Chryssa and {McBreen}, Sheila and {Paciesas}, W.~S. and {Preece}, Robert and {Steinle}, Helmut and {Wallace}, Mark S. and {Wilson}, Robert B. and {Wilson-Hodge}, Colleen},
        title = {{The Fermi Gamma-ray Burst Monitor}},
      journal = {\apj},
         year = 2009,
        month = sep,
       volume = {702},
       number = {1},
        pages = {791-804},
          doi = {10.1088/0004-637X/702/1/791},
archivePrefix = {arXiv},
       eprint = {0908.0450},
 primaryClass = {astro-ph.IM},
       adsurl = {https://ui.adsabs.harvard.edu/abs/2009ApJ...702..791M}
}

@article{von_Kienlin_2020,
   title = {{The Fourth Fermi-GBM Gamma-Ray Burst Catalog: A Decade of Data}},
   volume={893},
   ISSN={1538-4357},
   url={http://dx.doi.org/10.3847/1538-4357/ab7a18},
   DOI={10.3847/1538-4357/ab7a18},
   number={1},
   journal={The Astrophysical Journal},
   publisher={American Astronomical Society},
   author={von Kienlin, A. and Meegan, C. A. and Paciesas, W. S. and Bhat, P. N. and Bissaldi, E. and Briggs, M. S. and Burns, E. and Cleveland, W. H. and Gibby, M. H. and Giles, M. M. and Goldstein, A. and Hamburg, R. and Hui, C. M. and Kocevski, D. and Mailyan, B. and Malacaria, C. and Poolakkil, S. and Preece, R. D. and Roberts, O. J. and Veres, P. and Wilson-Hodge, C. A.},
   year={2020},
   month=apr, pages={46} }

@article{Kozyrev_2022,
    title = {{Localization of cosmic gamma-ray bursts in interplanetary space with MGNS/BepiColombo and HEND/Mars Odyssey experiments}},
    journal = {Planetary and Space Science},
    volume = {224},
    pages = {105594},
    year = {2022},
    issn = {0032-0633},
    doi = {https://doi.org/10.1016/j.pss.2022.105594},
    url = {https://www.sciencedirect.com/science/article/pii/S0032063322001805},
    author = {A.S. Kozyrev and J. Benkhoff and M.L. Litvak and D.V. Golovin and F. Quarati and A.B. Sanin}
    }

@INPROCEEDINGS{Sanna_2020,
       author = {{Sanna}, Andrea and {Burderi}, Luciano and {Di Salvo}, Tiziana and {Fiore}, Fabrizio and {Riggio}, Alessandro and {Gambino}, Angelo and {Lavagna}, Mich{\`e}le and {Bertacin}, Roberto and {Evangelista}, Yuri and {Campana}, Riccardo and {Fuschino}, Fabio and {Lunghi}, Paolo and {Monge}, {\'A}ngel and {Negri}, Barbara and {Pirrotta}, Simone and {Puccetti}, Simonetta and {Amarilli}, Fabrizio and {Ambrosino}, Filippo and {Amelino-Camelia}, Giavanni and {Anitra}, Alessio and {Barbera}, Marco and {Bechini}, Michele and {Bellutti}, Paolo and {Bertuccio}, Giuseppe and {Cao}, Jiewei and {Ceraudo}, Francesco and {Chen}, Tianxiang and {Cinelli}, Matteo and {Citossi}, Marco and {Clerici}, Aurora and {Colagrossi}, Andrea and {Curzel}, Serena and {Della Casa}, Giovanni and {Demenev}, Evgeny and {Del Santo}, Melania and {Dilillo}, Giuseppe and {Efremov}, Pavel and {Feroci}, Marco and {Feruglio}, Chiara and {Ferrandi}, Fabrizio and {Fiorini}, Mauro and {Fiorito}, Michele and {Gacnik}, Dejan and {Galgoczi}, Gabor and {Gao}, Na and {Gandola}, Massimo and {Ghirlanda}, Giancarlo and {Gomboc}, Andreja and {Grassi}, Marco and {Guidorzi}, Cristiano and {Guzman}, Alejandro and {Iaria}, Rosario and {Karlica}, Mile and {Kostic}, Uros and {Labanti}, Claudio and {La Rosa}, Giovanni and {Lo Cicero}, Ugo and {L{\'o}pez Fern{\'a}ndez}, Borja and {Malcovati}, Piero and {Maselli}, Alessandro and {Manca}, Arianna and {Mele}, Filippo and {Milankovich}, Dorottya and {Morgante}, Gianluca and {Nava}, Lara and {Nogara}, Paolo and {Ohno}, Masanori and {Ottolina}, Daniele and {Pasquale}, Andrea and {P{\'a}l}, Andr{\'a}s. and {Perri}, Matteo and {Piccinin}, Margherita and {Piazzolla}, Raffaele and {Pliego-Caballero}, Samuel and {Prinetto}, Jacopo and {Pucacco}, Giuseppe and {Rashevskaya}, Irina and {Rashevsky}, Alexander and {Ripa}, Jakub and {Russo}, Francesco and {Papitto}, Alessandro and {Piranamonte}, Silvia and {Santangelo}, Andrea and {Scala}, Francesca and {Sciarrone}, Giulia and {Selcan}, David and {Silvestrini}, Stefano and {Sottile}, Giuseppe and {Rotovnik}, Tomaz and {Tenzer}, Christoph and {Troisi}, Ivan and {Vacchi}, Andrea and {Virgili}, Enrico and {Werner}, Norbert and {Wang}, Lingjun and {Xu}, Yupeng and {Zampa}, Gianluigi and {Zampa}, Nicola and {Zanotti}, Giovanni},
        title = {{Timing techniques applied to distributed modular high-energy astronomy: the H.E.R.M.E.S. project}},
    booktitle = {{Space Telescopes and Instrumentation 2020: Ultraviolet to Gamma Ray}},
         year = 2020,
       editor = {{den Herder}, Jan-Willem A. and {Nikzad}, Shouleh and {Nakazawa}, Kazuhiro},
       series = {Society of Photo-Optical Instrumentation Engineers (SPIE) Conference Series},
       volume = {11444},
        month = dec,
          eid = {114444X},
        pages = {114444X},
          doi = {10.1117/12.2561758},
archivePrefix = {arXiv},
       eprint = {2101.03082},
 primaryClass = {astro-ph.HE},
       adsurl = {https://ui.adsabs.harvard.edu/abs/2020SPIE11444E..4XS}
}

@inbook{Fiore_2022,
   title = {{HERMES-Pathfinder}},
   ISBN={9789811645440},
   url={http://dx.doi.org/10.1007/978-981-16-4544-0_35-1},
   DOI={10.1007/978-981-16-4544-0_35-1},
   booktitle = {{Handbook of X-ray and Gamma-ray Astrophysics}},
   publisher={Springer Nature Singapore},
   author={Fiore, Fabrizio and Guzman, Alejandro and Campana, Riccardo and Evangelista, Yuri},
   year={2022},
   pages={1–19} }

@article{Wang_2021b,
	doi = {10.3847/1538-4357/ac29bd},
	url = {https://doi.org/10.3847%2F1538-4357%2Fac29bd},
	year = 2021,
	month = {dec},
	publisher = {American Astronomical Society},
	volume = {922},
	number = {2},
	pages = {237},
	author = {Xiangyu Ivy Wang and Xutao Zheng and Shuo Xiao and Jun Yang and Zi-Ke Liu and Yu-Han Yang and Jin-Hang Zou and Bin-Bin Zhang and Ming Zeng and Shao-Lin Xiong and Hua Feng and Xin-Ying Song and Jiaxing Wen and Dacheng Xu and Guo-Yin Chen and Yang Ni and Zi-Jian Zhang and Yu-Xuan Wu and Ce Cai and Jirong Cang and Yun-Wei Deng and Huaizhong Gao and De-Feng Kong and Yue Huang and Cheng-Kui Li and Hong Li and Xiao-Bo Li and En-Wei Liang and Lin Lin and Yihui Liu and Xiangyun Long and Dian Lu and Qi Luo and Yong-Chang Ma and Yan-Zhi Meng and Wen-Xi Peng and Rui Qiao and Li-Ming Song and Yang Tian and Pei-Yuan Wang and Ping Wang and Xiang-Gao Wang and Sheng Xu and Dongxin Yang and Yi-Han Yin and Weihe Zeng and Zhi Zeng and Ting-Jun Zhang and Yuchong Zhang and Zhao Zhang and Zhen Zhang},
	title = {{GRB} 210121A: A Typical Fireball Burst Detected by Two Small Missions},
	journal = {The Astrophysical Journal}
}

@INPROCEEDINGS{Werner_2018,
       author = {{Werner}, Norbert and {{\v{R}}{\'\i}pa}, Jakub and {P{\'a}l}, Andr{\'a}s and {Ohno}, Masanori and {Tarcai}, Norbert and {Torigoe}, Kento and {Tanaka}, Koji and {Uchida}, Nagomi and {M{\'e}sz{\'a}ros}, L{\'a}szl{\'o} and {Galg{\'o}czi}, Gab{\'o}r and {Fukazawa}, Yasushi and {Mizuno}, Tsunefumi and {Takahashi}, Hiromitsu and {Nakazawa}, Kazuhiro and {V{\'a}rhegyi}, Zsolt and {Enoto}, Teruaki and {Odaka}, Hirokazu and {Ichinohe}, Yuto and {Frei}, Zsolt and {Kiss}, L{\'a}szl{\'o}},
        title = {{CAMELOT: Cubesats Applied for MEasuring and LOcalising Transients mission overview}},
    booktitle = {{Space Telescopes and Instrumentation 2018: Ultraviolet to Gamma Ray}},
         year = 2018,
       editor = {{den Herder}, Jan-Willem A. and {Nikzad}, Shouleh and {Nakazawa}, Kazuhiro},
       series = {Society of Photo-Optical Instrumentation Engineers (SPIE) Conference Series},
       volume = {10699},
        month = jul,
          eid = {106992P},
        pages = {106992P},
          doi = {10.1117/12.2313764},
archivePrefix = {arXiv},
       eprint = {1806.03681},
 primaryClass = {astro-ph.IM},
       adsurl = {https://ui.adsabs.harvard.edu/abs/2018SPIE10699E..2PW}
}

@ARTICLE{Murphy_2021,
       author = {{Murphy}, David and {Ulyanov}, Alexey and {McBreen}, Sheila and {Doyle}, Maeve and {Dunwoody}, Rachel and {Mangan}, Joseph and {Thompson}, Joseph and {Shortt}, Brian and {Martin-Carrillo}, Antonio and {Hanlon}, Lorraine},
        title = {{A compact instrument for gamma-ray burst detection on a CubeSat platform I}},
      journal = {Experimental Astronomy},
         year = 2021,
        month = oct,
       volume = {52},
       number = {1-2},
        pages = {59-84},
          doi = {10.1007/s10686-021-09779-9},
       adsurl = {https://ui.adsabs.harvard.edu/abs/2021ExA....52...59M}
}

@inproceedings{Munz_2024,
    author = {Filip M{\"u}nz and Jakub Ř{\'i}pa and Andr{\'a}s P{\'a}l and Marianna Dafč{\'i}kov{\'a} and Norbert Werner and Masanori Ohno and L{\'a}szl{\'o} Mesz{\'a}ros and Vladim{\'i}r D{\'a}niel and Peter Han{\'a}k and J{\'a}n Hudec and Marcel Frajt and Jakub Kapuš and Petr Svoboda and Juraj Dud{\'a}š and Miroslav Kasal and Tom{\'a}š V{\'i}tek and Martin Kol{\'a}ř and Lea Szakszonov{\'a} and Pavol Lipovsk{\'y} and Michaela Ďur{\'i}škov{\'a} and Ivo Veřt{\'a}t and Martin Sabol and Milan Junas and Roman Maroš and Pavel Kos{\'i}k and Zsolt Frei and Hiromitsu Takahashi and Yasushi Fukazawa and G{\'a}bor Galg{\'o}czi and Bal{\'a}zs Cz{\'a}k and Robert L{\'a}szl{\'o} and Tsunefumi Mizuno and Nikola Hus{\'a}rikov{\'a} and Kazuhiro Nakazawa},
    title = {{GRBAlpha and VZLUSAT-2: GRB observations with CubeSats after 3 years of operations}},
    volume = {13093},
    booktitle = {{Space Telescopes and Instrumentation 2024: Ultraviolet to Gamma Ray}},
    editor = {Jan-Willem A. den Herder and Shouleh Nikzad and Kazuhiro Nakazawa},
    organization = {International Society for Optics and Photonics},
    publisher = {SPIE},
    pages = {130936J},
    year = {2024},
    doi = {10.1117/12.3025855},
    URL = {https://doi.org/10.1117/12.3025855}
    }

@article{ Pal_2023,
	author = {{P{\'a}l}, Andr{\'a}s and {Ohno}, Masanori and {M{\'e}sz{\'a}ros}, L{\'a}szl{\'o} and {Werner}, Norbert and {{\v{R}}{\'\i}pa}, Jakub and {Cs{\'a}k}, Bal{\'a}zs and {Daf{\v{c}}{\'\i}kov{\'a}}, Marianna and {Frajt}, Marcel and {Fukazawa}, Yasushi and {Han{\'a}k}, Peter and {Hudec}, J{\'a}n and {Hus{\'a}rikov{\'a}}, Nikola and {Kapu{\v{s}}}, Jakub and {Kasal}, Miroslav and {Kol{\'a}{\v{r}}}, Martin and {Koleda}, Martin and {Laszlo}, Robert and {Lipovsk{\'y}}, Pavol and {Mizuno}, Tsunefumi and {M{\"u}nz}, Filip and {Nakazawa}, Kazuhiro and {Rezenov}, Maksim and {{\v{S}}melko}, Miroslav and {Takahashi}, Hiromitsu and {Topinka}, Martin and {Urbanec}, Tom{\'a}{\v{s}} and {Breuer}, Jean-Paul and {Boz{\'o}ki}, Tam{\'a}s and {D{\'a}lya}, Gergely and {Enoto}, Teruaki and {Frei}, Zsolt and {Friss}, Gergely and {Galg{\'o}czi}, G{\'a}bor and {Hroch}, Filip and {Ichinohe}, Yuto and {Kap{\'a}s}, Korn{\'e}l and {Kiss}, L{\'a}szl{\'o} L. and {Matake}, Hiroto and {Odaka}, Hirokazu and {Poon}, Helen and {Povala{\v{c}}}, Ale{\v{s}} and {Tak{\'a}tsy}, J{\'a}nos and {Torigoe}, Kento and {Uchida}, Nagomi and {Uchida}, Yuusuke},
	title = {{GRBAlpha: The smallest astrophysical space observatory - I. Detector design, system description, and satellite operations}},
	DOI= "10.1051/0004-6361/202346182",
	url= "https://doi.org/10.1051/0004-6361/202346182",
	journal = {A\&A},
	year = 2023,
	volume = 677,
	pages = "A40",
}

@ARTICLE{Martinez_Castellanos_2024,
       author = {{Martinez-Castellanos}, I. and {Myers}, A. and {Violette}, D. and {Angellini}, L. and {Asercion}, J. and {Briggs}, M.~S. and {Caputo}, R. and {Cox}, J. and {de Nolfo}, G. and {Gasaway}, K. and {Griffin}, S. and {Hartmann}, D. and {Hristov}, B.~A. and {Joens}, A. and {Nuessle}, P. and {Perkins}, J.~S. and {Racusin}, J. and {Semper}, S. and {Shawhan}, P. and {Smith}, J. and {Tian}, L. and {BurstCube Team}},
        title = {{GRB 240629A: First GRB Detected by BurstCube}},
      journal = {GRB Coordinates Network},
         year = 2024,
        month = aug,
       volume = {37340},
        pages = {1},
       adsurl = {https://ui.adsabs.harvard.edu/abs/2024GCN.37340....1M}
}

@ARTICLE{Wang_2024,
      title = {{Bridging the Gap: GRB 230812B -- A Three-Second Supernova-Associated Burst Detected by the GRID Mission}}, 
      author={Chen-Yu Wang and Yi-Han Iris Yin and Bin-Bin Zhang and Hua Feng and Ming Zeng and Shao-Lin Xiong and Xiao-Fan Pan and Jun Yang and Yan-Qiu Zhang and Chen Li and Zhen-Yu Yan and Chen-Wei Wang and Xu-Tao Zheng and Jia-Cong Liu and Qi-Dong Wang and Zi-Rui Yang and Long-Hao Li and Qi-Ze Liu and Zheng-Yang Zhao and Bo Hu and Yi-Qi Liu and Si-Yuan Lu and Zi-You Luo and Ji-Rong Cang and De-Zhi Cao and Wen-Tao Han and Li-Ping Jia and Xing-Yu Pan and Yang Tian and Ben-Da Xu and Xiao Yang and Zhi Zeng},
      year={2024},
      journal = {arXiv e-prints},
      volume = {1},
      pages={arXiv:2409.12613},
      archivePrefix={arXiv},
      primaryClass={astro-ph.HE},
      url={https://arxiv.org/abs/2409.12613}, 
}

@ARTICLE{Wang_2023,
       author = {{Wang}, Chenyu and {Yang}, Zirui and {GRID Collaboration}},
        title = {{GRID detection of GRB 231004A}},
      journal = {GRB Coordinates Network},
         year = 2023,
        month = oct,
       volume = {34868},
        pages = {1},
       adsurl = {https://ui.adsabs.harvard.edu/abs/2023GCN.34868....1W}
}

@INPROCEEDINGS{Godet_2022B,
       author = {{Godet}, O. and {Orttner}, G. and {Atteia}, J. -L. and {Barret}, D. and {Bouchet}, L. and {Dezalay}, J. -P.},
        title = {{3U Transat: a constellation of nano-satellites to survey the transient sky in hard X-rays}},
    booktitle = {{SF2A-2022: Proceedings of the Annual meeting of the French Society of Astronomy and Astrophysics}},
         year = 2022,
       editor = {{Richard}, J. and {Siebert}, A. and {Lagadec}, E. and {Lagarde}, N. and {Venot}, O. and {Malzac}, J. and {Marquette}, J. -B. and {N'Diaye}, M. and {Briot}, B.},
        month = dec,
        pages = {239-242},
       adsurl = {https://ui.adsabs.harvard.edu/abs/2022sf2a.conf..239G}
}

@ARTICLE{Heloret_2024,
    author = {Jean-Yves H{\'e}loret and Olivier Godet and Laurent Bouchet and Jean-Luc Atteia and Guillaume Orttner},
    title = {{3U Transat: a cubesat constellation to boost the multimessenger astronomy}},
    volume = {13098},
    booktitle = {{Observatory Operations: Strategies, Processes, and Systems X}},
    editor = {Chris R. Benn and Antonio Chrysostomou and Lisa J. Storrie-Lombardi},
    organization = {International Society for Optics and Photonics},
    publisher = {SPIE},
    pages = {1309819},
    year = {2024},
    doi = {10.1117/12.3013685},
    URL = {https://doi.org/10.1117/12.3013685}
    }

@inproceedings{Fiore_2020,
    author = {F. Fiore and L. Burderi and M. Lavagna and R. Bertacin and Y. Evangelista and R. Campana and F. Fuschino and P. Lunghi and A. Monge and B. Negri and S. Pirrotta and S. Puccetti and A. Sanna and F. Amarilli and F. Ambrosino and G. Amelino-Camelia and A. Anitra and N. Auricchio and M. Barbera and M. Bechini and P. Bellutti and G. Bertuccio and J. Cao and F. Ceraudo and T. Chen and M. Cinelli and M. Citossi and A. Clerici and A. Colagrossi and S. Curzel and G. Della Casa and E. Demenev and M. Del Santo and G. Dilillo and T. Di Salvo and P. Efremov and M. Feroci and C. Feruglio and F. Ferrandi and M. Fiorini and M. Fiorito and F. Frontera and D. Gacnik and G. Galgoczi and N. Gao and A. F. Gambino and M. Gandola and G. Ghirlanda and A. Gomboc and M. Grassi and A. Guzman and M. Karlica and U. Kostic and C. Labanti and G. La Rosa and U. Lo Cicero and B. Lopez-Fernandez and P. Malcovati and A. Maselli and A. Manca and F. Mele and D. Milankovich and G. Morgante and L. Nava and P. Nogara and M. Ohno and D. Ottolina and A. Pasquale and A. Pal and M. Perri and R. Piazzolla and M. Piccinin and S. Pliego-Caballero and J. Prinetto and G. Pucacco and A. Rashevsky and I. Rashevskaya and A. Riggio and J. Ripa and F. Russo and A. Papitto and S. Piranomonte and A. Santangelo and F. Scala and G. Sciarrone and D. Selcan and S. Silvestrini and G. Sottile and T. Rotovnik and C. Tenzer and I. Troisi and A. Vacchi and E. Virgilli and N. Werner and L. Wang and Y. Xu and G. Zampa and N. Zampa and G. Zanotti},
    title = {{The HERMES-technologic and scientific pathfinder}},
    volume = {11444},
    booktitle = {Space Telescopes and Instrumentation 2020: Ultraviolet to Gamma Ray},
    editor = {Jan-Willem A. den Herder and Shouleh Nikzad and Kazuhiro Nakazawa},
    organization = {International Society for Optics and Photonics},
    publisher = {SPIE},
    pages = {114441R},
    year = {2020},
    doi = {10.1117/12.2560680},
    URL = {https://doi.org/10.1117/12.2560680}
    }

@INPROCEEDINGS{Evangelista_2020a,
       author = {{Evangelista}, Y. and {Fiore}, F. and {Fuschino}, F. and {Campana}, R. and {Ceraudo}, F. and {Demenev}, E. and {Guzman}, A. and {Labanti}, C. and {La Rosa}, G. and {Fiorini}, M. and {Gandola}, M. and {Grassi}, M. and {Mele}, F. and {Morgante}, G. and {Nogara}, P. and {Piazzolla}, R. and {Pliego Caballero}, S. and {Rashevskaya}, I. and {Russo}, F. and {Sciarrone}, G. and {Sottile}, G. and {Milankovich}, D. and {P{\'a}l}, A. and {Ambrosino}, F. and {Auricchio}, N. and {Barbera}, M. and {Bellutti}, P. and {Bertuccio}, G. and {Borghi}, G. and {Cao}, J. and {Chen}, T. and {Dilillo}, G. and {Feroci}, M. and {Ficorella}, F. and {Lo Cicero}, U. and {Malcovati}, P. and {Morbidini}, A. and {Pauletta}, G. and {Picciotto}, A. and {Rachevski}, A. and {Santangelo}, A. and {Tenzer}, C. and {Vacchi}, A. and {Wang}, L. and {Xu}, Y. and {Zampa}, G. and {Zampa}, N. and {Zorzi}, N. and {Burderi}, L. and {Lavagna}, M. and {Bertacin}, R. and {Lunghi}, P. and {Monge}, A. and {Negri}, B. and {Pirrotta}, S. and {Puccetti}, S. and {Sanna}, A. and {Amarilli}, F. and {Amelino-Camelia}, G. and {Bechini}, M. and {Citossi}, M. and {Colagrossi}, A. and {Curzel}, S. and {Della Casa}, G. and {Cinelli}, M. and {Del Santo}, M. and {Di Salvo}, T. and {Feruglio}, C. and {Ferrandi}, F. and {Fiorito}, M. and {Gacnik}, D. and {Galg{\'o}czi}, G. and {Gambino}, A.~F. and {Ghirlanda}, G. and {Gomboc}, A. and {Karlica}, M. and {Efremov}, P. and {Kostic}, U. and {Clerici}, A. and {Lopez Fernandez}, B. and {Maselli}, A. and {Nava}, L. and {Ohno}, M. and {Ottolina}, D. and {Pasquale}, A. and {Perri}, M. and {Piccinin}, M. and {Prinetto}, J. and {Riggio}, A. and {Ripa}, J. and {Papitto}, A. and {Piranomonte}, S. and {Scala}, F. and {Selcan}, D. and {Silvestrini}, S. and {Rotovnik}, T. and {Virgilli}, E. and {Troisi}, I. and {Werner}, N. and {Zanotti}, G. and {Anitra}, A. and {Manca}, A. and {Clerici}, A.},
        title = {{The scientific payload on-board the HERMES-TP and HERMES-SP CubeSat missions}},
    booktitle = {{Society of Photo-Optical Instrumentation Engineers (SPIE) Conference Series}},
         year = 2020,
       series = {Society of Photo-Optical Instrumentation Engineers (SPIE) Conference Series},
       volume = {11444},
        month = dec,
          eid = {114441T},
        pages = {114441T},
          doi = {10.1117/12.2561018},
archivePrefix = {arXiv},
       eprint = {2101.03032},
 primaryClass = {astro-ph.IM},
       adsurl = {https://ui.adsabs.harvard.edu/abs/2020SPIE11444E..1TE}
}

@inproceedings{Campana_2020,
    author = {Riccardo Campana and Fabio Fuschino and Yuri Evangelista and Giuseppe Dilillo and Fabrizio Fiore},
    title = {{The HERMES-TP/SP background and response simulations}},
    volume = {11444},
    booktitle = {{Space Telescopes and Instrumentation 2020: Ultraviolet to Gamma Ray}},
    editor = {Jan-Willem A. den Herder and Shouleh Nikzad and Kazuhiro Nakazawa},
    organization = {International Society for Optics and Photonics},
    publisher = {SPIE},
    pages = {114444U},
    year = {2020},
    doi = {10.1117/12.2560365},
    URL = {https://doi.org/10.1117/12.2560365}
    }

@inproceedings{Pal_2020,
    author = {Andr{\'a}s P{\'a}l and Masanori Ohno and L{\'a}szl{\'o} M{\'e}sz{\'a}ros and Norbert Werner and Jakub Ripa and Marcel Frajt and Naoyoshi Hirade and J{\'a}n Hudec and Jakub Kapuš and Martin Koleda and Robert Laszlo and Pavol Lipovsk{\'y} and Hiroto Matake and Miroslav Šmelko and Nagomi Uchida and Bal{\'a}zs Cs{\'a}k and Teruaki Enoto and Zsolt Frei and Yasushi Fukazawa and G{\'a}bor Galg{\'o}czi and Kengo Hirose and Syohei Hisadomi and Yuto Ichinohe and L{\'a}szl{\'o} L. Kiss and Tsunefumi Mizuno and Kazuhiro Nakazawa and Hirokazu Odaka and Hitomitsu Takahashi and Kento Torigoe},
    title = {{GRBAlpha: a 1U CubeSat mission for validating timing-based gamma-ray burst localization}},
    volume = {11444},
    booktitle = {{Space Telescopes and Instrumentation 2020: Ultraviolet to Gamma Ray}},
    editor = {Jan-Willem A. den Herder and Shouleh Nikzad and Kazuhiro Nakazawa},
    organization = {International Society for Optics and Photonics},
    publisher = {SPIE},
    pages = {114444V},
    year = {2020},
    doi = {10.1117/12.2561351},
    URL = {https://doi.org/10.1117/12.2561351}
    }

@article{Gruber_2014,
    doi = {10.1088/0067-0049/211/1/12},
    url = {https://dx.doi.org/10.1088/0067-0049/211/1/12},
    year = {2014},
    month = {feb},
    publisher = {The American Astronomical Society},
    volume = {211},
    number = {1},
    pages = {12},
    author = {David Gruber and Adam Goldstein and Victoria Weller von Ahlefeld and P. Narayana Bhat and Elisabetta Bissaldi and Michael S. Briggs and Dave Byrne and William H. Cleveland and Valerie Connaughton and Roland Diehl and Gerald J. Fishman and Gerard Fitzpatrick and Suzanne Foley and Melissa Gibby and Misty M. Giles and Jochen Greiner and Sylvain Guiriec and Alexander J. van der Horst and Andreas von Kienlin and Chryssa Kouveliotou and Emily Layden and Lin Lin and Charles A. Meegan and Sinéad McGlynn and William S. Paciesas and Vèronique Pelassa and Robert D. Preece and Arne Rau and Colleen A. Wilson-Hodge and Shaolin Xiong and George Younes and Hoi-Fung Yu},
    title = {{THE FERMI GBM GAMMA-RAY BURST SPECTRAL CATALOG: FOUR YEARS OF DATA}},
    journal = {The Astrophysical Journal Supplement Series},
    }

@article{von_Kienlin_2014,
    doi = {10.1088/0067-0049/211/1/13},
    url = {https://dx.doi.org/10.1088/0067-0049/211/1/13},
    year = {2014},
    month = {feb},
    publisher = {The American Astronomical Society},
    volume = {211},
    number = {1},
    pages = {13},
    author = {Andreas von Kienlin and Charles A. Meegan and William S. Paciesas and P. N. Bhat and Elisabetta Bissaldi and Michael S. Briggs and J. Michael Burgess and David Byrne and Vandiver Chaplin and William Cleveland and Valerie Connaughton and Andrew C. Collazzi and Gerard Fitzpatrick and Suzanne Foley and Melissa Gibby and Misty Giles and Adam Goldstein and Jochen Greiner and David Gruber and Sylvain Guiriec and Alexander J. van der Horst and Chryssa Kouveliotou and Emily Layden and Sheila McBreen and Sinéad McGlynn and Veronique Pelassa and Robert D. Preece and Arne Rau and Dave Tierney and Colleen A. Wilson-Hodge and Shaolin Xiong and George Younes and Hoi-Fung Yu},
    title = {{THE SECOND FERMI GBM GAMMA-RAY BURST CATALOG: THE FIRST FOUR YEARS}},
    journal = {The Astrophysical Journal Supplement Series},
    }

@article{Bhat_2016,
    doi = {10.3847/0067-0049/223/2/28},
    url = {https://dx.doi.org/10.3847/0067-0049/223/2/28},
    year = {2016},
    month = {apr},
    publisher = {The American Astronomical Society},
    volume = {223},
    number = {2},
    pages = {28},
    author = {P. Narayana Bhat and Charles A. Meegan and Andreas von Kienlin and William S. Paciesas and Michael S. Briggs and J. Michael Burgess and Eric Burns and Vandiver Chaplin and William H. Cleveland and Andrew C. Collazzi and Valerie Connaughton and Anne M. Diekmann and Gerard Fitzpatrick and Melissa H. Gibby and Misty M. Giles and Adam M. Goldstein and Jochen Greiner and Peter A. Jenke and R. Marc Kippen and Chryssa Kouveliotou and Bagrat Mailyan and Sheila McBreen and Veronique Pelassa and Robert D. Preece and Oliver J. Roberts and Linda S. Sparke and Matthew Stanbro and Péter Veres and Colleen A. Wilson-Hodge and Shaolin Xiong and George Younes and Hoi-Fung Yu and Binbin Zhang},
    title = {{THE THIRD FERMI GBM GAMMA-RAY BURST CATALOG: THE FIRST SIX YEARS}},
    journal = {The Astrophysical Journal Supplement Series},
}

@article{Villela_2019,
    author = {Villela, Thyrso and Costa, Cesar A. and Brandão, Alessandra M. and Bueno, Fernando T. and Leonardi, Rodrigo},
    title = {{Towards the Thousandth CubeSat: A Statistical Overview}},
    journal = {International Journal of Aerospace Engineering},
    volume = {2019},
    number = {1},
    pages = {5063145},
    doi = {https://doi.org/10.1155/2019/5063145},
    url = {https://onlinelibrary.wiley.com/doi/abs/10.1155/2019/5063145},
    eprint = {https://onlinelibrary.wiley.com/doi/pdf/10.1155/2019/5063145},
    year = {2019}
    }

@article{Guo_2014,
    title = {{Statistical analysis and modelling of small satellite reliability}},
    journal = {Acta Astronautica},
    volume = {98},
    pages = {97-110},
    year = {2014},
    issn = {0094-5765},
    doi = {https://doi.org/10.1016/j.actaastro.2014.01.018},
    url = {https://www.sciencedirect.com/science/article/pii/S0094576514000319},
    author = {Jian Guo and Liora Monas and Eberhard Gill}
    }

@article{ Ghirlanda_2024,
	author = {{Ghirlanda}, G and {Nava, L.} and {Salafia, O.} and {Fiore, F.} and {Campana, R.} and {Salvaterra, R.} and {Sanna, A.} and {Leone, W.} and {Evangelista, Y.} and {Dilillo, G.} and {Puccetti, S.} and {Santangelo, A.} and {Trenti, M.} and {Guzmán, A.} and {Hedderman, P.} and {Amelino-Camelia, G.} and {Barbera, M.} and {Baroni, G.} and {Bechini, M.} and {Bellutti, P.} and {Bertuccio, G.} and {Borghi, G.} and {Brandonisio, A.} and {Burderi, L.} and {Cabras, C.} and {Chen, T.} and {Citossi, M.} and {Colagrossi, A.} and {Crupi, R.} and {De Cecio, F.} and {Dedolli, I.} and {Del Santo, M.} and {Demenev, E.} and {Di Salvo, T.} and {Ficorella, F.} and {Gačnik, D.} and {Gandola, M.} and {Gao, N.} and {Gomboc, A.} and {Grassi, M.} and {Iaria, R.} and {La Rosa, G.} and {Lo Cicero, U.} and {Malcovati, P.} and {Manca, A.} and {Marchesini, E. J.} and {Maselli, A.} and {Mele, F.} and {Nogara, P.} and {Pepponi, G.} and {Perri, M.} and {Picciotto, A.} and {Pirrotta, S.} and {Prinetto, J.} and {Quirino, M.} and {Riggio, A.} and {Řípa, J.} and {Russo, F.} and {Selčan, D.} and {Silvestrini, S.} and {Sottile, G.} and {Thomas, M. L.} and {Tiberia, A.} and {Trevisan, S.} and {Troisi, I.} and {Tsvetkova, A.} and {Vacchi, A.} and {Werner, N.} and {Zanotti, G.} and {Zorzi, N.}},
	title = {{HERMES: Gamma-ray burst and gravitational wave counterpart hunter}},
	DOI= "10.1051/0004-6361/202450006",
	url= "https://doi.org/10.1051/0004-6361/202450006",
	journal = {A\&A},
	year = 2024,
	volume = 689,
	pages = "A175",
}

@ARTICLE{del_Castillo_2024,
      title = {{Unlocking the Potential of Small Satellites: TheMIS's Active Cooling Technology on the SpIRIT Mission}}, 
      author={Miguel Ortiz del Castillo and Clint Therakam and Jack McRobbie and Andrew Woods and Robert Mearns and Simon Barraclough and Stephen Catsamas and Mika Ohkawa and Jonathan Morgan and Airlie Chapman and Michele Trenti},
      year={2024},
      eprint={2407.14031},
      journal={arxiv e-prints},
      archivePrefix={arXiv},
      primaryClass={astro-ph.IM},
      url={https://arxiv.org/abs/2407.14031}, 
}

@inproceedings{del_Castillo_2024b,
	title = {Mitigating {Challenges} of the {Space} {Environment} for {Onboard} {Artificial} {Intelligence}: {Design} {Overview} of the {Imaging} {Payload} on {SpIRIT}},
	issn = {2160-7516},
	shorttitle = {Mitigating {Challenges} of the {Space} {Environment} for {Onboard} {Artificial} {Intelligence}},
	url = {https://ieeexplore.ieee.org/document/10678148},
	doi = {10.1109/CVPRW63382.2024.00672},
	urldate = {2026-07-20},
	booktitle = {2024 {IEEE}/{CVF} {Conference} on {Computer} {Vision} and {Pattern} {Recognition} {Workshops} ({CVPRW})},
	author = {del Castillo, Miguel Ortiz and Morgan, Jonathan and McRobbie, Jack and Therakam, Clint and Joukhadar, Zaher and Mearns, Robert and Barraclough, Simon and Sinnott, Richard and Woods, Andrew and Bayliss, Chris and Ehinger, Kris and Rubinstein, Ben and Bailey, James and Chapman, Airlie and Trenti, Michele},
	month = jun,
	year = {2024},
	note = {ISSN: 2160-7516},
	pages = {6789--6798},
}

@inproceedings{Evangelista_2024,
    author = {Y. Evangelista and F. Fiore and R. Campana and G. Baroni and F. Ceraudo and G. Della Casa and E. Demenev and G. Dilillo and M. Fiorini and G. Ghirlanda and M. Grassi and A. Guzm{\'a}n and P. Hedderman and E. J. Marchesini and G. Morgante and F. Mele and L. Nava and P. Nogara and A. Nuti and S. Pliego Caballero and I. Rashevskaya and F. Russo and G. Sottile and M. Lavagna and A. Colagrossi and S. Silvestrini and M. Quirino and M. Bechini and A. Brandonisio and F. De Cecio and A. Dottori and I. Troisi and R. Bertacin and P. Bellutti and G. Bertuccio and L. Burderi and T. Chen and M. Citossi and T. Di Salvo and M. Feroci and F. Ficorella and N. Gao and C. Grappasonni and C. Labanti and G. La Rosa and W. Leone and P. Malcovati and B. Negri and G. Pepponi and M. Perri and R. Piazzolla and A. Picciotto and S. Pirrotta and S. Puccetti and A. Rashevsky and A. Riggio and M. Rinaldi and A. Sanna and A. Santangelo and C. Tenzer and A. Tiberia and M. Trenti and S. Trevisan and A. Vacchi and S. Xiong and G. Zampa and N. Zampa and S. Zhang and N. Zorzi and J. Ripa and N. Werner},
    title = {{The HERMES (High Energy Rapid Modular Ensemble of Satellites) Pathfinder mission}},
    volume = {13093},
    booktitle = {{Space Telescopes and Instrumentation 2024: Ultraviolet to Gamma Ray}},
    editor = {Jan-Willem A. den Herder and Shouleh Nikzad and Kazuhiro Nakazawa},
    organization = {International Society for Optics and Photonics},
    publisher = {SPIE},
    pages = {130931Z},
    year = {2024},
    doi = {10.1117/12.3018259},
    URL = {https://doi.org/10.1117/12.3018259}
    }

@ARTICLE{Mearns_2024,
      title = {{Characterisation of SATCOM Networks for Rapid Message Delivery: Early In-Orbit Results}}, 
      author={Robert Mearns and Airlie Chapman and Michele Trenti},
      year={2024},
      journal = {arXiv e-prints},
      volume={1},
      pages={2407.19623},
      archivePrefix={arXiv},
      primaryClass={astro-ph.IM},
      url={https://arxiv.org/abs/2407.19623}, 
}

@ARTICLE{Dilillo_2024,
      title = {{The ground calibration of the HERMES-Pathfinder payload flight models}}, 
      author={G. Dilillo and E. J. Marchesini and G. Baroni and G. Della Casa and R. Campana and Y. Evangelista and A. Guzmán and P. Hedderman and P. Bellutti and G. Bertuccio and F. Ceraudo and M. Citossi and D. Cirrincione and I. Dedolli and E. Demenev and M. Feroci and F. Ficorella and M. Fiorini and M. Gandola and M. Grassi and G. La Rosa and G. Lombardi and P. Malcovati and F. Mele and P. Nogara and A. Nuti and M. Perri and S. Pliego-Caballero and S. Pirrotta and S. Puccetti and I. Rashevskaya and F. Russo and G. Sottile and C. Tenzer and M. Trenti and S. Trevisan and A. Vacchi and G. Zampa and N. Zampa and F. Fiore},
      year={2024},
      journal={arxiv e-prints},
      parges={arXiv:2410.06056},
      archivePrefix={arXiv},
      primaryClass={astro-ph.IM},
      url={https://arxiv.org/abs/2410.06056}, 
}

@article{Matzka_2021,
    author = {Matzka, J. and Stolle, C. and Yamazaki, Y. and Bronkalla, O. and Morschhauser, A.},
    title = {{The Geomagnetic Kp Index and Derived Indices of Geomagnetic Activity}},
    journal = {Space Weather},
    volume = {19},
    number = {5},
    pages = {e2020SW002641},
    doi = {https://doi.org/10.1029/2020SW002641},
    url = {https://agupubs.onlinelibrary.wiley.com/doi/abs/10.1029/2020SW002641},
    eprint = {https://agupubs.onlinelibrary.wiley.com/doi/pdf/10.1029/2020SW002641},
    note = {e2020SW002641 2020SW002641},
    year = {2021}
    }

@ARTICLE{Sigismondi_2025,
       author = {{Sigismondi}, Costantino},
        title = {{Flares e aurorae dalla regione attiva AR 4274}},
      journal = {Gerbertvs, International Academic Publication on History of Medieval Science},
         year = 2025,
        month = nov,
       volume = {22},
        pages = {75-90},
       adsurl = {https://ui.adsabs.harvard.edu/abs/2025Gerb...22...75S}
}

@ARTICLE{Ripa_2026,
    author = {{Ripa}, Jakub and {Dafcikova}, Marianna and {Pal}, Andras and {Werner}, Norbert and {Ohno}, Masanori and {Meszaros}, Laszlo and {Munz}, Filip and {Csak}, Balazs and {Galgoczi}, Gabor and {Husarikova}, Nikola and {Vitek}, Tomas and {Kosik}, Pavel and {Duriskova}, Michaela and {Kolar}, Martin and {Szakszonova}, Lea and {Pazderka}, Michal and {Hroch}, Filip and {Topinka}, Martin and {Fukazawa}, Yasushi and {Takahashi}, Hiromitsu and {Mizuno}, Tsunefumi and {Yokota}, Masato and {Breuer}, Jean-Paul and {Nakazawa}, Kazuhiro and {Odaka}, Hirokazu and {Ichinohe}, Yuto and {Hanak}, Peter and {smelko}, Miroslav and {Vertat}, Ivo and {Urbanec}, Tomas and {Povalac}, Ales and {Kasal}, Miroslav and {Kapus}, Jakub and {Hudec}, Jan and {Frajt}, Marcel and {Rezenov}, Maksim and {Daniel}, Vladimir and {Svoboda}, Petr and {Dudas}, Juraj and {Sabol}, Martin and {Laszlo}, Robert and {Koleda}, Martin and {Chang}, Hsiang-Kuang and {Liu}, Tsung-Che and {Lin}, Chih-Hsun and {Hu}, Chin-Ping and {Tsao}, Che-Chih and {Sen}, Kaustubha and {Wu}, Chih-En and {Tohuvavohu}, Aaron and {Sivanandam}, Suresh and {Barnet}, Mark},
    title = {{GRBAlpha, VZLUSAT-2 and GRBBeta -- GRB observations with CubeSats}},
    journal = {arXiv e-prints},
    year = 2026,
    month = jan,
    eid = {arXiv:2601.16609},
    pages = {arXiv:2601.16609},
    doi = {10.48550/arXiv.2601.16609},
    archivePrefix = {arXiv},
    eprint = {2601.16609},
    primaryClass = {astro-ph.HE},
    adsurl = {https://ui.adsabs.harvard.edu/abs/2026arXiv260116609R}
}

@article{Colosimo_2024,
   title = {{Expected Gamma-Ray Burst Detection Rates and Redshift Distributions for the BlackCAT CubeSat Mission}},
   volume={969},
   ISSN={1538-4357},
   url={http://dx.doi.org/10.3847/1538-4357/ad4f8b},
   DOI={10.3847/1538-4357/ad4f8b},
   number={2},
   journal={The Astrophysical Journal},
   publisher={American Astronomical Society},
   author={Colosimo, Joseph M. and Fox, Derek B. and Falcone, Abraham D. and Palmer, David M. and Hancock, Frederic and Betts, Michael and Bevidas, William A. and Buffington, Jacob C. and Burrows, David N. and Catlin, Zachary and Emeigh, Timothy and Forstmeier, Thomas and Nizam, Kadri M. and Reichard, Collin and Scigliani, Ana C. and Stone, Lukas R. and Thornton, Ian and Wages, Mitchell and Washington, Daniel and Zugger, Michael E.},
   year={2024},
   month=July, pages={138} }

@article{Franel_2026,
   title = {{Gamma-RayBurst Polarimetry with the COMCUBE-S CubeSat Swarm—Design and Performance Simulations}},
   volume={9},
   ISSN={2571-712X},
   url={http://dx.doi.org/10.3390/particles9010013},
   DOI={10.3390/particles9010013},
   number={1},
   journal={Particles},
   publisher={MDPI AG},
   author={Franel, Nathan and Tatischeff, Vincent and Murphy, David and Ulyanov, Alexey and McKenna, Caimin and Hanlon, Lorraine and Baranwal, Prerna and Beigbeder, Christophe and Claret, Arnaud and Cojocari, Ion and de Séréville, Nicolas and Dosme, Nicolas and Doumayrou, Eric and Georgieva, Mariya and Hamadache, Clarisse and Hankache, Sally and Jeglot, Jimmy and Kiss, Mózsi and Ky, Beng-Yun and Lafage, Vincent and Laurent, Philippe and Le Galliard, Christine and Mangan, Joseph and Meuris, Aline and Pearce, Mark and Peyré, Jean and Poitaya, Arjun and Renaud, Diana and Saussac, Arnaud and Varun, Varun and Vecchio, Matias and Wade, Colin},
   year={2026},
   month=Feb, pages={13} }

@article{Dafcikova_2026,
    doi = {10.3847/1538-4365/ae9c3b},
    url = {https://doi.org/10.3847/1538-4365/ae9c3b},
    year = {2026},
    month = {sep},
    publisher = {The American Astronomical Society},
    volume = {286},
    number = {2},
    pages = {45},
    author = {Dafčíková, Marianna and Řípa, Jakub and Pál, András and Werner, Norbert and Ďuríšková, Michaela and Fukazawa, Yasushi and Kolář, Martin and Mészáros, László and Münz, Filip and Ohno, Masanori and Szakszonová, Lea and Takahashi, Hiromitsu and Yokota, Masato and Breuer, Jean-Paul and Chang, Hsiang-Kuang and Csák, Balázs and Dániel, Vladimír and Dudáš, Juraj and Frajt, Marcel and Galgóczi, Gábor and Hanák, Peter and Hroch, Filip and Hu, Chin-Ping and Hudec, Jan and Husáriková, Nikola and Ichinohe, Yuto and Kapuš, Jakub and Kasal, Miroslav and Koleda, Martin and László, Róbert and Lin, Chih-Hsun and Liu, Tsung-Che and Mizuno, Tsunefumi and Nakazawa, Kazuhiro and Odaka, Hirokazu and Pazderka, Michal and Povalač, Aleš and Rezenov, Maksim and Sabol, Martin and Sen, Kaustubha and Šmelko, Miroslav and Svoboda, Petr and Topinka, Martin and Tsao, Che-Chih and Urbanec, Tomáš and Veřtát, Ivo and Vítek, Tomáš and Wu, Chih-En},
    title = {{The Complete Catalog of Gamma-Ray Transients Observed by GRBAlpha and VZLUSAT-2 CubeSat Missions}},
    journal = {The Astrophysical Journal Supplement Series},
}

@INPROCEEDINGS{Adams_2022,
       author = {{Adams}, David and {Content}, Robert and {Lawrence}, Jon and {McGregor}, Helen and {Horton}, Anthony and {Ireland}, Mike and {Spitler}, Lee and {Zhelem}, Ross and {Greiner}, Jochen and {Klose}, Sylvio and {Laux}, Uwe and {Trenti}, Michele},
        title = {{Skyhopper CubeSat: a multi-band NIR telescope for precise intensity measurements}},
    booktitle = {{Space Telescopes and Instrumentation 2022: Optical, Infrared, and Millimeter Wave}},
         year = 2022,
       editor = {{Coyle}, Laura E. and {Matsuura}, Shuji and {Perrin}, Marshall D.},
       series = {Society of Photo-Optical Instrumentation Engineers (SPIE) Conference Series},
       volume = {12180},
        month = aug,
          eid = {121802Y},
        pages = {121802Y},
          doi = {10.1117/12.2631696},
       adsurl = {https://ui.adsabs.harvard.edu/abs/2022SPIE12180E..2YA}
}

@INPROCEEDINGS{Trenti_2021,
       author = {{Trenti}, Michele},
        title = {{Tiny but powerful: Opportunities for rapid-response infrared observations from CubeSats}},
    booktitle = {{43rd COSPAR Scientific Assembly. Held 28 January - 4 February}},
         year = 2021,
       volume = {43},
        month = jan,
          eid = {1532},
        pages = {1532},
       adsurl = {https://ui.adsabs.harvard.edu/abs/2021cosp...43E1532T}
}

@article{Zangl_2015,
    author = {Zängl, Günther and Reinert, Daniel and Rípodas, Pilar and Baldauf, Michael},
    title = {{The ICON (ICOsahedral Non-hydrostatic) modelling framework of DWD and MPI-M: Description of the non-hydrostatic dynamical core}},
    journal = {Quarterly Journal of the Royal Meteorological Society},
    volume = {141},
    number = {687},
    pages = {563-579},
    doi = {https://doi.org/10.1002/qj.2378},
    url = {https://rmets.onlinelibrary.wiley.com/doi/abs/10.1002/qj.2378},
    eprint ={https://rmets.onlinelibrary.wiley.com/doi/pdf/10.1002/qj.2378},
    year = {2015}
}

@ARTICLE{Jacklin_2019,
       author = {{Jacklin}, Stephen A.},
        title = {{Small-Satellite Mission Failure Rates}},
 journal = {NASA Technical Memorandum, NASA/STI Accession number: 20190002705},
         year = 2019,
        month = mar,
        pages = {2705},
       adsurl = {https://ui.adsabs.harvard.edu/abs/2019ntrs.rept02705J}
}

@article{Ruixin_2026,
    author = {Wen, Ruixin and Morgan, Jonathan and McRobbie, Jack and Mearns, Robert and del Castillo, Miguel Ortiz and Trenti, Michele and Chapman, Airlie},
    title = {{Simultaneous Magnetic Dipole and Inertia Estimation for Nano-Satellites Using Dual Filtering}},
    journal = {Journal of Spacecraft and Rockets},
    volume = {0},
    number = {0},
    pages = {1-8},
    year = {2026},
    doi = {10.2514/1.A36596},
    URL = {https://doi.org/10.2514/1.A36596},
    eprint = {https://doi.org/10.2514/1.A36596}
}

@ARTICLE{Foo_2025,
      author={Foo, Kai Jie Ethan and Tissera, Mihindukulasooriya Sheral Crescent and Low, Kay Soon and Srivastava, Ankit},
      journal={IEEE Access}, 
      title = {{FLITESIM: A Comprehensive Verification and Validation Environment for Small Satellite Attitude Determination and Control Systems}}, 
      year={2025},
      volume={13},
      number={},
      pages={109069-109086},
      doi={10.1109/ACCESS.2025.3582340}}

@article{Gandola_2021,
    doi = {10.1088/1748-0221/16/12/T12013},
    url = {https://doi.org/10.1088/1748-0221/16/12/T12013},
    year = {2021},
    month = {dec},
    publisher = {IOP Publishing},
    volume = {16},
    number = {12},
    pages = {T12013},
    author = {Gandola, M. and Mele, F. and Grassi, M. and Malcovati, P. and Bertuccio, G.},
    title = {{Multi-chip front-end electronics LYRA for X and $\gamma$ Ray detector for HERMES mission}},
    journal = {Journal of Instrumentation},
    }

@article{Dilillo_2024b,
    doi = {10.3847/1538-4357/ad15ff},
    url = {https://doi.org/10.3847/1538-4357/ad15ff},
    year = {2024},
    month = {feb},
    publisher = {The American Astronomical Society},
    volume = {962},
    number = {2},
    pages = {137},
    author = {Dilillo, Giuseppe and Ward, Kes and Eckley, Idris A. and Fearnhead, Paul and Crupi, Riccardo and Evangelista, Yuri and Vacchi, Andrea and Fiore, Fabrizio},
    title = {{Gamma-Ray Burst Detection with Poisson-FOCuS and Other Trigger Algorithms}},
    journal = {The Astrophysical Journal},
    }

@inproceedings{Baroni_2026,
    author = {G. Baroni and R. Campana and Y. Evangelista and A. Guzm{\'a}n and P. Hedderman and E. J. Marchesini and G. Dilillo and G. Della Casa and F. Ceraudo and M. Trenti and J. McRobbie and R. Mearns and M. Ortiz del Castillo and M. Thomas and Y. Tao and S. Barraclough and A. Chapman and S. Pirrotta and S. Puccetti and M. Perri and A. Santangelo and T. Fagotto and S. Trevisan and M. Citossi and F. Fiore and W. Leone and G. Bertuccio and F. Mele and P. Malcovati and M. Grassi and E. Demenev and P. Bellutti and G. Pepponi and P. Nogara and F. Russo and G. Sottile and G. La Rosa and G. Zampa and N. Zampa and T. Chen and N. Gao and S. Xiong and S. Zhang and S. Yi},
    title = {{In-flight performance and observations of the high-energy HERMES payload onboard SpIRIT and HERMES-PF}},
    volume = {14146},
    booktitle = {{Space Telescopes and Instrumentation 2026: Ultraviolet to Gamma Ray}},
    editor = {Shouleh Nikzad and Kazuhiro Nakazawa and Marco Feroci},
    organization = {International Society for Optics and Photonics},
    publisher = {SPIE},
    pages = {141464Q},
    year = {2026},
    doi = {10.1117/12.3103643},
    URL = {https://doi.org/10.1117/12.3103643}
    }

@inproceedings{Guzman_2020,
    author = {A. Guzman and S. Pliego and J. Bayer and Y. Evangelista and G. La Rosa and G. Sottile and S. Curzel and R. Campana and F. Fiore and F. Fuschino and A. Colagrossi and M. Fiorito and P. Nogara and R. Piazzolla and F. Russo and A. Santangelo and C. Tenzer},
    title = {{The Payload Data Handling Unit (PDHU) on-board the HERMES-TP and HERMES-SP CubeSat Missions}},
    volume = {11444},
    booktitle = {{Space Telescopes and Instrumentation 2020: Ultraviolet to Gamma Ray}},
    editor = {Jan-Willem A. den Herder and Shouleh Nikzad and Kazuhiro Nakazawa},
    organization = {International Society for Optics and Photonics},
    publisher = {SPIE},
    pages = {1144450},
    year = {2020},
    doi = {10.1117/12.2562325},
    URL = {https://doi.org/10.1117/12.2562325}
    }

@ARTICLE{Schneidman_2006,
       author = {{Schneidman}, Elad and {Berry}, Michael J. and {Segev}, Ronen and {Bialek}, William},
        title = {{Weak pairwise correlations imply strongly correlated network states in a neural population}},
      journal = {\nat},
         year = 2006,
        month = apr,
       volume = {440},
       number = {7087},
        pages = {1007-1012},
          doi = {10.1038/nature04701},
archivePrefix = {arXiv},
       eprint = {q-bio/0512013},
 primaryClass = {q-bio.NC},
       adsurl = {https://ui.adsabs.harvard.edu/abs/2006Natur.440.1007S}
}

@INPROCEEDINGS{Campana_2022,
       author = {{Campana}, Riccardo and {Baroni}, Giulia and {Della Casa}, Giovanni and {Dilillo}, Giuseppe and {Marchesini}, Ezequiel J. and {Ceraudo}, Francesco and {Guzm{\'a}n}, Alejandro and {Hedderman}, Paul and {Evangelista}, Yuri},
        title = {{Calibration of the first detector flight models for the HERMES constellation and the SpIRIT mission}},
    booktitle = {{Space Telescopes and Instrumentation 2022: Ultraviolet to Gamma Ray}},
         year = 2022,
       editor = {{den Herder}, Jan-Willem A. and {Nikzad}, Shouleh and {Nakazawa}, Kazuhiro},
       series = {Society of Photo-Optical Instrumentation Engineers (SPIE) Conference Series},
       volume = {12181},
        month = aug,
          eid = {121815K},
        pages = {121815K},
          doi = {10.1117/12.2629031},
archivePrefix = {arXiv},
       eprint = {2210.13860},
 primaryClass = {astro-ph.IM},
       adsurl = {https://ui.adsabs.harvard.edu/abs/2022SPIE12181E..5KC}
}

@INPROCEEDINGS{Guzman_2024,
       author = {{Guzman}, A. and {Hedderman}, P. and {Klawin}, M. and {Evangelista}, Y. and {Campana}, R. and {Pliego-Caballero}, S. and {Nuti}, A. and {Marchesini}, E. and {Fiore}, F. and {Santangelo}, A.},
        title = {{The on-board scientific software of the HERMES missions}},
    booktitle = {{Space Telescopes and Instrumentation 2024: Ultraviolet to Gamma Ray}},
         year = 2024,
       editor = {{den Herder}, Jan-Willem A. and {Nikzad}, Shouleh and {Nakazawa}, Kazuhiro},
       series = {Society of Photo-Optical Instrumentation Engineers (SPIE) Conference Series},
       volume = {13093},
        month = aug,
          eid = {130936I},
        pages = {130936I},
          doi = {10.1117/12.3019145},
       adsurl = {https://ui.adsabs.harvard.edu/abs/2024SPIE13093E..6IG}
}

@INPROCEEDINGS{Gandola_2019,
    author={Gandola, Massimo and Grassi, Marco and Mele, Filippo and Malcovati, Piero and Bertuccio, Giuseppe},
    booktitle = {{2019 IEEE Nuclear Science Symposium and Medical Imaging Conference (NSS/MIC)}}, 
    title = {{LYRA: A Multi-Chip ASIC Designed for HERMES X and Gamma Ray Detector}}, 
    year={2019},
    volume={},
    number={},
    pages={1-3},
    doi={10.1109/NSS/MIC42101.2019.9059616}}

@INPROCEEDINGS{Grassi_2020,
  author={Grassi, M. and Gandola, M. and Mele, F. and Bertuccio, G. and Malcovati, P. and Fuschino, F. and Campana, R. and Labanti, C. and Fiorini, M. and Evangelista, Y. and Piazzolla, R. and Feroci, M. and Zampa, G. and Zampa, N. and Rachevski, A. and Bellutti, P. and Borghi, G. and Demenev, E. and Ficorella, F. and Picciotto, A. and Zorzi, N. and Rashevskaya, I. and Vacchi, A. and Fiore, F. and Burderi, L.},
  booktitle = {{2020 IEEE International Instrumentation and Measurement Technology Conference (I2MTC)}}, 
  title = {{X-/Gamma-Ray Detection Instrument for the HERMES Nano-Satellites Based on SDDs Read-Out by the LYRA Mixed-Signal ASIC Chipset}}, 
  year={2020},
  volume={},
  number={},
  pages={1-6},
  doi={10.1109/I2MTC43012.2020.9129520}}

@article{Ceraudo_2022,
    title = {{Radiation-induced effects on the RIGEL ASIC}},
    journal = {Nuclear Instruments and Methods in Physics Research Section A: Accelerators, Spectrometers, Detectors and Associated Equipment},
    volume = {1037},
    pages = {166903},
    year = {2022},
    issn = {0168-9002},
    doi = {https://doi.org/10.1016/j.nima.2022.166903},
    url = {https://www.sciencedirect.com/science/article/pii/S0168900222003631},
    author = {F. Ceraudo and I. Dedolli and D. Cirrincione and E. {Del Monte} and F. Mele and F. Ambrosino and P. Bellutti and G. Bertuccio and G. Borghi and R. Campana and M. Caselle and Y. Evangelista and M. Feroci and F. Ficorella and M. Fiorini and F. Fuschino and M. Gandola and M. Grassi and C. Labanti and P. Loffredo and P. Malcovati and A. Picciotto and A. Rachevski and I. Rashevskaya and A. Tobia and A. Vacchi and A. Volpe and G. Zampa and N. Zampa and N. Zorzi},
}

\appendix

\section{HERMES Operations} \label{sec: HERMES Operations Supersection}
    \setcounter{figure}{7}

    \subsection{Payload operations and on-orbit performance} \label{sec: HERMES Operations}
        
        The HERMES software is designed on the basis of a finite-state machine model. To commence data collection activities the instrument must be cycled through four operational modes to manage the safe voltage ramp-up and stabilisation steps (OFF $\rightarrow$ STANDBY $\rightarrow$ READY $\rightarrow$ IDLE) before entering data collection mode (OBS). The same sequence of state transitions should nominally be followed in reverse order to power down the instrument. Each of these state transitions required an individual command to the instrument in accordance with the state transition timings presented in \autoref{fig:HERMES flow diagram}. For a full description of the HERMES state machine, see \citet{Guzman_2020, Fiore_2022, Guzman_2024}. The operational framework for avoiding unsafe HERMES operations within the electron belts and the SAA is discussed in \autoref{app: HERMES Operations Planning and Execution}.
        
        We note that during the first months of commissioning the HERMES observing campaign, the nominal timing of these state transitions were each conservatively set at least $10\;$s higher than shown here, and were optimised as operational cadence increased. Issuing a `GO TO OBS' command would be accompanied by a duration (in seconds) for the observation, after which the instrument would nominally automatically return to IDLE mode (after the additional OBS $\rightarrow$ IDLE wait time). Before issuing another state transition command, the observational software would query the state of the instrument to ensure that the state transition had executed successfully. Conservatively, on SpIRIT any deviation from expectations in these state transitions (i.e., if the mode was queried and the instrument was still in the previous mode) would trigger an emergency shutdown of the instrument. Only after a successful confirmation of the state transition would the next state transition command be issued. 
    
        \begin{figure}
            \centering
            \includegraphics[width=0.9\linewidth]{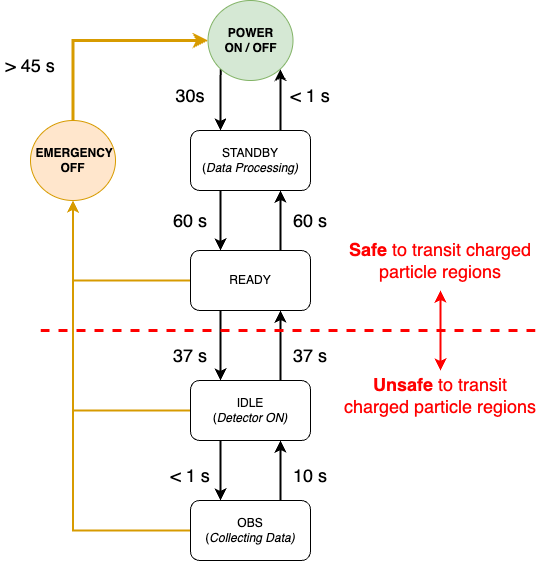}
            \caption{Diagram showing relevant aspects of the HERMES state machine as operated on SpIRIT, illustrating the process for cycling the HERMES instrument up into the data collection mode `OBS'. For simplicity, some internal states of the instrument are not presented in this diagram; for more information, see \citet{Guzman_2020, Fiore_2022, Guzman_2024}. Each arrow on this diagram (except for the OBS $\rightarrow$ IDLE step, which is nominally automatic) represents a 'state-change' command sent to the HERMES instrument via the SpIRIT PMS. The annotated numbers next to each arrow denote the required wait time (in seconds) after issuing a given state transition command to allow for power lines to be switched on or voltage ramp-ups to be completed. The $30$ second wait time to go from OFF to STANDBY reflects the time needed to perform instrument health checks, not the intrinsic boot time of the payload. The red dashed line denotes a conceptual boundary in the flow diagram to highlight states that HERMES \textit{must not} occupy when it is transiting the electron belts or the SAA.}
            \label{fig:HERMES flow diagram}
        \end{figure}
    
        HERMES operations on board SpIRIT featured several notable differences in payload operations compared to that of the HERMES technologic/scientific pathfinder constellation. These differences emerged both from SpIRIT's launch date preceding that of the HERMES TP/SP constellation (resulting in SpIRIT flying with an earlier version of the flight software) as well as the need to accommodate differences between the SpIRIT PMS and the HERMES spacecraft on-board computer.
        
        Following the launch of SpIRIT and the time dedicated to the commissioning of all the main mission subsystems, it was decided not to perform the commissioning activities related to the on-board HERMES GRB triggering algorithm. Due to the noise spikes described in \autoref{sec:Short-Duration Transient Search}, commissioning the HERMES GRB trigger would have required performing a large number of observations (and downlinking large volumes of data) to optimise the algorithm parameters, thus significantly reducing the time dedicated to scientific data acquisition. Considering this, the HERMES payload design authority decided not to activate the on-board trigger functionality, which was thus not operational on SpIRIT.
        
        Additionally, early in the commissioning of the observing campaign the HERMES instrument began exhibiting an anomaly when attempting to return from OBS mode into IDLE (see discussion in \autoref{sec: GRB Monitoring Campaign Commissioning}), which led to the operational decision to ensure that the HERMES SD cards never contained more than $\approx 2000$ unique files across its file system. Given the instrument generated two photon list files for each second of observation, this imposed a maximum duration of any given observation of $\sim 15$ minutes (allowing for a buffer of $\sim 200$ telemetry-logging and configuration files necessary for payload operations). While it was in-principle possible to patch this specific functionality with the improved software developed and implemented for the HERMES TP/SP constellation post launch of SpIRIT, a mission level risk-assessment process with all relevant stakeholders determined that an in-flight update to achieve a slight increase in maximum observing duration did not outweigh the potential risks of critical failures and the additional resources required to develop, test and execute the patch. Instead, it was determined to operate the instrument with the conservative maximum observation duration of $15$ minutes. 
    
    \subsection{Observing campaign design} \label{app: HERMES Operations Planning and Execution}

        Nominally, each orbit of HERMES observations consists of two `observation' phases, and two `file processing' phases, each of which were executed as independent operations. This had a number of benefits over a single continuous operations loop; it simplified operations development into independently testable modules, it allowed each module to make full use of limited spacecraft resources (e.g., memory, file handling, variable namespace), it improved operational reliability by performing a full power cycle of all payloads after each operation guaranteeing that all payloads began the operation in a known state, it prevented potential memory leaks across concurrent operations, and it improved the overall redundancy of operations against software anomalies as any script errors would only result in the loss of a single equatorial pass instead of the entire day of observations. This segmentation of HERMES activities was also practical from the broader perspective of the SpIRIT mission, allowing HERMES observations to be scheduled around other payload activities without substantial operational overhead or impact on the accomplishment of the various SpIRIT's mission goals outside of high energy astronomy.
        
        HERMES observation scripts were scheduled to begin a few minutes before SpIRIT exited a region of high particle background, allowing the spacecraft to boot HERMES and Mercury payloads and perform the necessary health checks and housekeeping without wasting potential observing time. Each operation would load a timestamped configuration file to determine the safe start and end times of any given observation attempt (encoding the times that SpIRIT exited the trailing electron belt, \texttt{SAFE\_T\_START}, and entered the leading electron belt, \texttt{SAFE\_T\_END}). If this configuration file was not found (e.g. because of a file uplink anomaly) the script would terminate before undertaking any payload activities. After exiting the electron belt, SpIRIT would cycle HERMES up to IDLE and then OBS mode, where it would remain for either the full $15-$minute duration, or until SpIRIT came within $60\;$s of \texttt{SAFE\_T\_END}, which would trigger the spacecraft to cycle HERMES back down into READY mode before entering the leading electron belt. Constant redundant checks were made both against \texttt{SAFE\_T\_END} (in case of unexpected program branching leaving the instrument in OBS at an unsafe time) as well as checking for PMS upsets, both of which would trigger an emergency off command to be sent to the HERMES payload to preserve payload longevity. After the PMS rebooted and HERMES was confirmed to be in STANDBY mode, the script would determine whether there was time to rebuild the HERMES state machine and commence another observation before \texttt{SAFE\_T\_END}, otherwise it would terminate early. If the observation completed nominally and no PMS upsets occurred, the payload would be cycled back down into STANDBY mode and safely powered down. To limit the size of telemetry files associated with each observation, attitude information was only recorded while in IDLE or OBS mode at a cadence of once every $\sim 3-5\;$s. After each observation, if the operation sent the `GO TO OBS' mode to the HERMES payload a software flag would be raised which would block further observation attempts until the SD cards were wiped to maintain operational limits on the number of files on the HERMES file system (as per \autoref{sec: HERMES Operations}).
        
        After each observation, a file processing operation would be scheduled to manage the data generated by the instrument. The first activity for this script was to erase all photon list files from the HERMES SD cards (nominally $900$ raw and $900$ filtered photon list files for a $15-$minute observation), after which the script would lower the software flag blocking subsequent observations. During the first observing campaign only SRA files were targeted for downlink, as reliable photon list offloading scripts had not yet been developed (see discussion in \autoref{sec: Platform File System}). After erasing the photon lists from the HERMES SD cards the script would check for new SRA files generated by the last observing run, which could be as few as zero (if PMS upsets prevented all data collection), up to $\sim 3-4$ if the instrument experienced multiple PMS upsets and performed several short observations. These files were managed in a `first in, first out' queue on the spacecraft, where files were offloaded in the order they were generated. Each file would be transferred to the SpIRIT platform computer via a static buffer in PMS flash memory, manually tracking the start and end pointers of the buffer to allow for the future possibility of S-band transmission attempts. If the script detected that the static buffer was almost full, it would transfer all SRA files onto the platform file system and erase the PMS flash before resuming additional file transfers. 
        
        After being transferred from PMS flash to the platform computer, a simple file integrity check would be performed on every SRA file to mitigate against file corruption. The runtime of a full Cyclic Redundancy Check (CRC) calculation in the scripting engine was determined to be unviable for regular file offloading operations. Instead, the size of the file reported by HERMES would be compared to the number of bytes which were transferred onto the platform. Additionally, the binary header of the file would be decoded and compared to the name of the file. If either of these checks failed, the file request would be re-attempted from the beginning, looping indefinitely until the file transfer was successful. These integrity checks appeared to be sufficient to prevent file corruption with all of the SRA files downlinked from the observing campaign. File transfers were constantly monitored for PMS upsets, and if an upset occurred the file transfer would be restarted from the beginning to avoid any data corruption. Instead of being erased every orbit, SRA files were only erased every few days; their generation rate was low enough that a small backlog of SRA files could be accumulated without exceeding the nominal file number limit on the HERMES SD cards. This flexibility in the SRA offloading timeline allowed other payload activities to be scheduled during polar transits without impacting the overall duty cycle of HERMES observations.

    \subsection{Commissioning the observing campaign} \label{sec: GRB Monitoring Campaign Commissioning}
    
        Following the successful downlink of data from the Crab pulsar observation \citep{Leone_2026}, in July 2025 the SpIRIT mission shifted its HERMES operational focus to executing a high cadence X-ray monitoring campaign. This began with an operational effort to understand the impact of PMS upsets (\autoref{sec: PMS Upsets}) on the health and longevity of the HERMES instrument, in particular if such reboots occurred while the HERMES payload was in observing mode. By mid-August, observations were being targeted at a cadence of $\sim 6-7$ observations per day to stress-test file management procedures on board the spacecraft. 
        
        This initial observing run was interrupted on August 26 following the emergence of a HERMES payload anomaly where the instrument would consistently remain in data collecting mode for longer than was commanded. This anomaly halted further data collection activities for $\approx 6$ weeks while the cause of the anomaly was investigated. Analysis of the limited available telemetry identified two potential contributing factors to the observed anomaly: an over-population of the HERMES SD cards (i.e., more than $\approx 2000$ files across the system, a known stressor on the SpIRIT-HERMES unit which was resolved for the HERMES TP/SP) leading to a prolonged busy state on the HERMES payload data handling unit when attempting to leave OBS mode, and/or anomalous behaviour that was observed on the HERMES power supply lines. In an attempt to diagnose the issue the HERMES SD cards were cleared, which appeared to resolve the issue. Despite not having a clear technical diagnosis of the original anomaly, in an effort to commence the observing campaign it was decided to operate such that the HERMES SD cards never contained more than $\approx 2000$ files, leading to the maximum observing duration of $\approx 15$ minutes and the regular SD card cleaning procedure described in \autoref{sec: HERMES Operations}.
        
        In October 2025, regular GRB monitoring operations were resumed on the spacecraft, beginning at a reduced operational cadence to test key aspects of the operational framework before incrementally increasing the targeted duty cycle of observations. Firstly, in early November the HERMES operations scripts were updated to shorten the HERMES state machine cycling times and implement a more intelligent emergency off subroutine, reducing the reboot time after a PMS upset from $5$ minutes to $<3$ minutes. Additionally, after November 4 observation attempts were scheduled during Northern SAA passes, as well as scheduled concurrently with UHF passes. Finally, during the period from November 25 until December 5 the emergency operations window was filled with HERMES observation attempts immediately before the nightly schedule was finalised, resulting in the targeted duty cycle of $\sim 30\%$ during this $10$-day period. After this time the emergency operations window was largely devoted to other payload activities, resulting in the reduced targeted duty cycle of HERMES operations for the majority of the month of December (\autoref{fig:Daily Duty Cycle Cumulative OBS Duration}).
    
        The cumulative ground track of all data collections is presented in the top panel of \autoref{fig:Daily Duty Cycle Cumulative OBS Duration}, which shows the under-density of observations over Australia (which were devoted to UHF passes for the first fraction of the OBS campaign), and over the northern coast of South America (short passes over the SAA which were not targeted for observations until mid-November). Beyond this, gaps in the uniformity of this observing map are due to PMS upsets interrupting observations in progress.

\section{On-orbit performance and anomalies} \label{app: On-orbit performance and anomalies}

    \setcounter{figure}{8}

    \subsection{PMS Upsets} \label{sec: PMS Upsets}
    
        The SpIRIT PMS operated nominally in the first seven months of the mission. Subsequent to the deployment of the $+Y$ solar panel from its stowed position in July 2024, the SpIRIT PMS began exhibiting frequent recurrent, recoverable anomalies wherein a software reboot would be triggered, cutting communication to all payloads, and cutting power to all payloads except for the HERMES instrument, for a $30$ second window (Ortiz et al., in prep). The underlying cause of these reset events remains unknown, and there is no evidence of a causal link with the deployment of the $+Y$ solar panel. Spatially, PMS upsets exhibited a strong correlation to spacecraft latitude, but are uncorrelated with regions of high background radiation (i.e., the electron belts or the SAA), which are typically responsible for in-orbit electrical anomalies on small satellite missions. On-orbit data revealed that these events were more common over the North pole than the South, and that rates differed when SpIRIT was crossing the equator depending on its illumination state, with an approximate rate of $1$ upset every $\sim 6$ minutes while in direct sunlight, and $1$ upset every $\sim 9$ minutes while in eclipse.
    
        Incremental testing in orbit throughout July of 2025 revealed that while the HERMES instrument remained powered, PMS upsets could cause fluctuations in critical voltage lines powering the HERMES instrument, preventing reliable data collection throughout an upset and creating the potential for undefined behaviour of the instrument if not power-cycled to return the detector to a known state. To preserve instrument longevity, the instrument flight software would trigger an emergency shutdown of the HERMES subsystem upon recovery from a PMS upset. A PMS upset occurring in OBS mode resulted in the loss of $\approx 200\;$s of potential observing time (30 second PMS recovery time, and subsequent HERMES emergency off and reboot procedure as per \autoref{fig:HERMES flow diagram}, with some overhead for instrument health checks and state validation). 
    
    \subsection{Instrument Pointing Strategy} \label{sec: Platform Dipole Pointing Stability}
    
        Early in the lifetime of the mission it was discovered that the SpIRIT platform experienced a residual magnetic dipole \citep{Ruixin_2026}, which impacted 3-axis stabilised pointing operations, as the reaction wheels would have to continuously counteract the torque of the dipole. Once the wheels reached their maximum velocity, the spacecraft would be forced to enter tumbling mode to dump excess angular momentum before another pointing operation could be attempted. To manage this issue long term, and concurrently ensure power positivity through harnessing of Solar energy, SpIRIT employed a pointing strategy (hereon referred to as the `SUN-ROLL' strategy) to orient its solar panels ($+Z$ direction, \autoref{fig:Spirit body frame diagram}) towards the Sun and roll freely about the $Z$ axis to dump angular momentum into Earth's magnetic field.

        This strategy meant that while SpIRIT was over the equator, the HERMES instrument (observing along the $+X$ axis) would regularly have some fraction of its field of view occulted by the Earth. The empirical distribution presented in \autoref{fig:SUN-ROLL Unocculted Sky} describes the probability that a given fraction of the HERMES field of view (FOV) at full width half maximum (FWHM, $= 60$ degrees) is occulted by the Earth, derived from available attitude data. The peak at $0\%$ occultation denotes an unocculted instrument FOV, which is more likely to be the case when SpIRIT is at high absolute latitudes. The smaller peak at $\sim 10\%$ roughly aligns with the expected sky coverage of the instrument when pointing perpendicular to the nadir vector, which corresponds to when SpIRIT is over the equator in SUN-ROLL pointing mode.
    
        During the second half of 2025 tests were ongoing to determine a viable operational cadence for pointing the HERMES instrument towards zenith for the duration of an observing attempt. However, due to the likelihood of entering a tumble which would orient the HERMES instrument towards the Earth, it was determined to conservatively operate the instrument while in SUN-ROLL pointing mode for the final months of 2025 while a more effective pointing strategy was developed, with the intention of incrementally increasing zenith pointing attempts throughout 2026. 
        
        \begin{figure}
            \centering
            \includegraphics[width=0.8\linewidth]{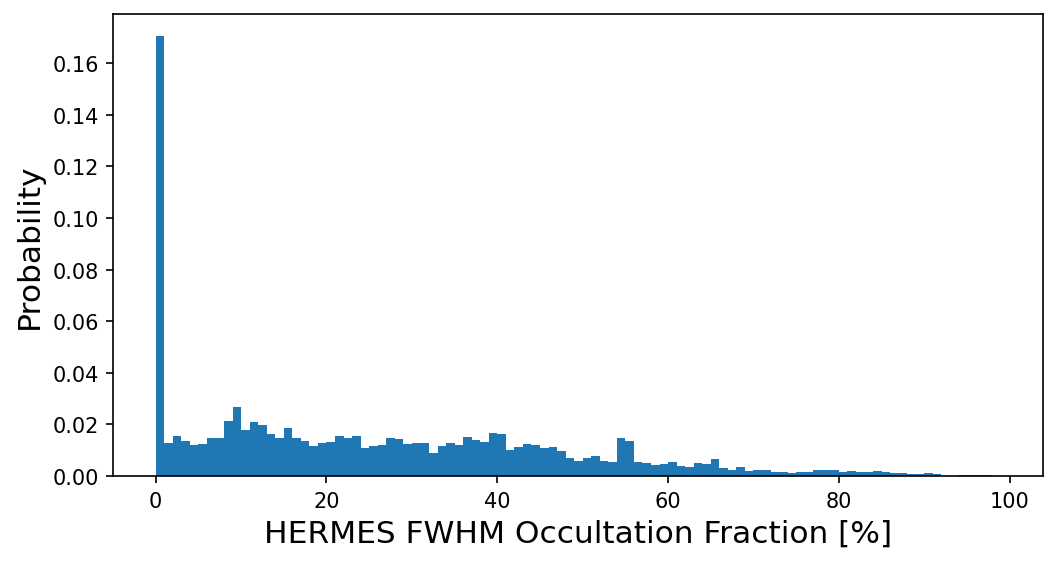}
            \caption{Probability distribution showing the probability that a given fraction of the HERMES field of view (at FWHM) is occulted by the Earth while SpIRIT is in SUN-ROLL pointing mode. A value of zero indicates that none of the HERMES FWHM is occulted (i.e., close to zenith pointing), and a value of $100\%$ indicates that all of the HERMES FOV is occulted by Earth.}
            \label{fig:SUN-ROLL Unocculted Sky}
        \end{figure}
    
    \subsection{GPS Timing} \label{sec: GPS Timing}
    
        To achieve sub-microsecond absolute photon timing precision, the HERMES instrument on SpIRIT relied on receiving regular GPS messages and Pulse-Per-Second (PPS) discipline from the Mercury payload. However, the Mercury payload GPS functionality was not fully commissioned by the time of the GRB monitoring campaign. Instead, the time on the HERMES instrument could be manually set by issuing a 'DATE SET' command to the instrument (sending the current number of Unix seconds, computed from the on-board platform clock), after which HERMES would increment its internal clock upon receiving a once-per-second signal from Mercury. HERMES would convert this time into a GPS timestamp, which is used to uniquely name each file. Manually setting the HERMES date based on platform system time introduced an absolute timing uncertainty into all HERMES observations: $\pm 1\;$s of potential platform clock drift since the last disciplining during a UHF ground station pass, and an additional $\pm 1\;$s of uncertainty associated with sending a 'DATE SET' command in the operation script.
    
        Additionally, during the first months of the observing campaign it was noticed that the reported creation time of SRA files was inconsistent with the time that the 'GO TO OBS' command was sent to the payload. This discrepancy was traced to a rounding error when calculating the Unix timestamp used to set the date on HERMES, which resulted in the HERMES date being set within $\pm 255\;$s of the true date. A circumvention approach to this issue was employed on 17 December 2025, with the implementation of a byte-wise integer adder function acting directly on hexadecimal strings in the operational scripting engine. Thus, the final hex digit of the Unix timestamp representing the UTC epoch was accurately computed, and could be directly tied to the platform timestamp at which the command was issued, as recorded in downlinked telemetry files, for observations after this date. 
        
        For the majority of files in \autoref{tab: SRA Table}, the start time of each observation has been confirmed using the platform timestamp at which the 'GO TO OBS' command was issued, yielding an absolute timing uncertainty on the observation start time of $\pm 2\;$s. For several files recorded before 17 December this telemetry is not available (denoted with an asterisk in \autoref{tab: SRA Table}), meaning they have a $\pm 255\;$s absolute timing uncertainty. We stress that this timing uncertainty relates only to the absolute start time of each observation, not the relative timing between each recorded photon (or SRA light curve bin), and that it is a product of the time resolution of SpIRIT's operational telemetry, not the intrinsic timing capabilities of the HERMES instrument.
    
    \subsection{File System Management Procedures} \label{sec: Platform File System}
    
        The HERMES observing campaign dramatically increased the volume of files on the SpIRIT platform file system. Earlier commissioning phases of the mission had adopted a conservative approach to file management and deletion, whereby a list of files to be deleted was uplinked to the platform and individually processed by a `file deletion' script. While this prevented any accidental deletions of scientific data files, this approach was not well suited for managing the large volumes of data generated by the HERMES instrument, as the lists of files to delete would dominate the science uplink budget of the mission, blocking the uplink of further operation files and reducing the scientific output of the mission. 
        
        This resulted in an excessive number of files building up on the satellite, which introduced file handling errors (resulting in a pause in operations, discussed in \autoref{sec: A5: File System Failure}). A new file management framework was implemented in the final weeks of December 2025, sorting all operational data files and logs into daily folders to support the efficient sorting, downlink and deletion of files from the platform.
    
    \subsection{File Transfer Procedures} \label{sec: file management}
    
        The on-board file management processes for HERMES operations were split between three on-board systems: the SpIRIT platform computer, which stored all operation scripts and configuration files and acted as the interface to the UHF communications link; the HERMES SD cards, where observation files are written and instrument configuration files are stored; and the PMS flash memory, which comprises $1\;$GB of non-volatile NAND memory and serves as a temporary buffer to facilitate data transfer between the platform and HERMES (alongside all other payloads). This architecture was designed to provide redundancy and reliability at the cost of decreasing the average file transfer speeds between the platform and each payload, since files had to be moved between each payload and the platform via the PMS flash memory. For S-band radio downlink the platform could be bypassed, as the S-band payload would transmit data directly from Flash memory. On average, SpIRIT PMS was capable of transferring data from HERMES to the platform file system at a rate of $\sim 3.5\;$kB/s. 
    
        This data rate posed a challenge to regular GRB observations. HERMES would generate $> 2000\;$kB of photon list data per $15$ minute observation (conservatively assuming $2\;$kB per photon list file, as in the CAL files analysed in \citealt{Leone_2026}), meaning that offloading a full observation would take approximately $10$ minutes (not accounting for delays due to PMS upsets). This exceeded the duration of SpIRIT's transits through the electron belts, requiring SpIRIT to devote some of its potential observing time outside the electron belts to file processing activities.

        To ensure safe operations, the PMS software limited the maximum size of a file which could be offloaded from HERMES to $\lesssim 130\;$kB. This placed an upper limit on the duration of individual observations to $\sim 17$ minutes to ensure that the generated SRA file was retrievable (SRA files generate 124 bytes of data per second, yielding a $\sim 126.5\;$kB file in 17 minutes), and rendered it impossible to retrieve select photon list files if they recorded too many counts (i.e., via multiple strong noise spikes), though this did not impact the observing campaign.
        
        Additionally, the automated PMS file offloading protocol could not be used on board SpIRIT due to a limit on the size of a file which could be automatically offloaded. The presence of frequent noise spikes in the HERMES data meant that files would frequently exceed this limit and fail to be saved on the PMS, resulting in the need for the functionality to be re-implemented within the on-board scripting framework to allow all files to be downlinked. These elements increased the complexity of all file offloading operations, as each file required: interrogation to determine its name, individual request by name, and manual specification of communication transaction timings to ensure transmission completion. Ultimately this extra complexity of photon list offloading operations led to the decision to only save SRA files for the first few months of the observing campaign while a reliable photon list offloading script was prepared by the SpIRIT MOC.

        HERMES data collection on the ground was also affected by the PMS-platform interface architecture. HERMES data marked for downlink were routed from PMS to the main computer for transmission via UHF to recover from the S-band commissioning delays. However, due to data transfer protocols, all files transferred from PMS flash onto the platform arrived as raw text files which encoded the hexadecimal bytes of the file as ASCII characters (e.g., the byte 0x$00$ would be encoded as the two ASCII characters, `$00$', and the byte 0x$FF$ would be encoded as the two characters, `$FF$', etc.). Files could be restored to a binary format by using the scripting engine to re-pack the raw bytes of the file, however this procedure was limited by the speed of the scripting engine and would take several minutes for large SRA files to be re-compressed back into a binary. This process was too slow to be regularly scheduled around critical HERMES observations and data processing activities without reducing observing duty cycle, and so for the HERMES observing campaign all SRA files were downlinked as ASCII files. Since the ASCII format encodes each character into two bytes, this procedure doubled the size of all science data files, placing even greater pressure on the mission's limited UHF downlink budget and effectively halving the scientific downlink budget of the mission. We stress that using UHF represented an effective example of service recovery despite the reduced bandwidth and different file transfer protocols, offering an example of the importance of including redundancy in a mission architecture design.
        
        All these elements highlight the potential complexities of integrating bespoke scientific payloads with commercial satellite platform computers, and reinforces the need for rigorous and flexible scientific data pipeline requirements (e.g., data generation rate, on-board storage capacity, required downlink bandwidth and redundant avenues for data downlink) to inform the systems design of small satellite missions from early stages in mission development. These considerations are common in traditional space observatory missions, and should be carefully considered when designing and costing space telescope projects based on nano-satellites.

\section{Interruptions to the Observing Campaign} \label{app: Interruptions to observations anomalies}

    This section details the on-orbit anomalies which resulted in the temporary interruption of the HERMES observing campaign, as annotated in \autoref{fig:Daily Duty Cycle Cumulative OBS Duration}.

    \subsection{Scheduling Glitch} \label{sec: A1 Scheduling Glitch}

        On 2025-10-20 a scheduling glitch occurred causing operations to be `double-scheduled', with two versions of the same operation being scheduled for execution at the same time. In general, this risked sending two versions of the same command to the SpIRIT PMS (and HERMES) in very quick succession ($<10\;$ms), which could result in command timeouts or unspecified payload behaviour. The HERMES observation scripts were partially protected against unexpected behaviour, as both programs would attempt to read from the same configuration file, causing one to crash when the file was already `in use'. Telemetry from impacted operations are not available as both scripts attempted to write to the same output log causing a corruption of the operational telemetry. Operations were resumed after a brief pause to assess instrument health, and no negative impacts were observed in the HERMES unit as a consequence of this anomaly.
        
    \subsection{HERMES Emergency Shutdown Failure} \label{sec: A2 emergency shutdown failure}

        On 2025-11-17 an anomaly occurred when updating the science operations scripts used to telecommand HERMES, resulting in corruption to the software responsible for the `HERMES emergency off' procedure. This anomaly resulted in the operations script getting stuck in an `emergency off' loop, where a PMS upset would trigger the `emergency off' code to run, nothing would happen, the script would detect that HERMES was still in OBS mode, and another emergency off command would be raised. This would continue in an infinite loop until the script was killed by the SpIRIT platform, resulting in several operations where the HERMES detector remained powered on while transiting the electron belts and may have experienced an ungraceful shutdown.

        To protect against similar errors in the future, an additional file integrity check was implemented at the beginning of every HERMES operation to verify all software on the spacecraft prior to performing any HERMES payload operations. On SpIRIT this took the form of a basic file size check. This anomaly was not observed again over the remainder of the mission, and no evidence for lasting damage was observed for the HERMES instrument as a result of transiting the electron belts.

    \subsection{Missing Telemetry} \label{sec: A3 Missing Telemetry}

         No HERMES payload telemetry is available for operations running between 2025-11-29 14:23 and 2025-11-30 05:48, as the mission experienced several concurrent low-efficiency UHF passes where only critical platform telemetry was able to be downlinked. This has been represented as a hashed bar in \autoref{fig:Daily Duty Cycle Cumulative OBS Duration}, which approximates the total duty cycle as $2 \times$ the duty cycle already recorded in the first half of the day. This approximation is incorporated in the cumulative observing time figure in the central panel of \autoref{fig:Daily Duty Cycle Cumulative OBS Duration}.

    \subsection{Filesystem Management} \label{sec: A4 Confic Uplink Errors}  \label{sec: A5: File System Failure}

        As discussed in \autoref{sec: Platform File System}, the file management framework on SpIRIT was not scoped for managing the large volume of data generated by the HERMES instrument, as it was expected that these files would be downlinked directly through S band without being stored on the platform main computer. Deleting old data required the uplink of large configuration files to specify all the files to be deleted. As a consequence, file deletion operations at this time required the uplink of $\approx 190\;$kB of file lists within a $\sim 10$ day period, placing pressure on the mission uplink budget and ultimately resulting in other operational config files failing to be uploaded before their scheduled start time. This resulted in the intermittent loss of operations in the second week of December 2025.
            
        To guarantee reliable long-term autonomous operations, it was decided to halt operations on 2025-12-13 to clean the satellite file system and develop more efficient file management procedures for HERMES operations. These new procedures involved saving all telemetry from a given day in a date-stamped folder, to allow for efficient file deletion once it was determined that no GRBs occurred on a given day. This new file management framework was first implemented on 2025-12-17 for testing, and fully validated and deployed with resumption of regular scheduling cadence on 2025-12-25.
        
        We note here that the issue of storing too many unique files on a file system may have also contributed to anomalous behaviour on the HERMES payload (though this diagnosis was never confirmed; see \autoref{sec: HERMES Operations} for a full discussion). Therefore we emphasise the importance of thorough data management considerations in the delivery of regular high-cadence science operations on small satellite missions.
        
    \subsection{Loss of Contact} \label{sec: A6: Loss of Contact}

        After two successful UHF data transmissions on 2026-01-03, contact was lost with the SpIRIT nano-satellite platform.

\section{SRA Data Filtering and Caveats} \label{sec: SRA Data Filtering and Analysis and Caveats}
    
    Due to their nature as summary data products, SRA ratemeter data files contain a number of instrumental artefacts which complicate the analysis of the data. 
    
    In general we note that the first few seconds of SRA data is often highly variable, and so we exclude it from our searches for short duration transients in the signal. We also note that when the HERMES instrument was unexpectedly operated within regions of high charged particle flux, the SRA data files experience significant corruption, with the recorded count rate in one or more quadrants dropping to zero for a short duration ($t \sim 0.2-1\;$s) before returning to a non-zero value. These glitches represent periods of detector dead-time from significant saturation due to large particle-induced charge depositions in the preamplifiers, and prevent the use of SRA data for studying the high-flux regions of the electron belts.
    
    SRA files also exhibit `spikes' in the data, manifesting as a significant excess of counts recorded independently in a single $100\;$ms time bin in one of the Quadrant/Energy band light curves (hereon referred to as $Q/E$ light curves). These spikes are due to multiple readouts from the same individual detector channels at very short ($\sim 15~\mu s$) time separations, causing the same channel to re-trigger continuously for several milliseconds. The amplitude of each trigger is usually low (hence why spikes are usually more numerous in the Low energy band) but can extend also to amplitudes equivalent to the Mid and High energy bands. In the case of higher amplitude triggers, the re-triggering chain will be split over different bands, causing correlated spikes between different energy bands within the same quadrant. While spikes could be selectively excluded from the raw photon list data their effects cannot be trivially excluded from the summary SRA data product. 

    In order to remove detector spikes and drop-outs from the SRA dataset, we first smooth the data, implementing a sliding window approach over a timescale of $5.1\;$s (51 bins in the raw SRA light curve; 25 bins on either side of index $i$), where the smoothed value at array index $arr[i]$ is equal to the \textit{median} of all points which lie within the array between indices $arr[i-25:i+25]$. We use the \textit{median} here instead of the \textit{mean} to mitigate the impact that spikes have on the smoothing process, since the two are roughly equivalent ($\pm 1$ count) for Poisson data with rate $\lambda > 1$. However, the presence of spikes biases the numerical mean to higher values, whereas the median (calculated as the central value of the sorted array) has a much greater likelihood of remaining approximately unchanged. It is often the case that the start or end of SRA data files record zero counts for the first few seconds, so the signal is padded with $2.5\;$s of zeros at the beginning and end of the light curve before smoothing. To correct the effects of drop-outs, when calculating the median of a given window we exclude all values equal to zero, since it is extremely unlikely that the detector would record zero counts in a given $100\;$ms time interval.
    
    After this smoothing is performed we identify `spikes' in the data as data points which are more than $5\sigma$ ($\approx 5 \times \sqrt{bg}$) above the smoothed background value. If a spike exists in only one or two detector quadrants in the same energy band, it is removed from the dataset and replaced with the smoothed value. If the spike exists in all three quadrants at a given energy level, it remains in the data.

    We perform this `median smoothing' algorithm to produce a smoothed version of all $9$ lightcurves (Quadrants B, C, D, each with lightcurves in \textit{Low}, \textit{Mid} and \textit{High} energy bands), and subtract the smoothed curve from the raw light curve to produce a curve of all residuals over the smooth signal. To approximate the statistical likelihood of each of these excesses, we divide by the square root of the value of the smoothed signal (the approximate standard deviation of the Poisson rate), and label a given array index as a `spike' if there is more than a $5\sigma$ counts excess (or counts deficiency).

    Spikes are first identified independently among all $9$ light curves and then spikes from each quadrant are compared to the other quadrants in the same energy range. Any spikes which occur in the same energy band of all three quadrants simultaneously are left in the data. Otherwise, their value is replaced by a Poisson random variable sampled from a Poisson distribution with a rate $\lambda$ equal to the value of the median-smoothed signal at index $j$ to avoid artificially 'smooth' sections of the light curve:
    
    \begin{equation}
        Filtered\;[\;j\;] = Poiss\;(\lambda =Smoothed\;[\;j\;] \;)
    \end{equation}
    
    We note that in several cases this smoothing technique is observed to fail and produce its own form of signal artefacts (i.e., when the detector records data deep into the electron belts). However as these cases are not the focus of analysis for this paper, we proceed with this simplified smoothing approach, and note that a more sophisticated method is required for the analysis of these additional areas of interest.

\subsection{Correlated Noise Spikes} \label{sec: Correlated Noise Spikes}

    To help facilitate the search for short-duration ($t < 100\;$ms) transient signals in the data, it would be helpful to quantify the probability that multiple SRA light curves would spike concurrently in order to estimate a `false alarm' rate for a signal which spikes in $n = 8,9$ $Q/E$ light curves simultaneously. To investigate the statistical properties of the noise spikes, we use the smoothing algorithm presented in \autoref{sec: SRA Data Filtering and Analysis and Caveats} to identify the precise time that `spikes' occur in our downlinked data. We limit our search here to regions of data which do not show any visual evidence of increased count rate attributed to the electron belts, to minimise the impact of charged particle interactions. Out of the $\sim 11.5$ hours of total data downlinked, $\sim 10.5$ hours of data was recorded outside the belts, corresponding to $n_{bins} = 380,330$ time bins, each of $100\;$ms duration. 
    
    As discussed in \autoref{sec: SRA Data Filtering and Analysis and Caveats} we expect noise spikes within a single quadrant to be correlated, and so we investigate here potential cross-quadrant couplings between the observed noise spikes. To do so, we define a `quadrant spike curve' $Q(t)$ (where $Q$ represents quadrant $ B, C$ or $D$), as:

    \begin{equation}
        Q(t) = \begin{cases}
            1 &, \text{if any of Q$_{low}$, Q$_{mid}$, Q$_{high}$ are a noise spike} \\
            0 &, \text{otherwise}
        \end{cases}
    \end{equation}

    We then count the number of times that quadrants $B$, $C$, and $D$ spike concurrently with one another, presenting the results as a matrix in \autoref{fig:Spike Correlation Matrix}. Under the assumption of total statistical independence, we expect the off-diagonal elements of this matrix to be on the order of (e.g., for $N_{BC}$):

    \begin{equation}
        N_{BC} = N_B N_C / N_{bins} \approx 7.3
    \end{equation}

    \setcounter{figure}{9}
    \begin{figure}
        \centering
        \includegraphics[width=\linewidth]{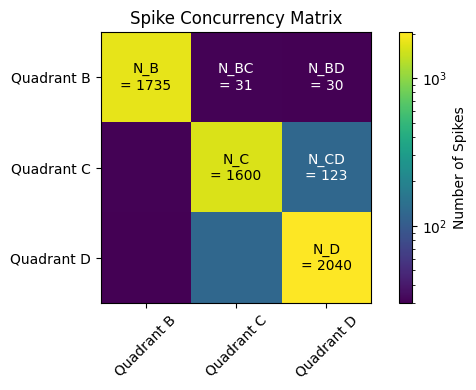}
        \caption{Two-point correlation matrix demonstrating the number of times that two quadrants in the HERMES detector spike simultaneously (i.e., $N \geq 1$ spike in each quadrant). Annotations are provided only for the upper diagonal as the matrix is symmetric. Note the number of events where all three quadrants spike simultaneously, $N_{BCD} = 7$ events.}
        \label{fig:Spike Correlation Matrix}
    \end{figure}

    However, we can see that $N_{BC}$ and $N_{BD}$ are roughly four times this expected value (corresponding to a $ \gtrsim 9\sigma$ excess, using $\sigma \approx \sqrt{N_{events}}$ for a rare binomial / Poisson process), and $N_{CD}$ shows an order of magnitude more concurrent spikes than expected from the assumption of quadrant independence. A small degree of correlation is expected from e.g., real charged particles incident on the detector (which may explain some or all of the correlation between quadrant B and C), but quadrants C and D clearly show a substantially stronger coupling on the HERMES instrument on SpIRIT, which is likely explained by their physical proximity on the circuit board.

    To determine whether these two-quadrant correlations are sufficient to explain the data, we make a rough prediction of the total number of three quadrant spikes we would expect to see by applying empirically derived corrections to the statistically independent model:

    \begin{equation}
        P(B=1,C=1,D=1) = \frac{1}{N_{trials}} P_B P_C P_D \cdot C_{BC} C_{BD} C_{CD},
    \end{equation}

    where
    
    \begin{equation}
        C_{xy} \approx \frac{P_{xy}}{P_xP_y},
    \end{equation}

    is a correction term applied to the statistically independent model to reproduce the observed number of concurrence events between two $Q/E$ light curves in \autoref{fig:Spike Correlation Matrix}. In this notation, $P_x = N_x / N_{trials}$ is the probability of $Q/E$ light curve $x$ spiking, and $P_{xy} = N_{xy} /N_{trials}$. This is a simplification of an Ising model for estimating the strength of pairwise correlations in weakly coupled binary systems (e.g., \citet{Schneidman_2006})
    
    Computing these terms, we find that the expected number of three-quadrant spikes from purely pairwise correlations is:

    \begin{align*}
        \mathbb{E}(N_{BCD}) = \mathbb{E}(B=1,C=1,D=1) &= \frac{1}{N_{trials}} (P_B P_C P_D) \times (C_{BC} C_{BD} C_{CD}) \\
        &\approx \frac{1}{380,330} \times (10^{-7}) \times (2.84\times10^{13}) \\
        \Rightarrow \mathbb{E}(N_{BCD}) &\approx 7.69 \text{ three-quadrant spikes}. 
    \end{align*}

    This number is in good alignment with the observed $N_{BCD} = 7$ from the data, indicating that a two-quadrant correlation model is sufficient to explain the observed spike correlations in the SpIRIT/HERMES data. This formalism can in principle be extended hierarchically to consider the correlations within each $Q/E$ light curve in order to estimate a true false alarm probability for high concurrence events. However, due to the small number of multi-quadrant spike events, in this work we elect to manually examine all high concurrency events to determine whether they are of physical origin (see \autoref{sec:Short-Duration Transient Search}).
    
\section{Trigger Algorithm Verification} \label{app: Trigger Algorithm Verification Monte Carlo}

    \setcounter{figure}{10}

    \begin{table}
        \setcounter{table}{2}
        \centering
        \begin{tabular}{c|c}
            Fermi GRB Name & Peak Flux (64ms) \\
            \hline
            GRB090424 & 109.511 \\
            GRB120323 & 5.3743 \\
            GRB140209 & 57.9656 \\
            GRB171010 & 1.4127 \\
            GRB180703 & 11.3138 \\
            GRB180720 & 2.8374 \\
            GRB190114 & 246.864 \\
            GRB200829 & 213.877 \\
            GRB210619 & 12.6482 \\
            GRB211211 & 324.899 \\
            GRB230307 & 790.939 \\
            GRB230812 & 2.7729 \\
            GRB240825 & 203.302 \\
            GRB250612 & 12.1265
        \end{tabular}
        \caption{Sample of GRBs from the Fermi GBM catalog used as a basis for the Monte Carlo simulation in \autoref{sec: Future prospects Loris edge processing}. The `peak flux' column denotes the `Flux\_64' value from the Fermi GBM catalog.}
         \label{tab: GBM Data}
    \end{table}
    
    To verify the capability of Loris to act as a backup GRB triggering algorithm on board SpIRIT (as per \autoref{sec: Future prospects Loris edge processing}), in this section we demonstrate that a bespoke GRB triggering algorithm developed for noisy HERMES SRA data is capable of accurately triggering on synthetic GRBs despite the prevalence of noise spikes in the recorded light curves. In general, it would be possible to implement a more sophisticated algorithm on raw photon list data, but here we present this specific use case to showcase the utility of the HERMES summary data products as an efficient low-data alternative to the full data stream.
    
    For this purpose, a GRB triggering algorithm was prepared in the \texttt{Python} programming language suited to the SpIRIT/Loris programming environment. The trigger was implemented in Python 3.6 with no dependencies outside the Python standard library. A dedicated test suite was developed, and the implementation was validated in an environment representative of the expected Loris platform. The algorithm estimates the background using a moving average and searches the HERMES SRA data for Poisson count excesses within windows whose lengths increase in powers of two, from 0.1 to 1.6 s. For a window of length (h) time bins, tests are performed every (h/2) bins for ($h \geq 2$), yielding a 50\% overlap between consecutive windows; the single-bin window is tested at every time step. The search is conducted independently on six $Q/E$ light curves, corresponding to three detector quadrants (B, C, D) and two energy bands (Mid and High). To tailor the trigger to SpIRIT, a detection requires coincident threshold crossings in at least five of the six light curves, ensuring contributions from all three quadrants and both energy bands. The implementation follows the “benchmark” algorithm described in \citep{Dilillo_2024b} and incorporates the computational optimisations presented therein. The source code is released under the MIT License and is available at \url{https://github.com/peppedilillo/ht1/tree/main}.
    
    Using this algorithm, we perform a Monte Carlo simulation of $10^4$ trials, injecting synthetic GRB signals into a subset of the SRA data downlinked from the SpIRIT mission (thereby preserving the observed on-orbit prevalence of correlated noise spikes). To create our SRA dataset we exclude those SRA files which are close to the electron belts as well as events where the algorithm raises a trigger notice (i.e., the `false alarm' burst discussed in \autoref{sec: trapped particle non-detection false alarm} and several of the events in \autoref{sec:Short-Duration Transient Search}), yielding a reduced dataset of on-orbit background data which does not raise a trigger alert from the algorithm. Due to this data cleaning effort we have no false positives in our later sample, and so present the efficiency as the number of successful triggers divided by the total number of Monte-Carlo trials (equivalent to the recall/sensitivity of the algorithm).
    
    We note that the algorithm produces erroneous triggers on SRA files which show a dramatic increase in counts attributed to the electron belts, and also on the `false alarm' bursts discussed in \autoref{sec: trapped particle non-detection false alarm}, and so we exclude these files from our simulation and only sample from SRA files which do not cause a trigger to be raised. As a basis for this simulation we take 14 bursts from the Fermi GBM catalog (\autoref{tab: GBM Data}), which we treat as morphologically representative of the GRB population. Data from these bursts are binned into $100$ms time intervals and background subtracted, in preparation for injection into HERMES SRA data.
    
    \begin{figure}
        \centering
        \includegraphics[width=0.9\linewidth]{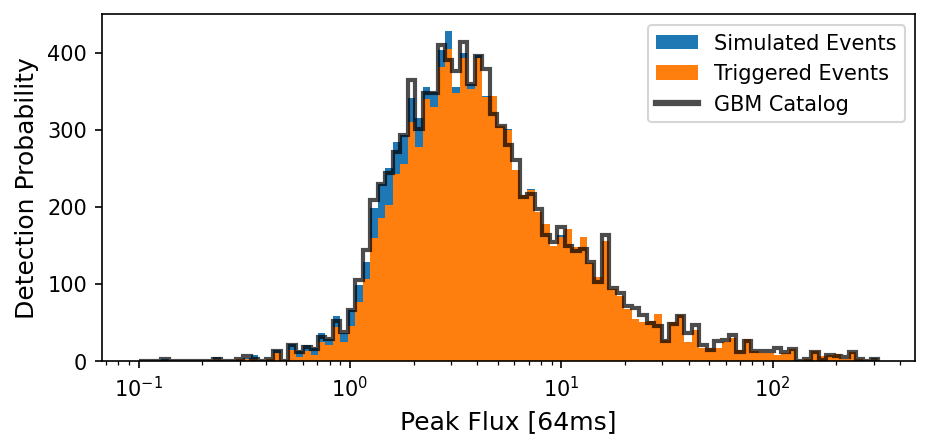}
        \caption{Histogram showing the detection efficiency of the simplified HERMES triggering algorithm against the equivalent peak flux of a GRB as it would be recorded by Fermi GBM. \textit{Blue histogram}: all simulated GRBs. \textit{Orange histogram}: Detected GRBs. \textit{Black curve}: Distribution of peak flux from the Fermi GBM catalog.}
        \label{fig:trigger efficiency}
    \end{figure}

    For each trial, we randomly select a single SRA file from our cleaned dataset and one of the 14 bursts from \autoref{tab: GBM Data}. We then rescale the burst flux using a three-step procedure: we first rescale the synthetic light curve by a factor of $1/3$ to account for Fermi GBM's larger effective area \citep{Meegan_2009} compared to that of the HERMES instrument on SpIRIT ($\approx 30\;$cm$^2$, \autoref{tab: HERMES Instrument Specs}). Then, to ensure we simulate a realistic GRB population we sample a random peak flux value from the full Fermi GBM catalog, $F_{target}$, and rescale our synthetic GRB light curve by a further factor of $F = F_{target} / F_{peak}$ (reading $F_{peak}$ from \autoref{tab: GBM Data}). In the simplified framework of this simulation we do not distinguish between long and short GRBs, nor do we perform a full and accurate flux rescaling from Fermi GBM to the HERMES instrument on SpIRIT. For a full treatment of this problem, see e.g., \citet{Sanna_2020, Ghirlanda_2024}. Before running the trigger algorithm, we pad the signal with a reflecting boundary condition (producing a signal $3\times$ longer than the original) to pass to the trigger detecting algorithm, to account for possible edge-effects where the signal is injected close to the start or end of the background data.
    
    \autoref{fig:trigger efficiency} compares the peak flux histogram between all simulated events and those events where the algorithm triggers successfully. We find that the Python implementation is capable of successfully triggering on $\sim 95\%$ of the synthetic GRBs in our sample under nominal background conditions, efficiently triggering on events with an estimated $F_{peak, 64} \gtrsim 5\;$ph/s/cm$^2$ between $10-2000\;$keV. 
    
    Due to the coarse nature of the simulation this cannot be taken as a robust estimate of HERMES' GRB triggering capabilities with respect to Fermi GBM. These figures should be taken only as a demonstration that the algorithm can successfully trigger on GRB-like signals when injected into real HERMES orbital background data (despite correlated noise spikes) with high efficiency.
    
\section{SRA Metadata} \label{app: SRA Metadata}

    \setcounter{table}{3}
    
    This section lists all of the HERMES SRA files downlinked over the duration of the SpIRIT mission, including results from early instrument commissioning and the extended high-cadence observing campaign. Metadata for each file is reported in \autoref{tab: SRA Table}.

\begin{table}[]
    \centering
    \setcounter{table}{3}
    \caption{Record of all of the SRA (lightcurve) data downlinked from the SpIRIT/HERMES monitoring campaign, denoting the start time and duration of each observation. Filenames nominally encode the GPS second that data acquisition began (e.g., SRA $56301012$ has GPS time of $0\text{x}56301012 = 1445990418_{10} =$ 2025-11-01 00:00:00 UTC). However, due to GPS timing issues discussed in \autoref{sec: GPS Timing}, the start time of each observation is recorded from the on-board telemetry with an absolute uncertainty of $\pm 2\;$s (hence the disagreement between the filename, decoded as a hexadecimal GPS integer, and the reported start date). When telemetry is not available, the start date is listed as the decoded GPS timestamp with an uncertainty of $\pm 255\;$s (filename marked with an asterisk).} 
    \begin{tabular}{| c | c | c |}
        \hline
        SRA Filename & Start Time [UTC] $\pm$ Uncertainty [s] & Duration [s] \\
        \hline
        SRA 532F3151 & 2024-03-27 19:09:11.947 $\pm$ 2 & 600 \\
        \hline
        SRA 53399DD1 & 2024-04-04 16:54:11.832 $\pm$ 2 & 600 \\
        \hline
        SRA 533ED451 & 2024-04-08 15:49:11.579 $\pm$ 2 & 600 \\
        \hline
        SRA 53859AE0 & 2024-06-01 08:14:28.118 $\pm$ 2 & 600 \\
        \hline
        SRA 538C8AE0 & 2024-06-06 14:32:27.300 $\pm$ 2 & 600 \\
        \hline
        SRA 5395BDE0 & 2024-06-13 14:00:26.986 $\pm$ 2 & 600 \\
        \hline
        SRA 539CB060 & 2024-06-18 20:27:26.742 $\pm$ 2 & 600 \\
        \hline
        SRA 53A2ABE0 & 2024-06-23 09:22:55.637 $\pm$ 2 & 600 \\
        \hline
        SRA 53A4C260 & 2024-06-24 23:22:57.100 $\pm$ 2 & 600 \\
        \hline
        SRA 53A9C960 & 2024-06-28 18:54:57.436 $\pm$ 2 & 600 \\
        \hline
        SRA 53B1C760 & 2024-07-04 20:24:27.652 $\pm$ 2 & 10 \\
        \hline
        SRA 55B52518 & 2025-07-30 18:20:19.704 $\pm$ 2 & 56 \\
        \hline
        SRA 55F47AD9 & 2025-09-16 19:19:30.718 $\pm$ 2 & 30 \\
        \hline
        SRA 561937C6 & 2025-10-14 16:06:43.756 $\pm$ 2 & 900 \\
        \hline
        SRA 561BEB2C & 2025-10-16 17:17:13.748 $\pm$ 2 & 44 \\
        \hline
        SRA 561CA04E & 2025-10-17 06:10:43.521 $\pm$ 2 & 367 \\
        \hline
        SRA 561CA32C & 2025-10-17 06:21:50.604 $\pm$ 2 & 268 \\
        \hline
        SRA 561CAD2C & 2025-10-17 07:05:49.648 $\pm$ 2 & 153 \\
        \hline
        SRA 561CB64E & 2025-10-17 07:45:42.895 $\pm$ 2 & 626 \\
        \hline
        SRA 561CCCCE & 2025-10-17 09:19:42.858 $\pm$ 2 & 396 \\
        \hline
        SRA 561CCF2C & 2025-10-17 09:31:12.271 $\pm$ 2 & 229 \\
        \hline
        SRA 561CE34E & 2025-10-17 10:54:42.913 $\pm$ 2 & 466 \\
        \hline
        SRA 561D3A4E & 2025-10-17 17:08:42.898 $\pm$ 2 & 693 \\
        \hline
        SRA 561D454E & 2025-10-17 17:55:42.997 $\pm$ 2 & 752 \\
        \hline
        SRA 561D504E & 2025-10-17 18:42:42.977 $\pm$ 2 & 900 \\
        \hline
        SRA 561D5C2C & 2025-10-17 19:31:16.095 $\pm$ 2 & 109 \\
        \hline
        SRA 561D674E & 2025-10-17 20:19:13.498 $\pm$ 2 & 676 \\
        \hline
        SRA 561D70CE & 2025-10-17 20:59:43.077 $\pm$ 2 & 375 \\
        \hline
        SRA 561D732C & 2025-10-17 21:10:51.472 $\pm$ 2 & 338 \\
        \hline
        SRA 561D7EAC & 2025-10-17 21:59:02.890 $\pm$ 2 & 109 \\
        \hline
        SRA 561D872C & 2025-10-17 22:34:04.516 $\pm$ 2 & 325 \\
        \hline
        SRA 561D892C & 2025-10-17 22:44:22.664 $\pm$ 2 & 277 \\
        \hline
        SRA 561DC82C & 2025-10-18 03:13:03.107 $\pm$ 2 & 172 \\
        \hline
        SRA 561DCB2C & 2025-10-18 03:24:54.877 $\pm$ 2 & 155 \\
        \hline
        SRA 561DDD4E & 2025-10-18 04:43:43.535 $\pm$ 2 & 665 \\
        \hline
        SRA 561DE12C & 2025-10-18 04:59:41.449 $\pm$ 2 & 18 \\
        \hline
        SRA 561DE84E & 2025-10-18 05:28:43.329 $\pm$ 2 & 506 \\
        \hline
        SRA 561DEC2C & 2025-10-18 05:45:55.120 $\pm$ 2 & 64 \\
        \hline
        SRA 561DF52C & 2025-10-18 06:24:47.197 $\pm$ 2 & 153 \\
        \hline
        SRA 561DFE4E & 2025-10-18 07:03:13.836 $\pm$ 2 & 565 \\
        \hline
        SRA 561E094E & 2025-10-18 07:50:43.799 $\pm$ 2 & 736 \\
        \hline
        SRA 561E144E & 2025-10-18 08:37:43.082 $\pm$ 2 & 450 \\
        \hline
        SRA 561E1F4E & 2025-10-18 09:25:13.394 $\pm$ 2 & 315 \\
        \hline \hline
    \end{tabular}
\end{table}

\begin{table}[]
    \centering
    \setcounter{table}{3}
    \caption{continued.} 
    \begin{tabular}{| c | c | c |}
        \hline
        SRA Filename & Start Time [UTC] $\pm$ Uncertainty [s] & Duration [s] \\
        \hline
        SRA 561E2A4E & 2025-10-18 10:12:13.621 $\pm$ 2 & 756 \\
        \hline
        SRA 561E2EAC & 2025-10-18 10:29:42.038 $\pm$ 2 & 47 \\
        \hline
        SRA 561E99AC & 2025-10-18 18:06:45.628 $\pm$ 2 & 584 \\
        \hline
        SRA 561EA32C & 2025-10-18 18:48:42.613 $\pm$ 2 & 289 \\
        \hline
        SRA 561EA6AC & 2025-10-18 19:02:30.615 $\pm$ 2 & 59 \\
        \hline
        SRA 561EB84E & 2025-10-18 20:18:43.266 $\pm$ 2 & 463 \\
        \hline
        SRA 561EC54E & 2025-10-18 21:11:13.207 $\pm$ 2 & 198 \\
        \hline
        SRA 561EC72C & 2025-10-18 21:19:24.632 $\pm$ 2 & 155 \\
        \hline
        SRA 5634FC8B & 2025-11-04 17:38:13.699 $\pm$ 2 & 512 \\
        \hline
        SRA 5634FEFC & 2025-11-04 17:49:52.511 $\pm$ 2 & 148 \\
        \hline
        SRA 5635073A & 2025-11-04 18:23:43.815 $\pm$ 2 & 651 \\
        \hline
        SRA 56350AFC & 2025-11-04 18:38:57.079 $\pm$ 2 & 284 \\
        \hline
        SRA 5635127D & 2025-11-04 19:12:21.467 $\pm$ 2 & 12 \\
        \hline
        SRA 563512FD & 2025-11-04 19:15:41.013 $\pm$ 2 & 156 \\
        \hline
        SRA 5635157D & 2025-11-04 19:24:37.734 $\pm$ 2 & 76 \\
        \hline
        SRA 56351D3A & 2025-11-04 19:56:44.961 $\pm$ 2 & 748 \\
        \hline
        SRA 563521FD & 2025-11-04 20:16:51.110 $\pm$ 2 & 71 \\
        \hline
        SRA 563528FD & 2025-11-04 20:47:22.364 $\pm$ 2 & 221 \\
        \hline
        SRA 56352A7D & 2025-11-04 20:54:12.520 $\pm$ 2 & 131 \\
        \hline
        SRA 56352BFD & 2025-11-04 20:59:32.067 $\pm$ 2 & 30 \\
        \hline
        SRA 563597FD & 2025-11-05 04:42:13.164 $\pm$ 2 & 79 \\
        \hline
        SRA 563B403A & 2025-11-09 11:40:14.866 $\pm$ 2 & 387 \\
        \hline
        SRA 563B427E & 2025-11-09 11:49:51.773 $\pm$ 2 & 509 \\
        \hline
        SRA 563BAD3A & 2025-11-09 19:25:45.272 $\pm$ 2 & 379 \\
        \hline
        SRA 563BB1FE & 2025-11-09 19:46:18.176 $\pm$ 2 & 74 \\
        \hline
        SRA 563BB7FE & 2025-11-09 20:12:59.068 $\pm$ 2 & 674 \\
        \hline
        SRA 563DAD36 & 2025-11-11 07:49:11.404 $\pm$ 2 & 900 \\
        \hline
        SRA 563F1F36 & *2025-11-12 10:08:54.000 $\pm$ 255 & 47 \\
        \hline
        SRA 563F20FF & *2025-11-12 10:16:31.000 $\pm$ 255 & 408 \\
        \hline
        SRA 5642557A & 2025-11-14 20:36:51.814 $\pm$ 2 & 540 \\
        \hline
        SRA 5642AC35 & *2025-11-15 02:47:17.000 $\pm$ 255 & 531 \\
        \hline
        SRA 5642B47B & *2025-11-15 03:22:35.000 $\pm$ 255 & 15 \\
        \hline
        SRA 56455035 & *2025-11-17 02:51:33.000 $\pm$ 255 & 501 \\
        \hline
        SRA 56469735 & *2025-11-18 02:06:45.000 $\pm$ 255 & 561 \\
        \hline
        SRA 5646F635 & *2025-11-18 08:52:05.000 $\pm$ 255 & 900 \\
        \hline
        SRA 56493BFE & 2025-11-20 02:14:05.518 $\pm$ 2 & 357 \\
        \hline
        SRA 564951FB & 2025-11-20 03:47:08.874 $\pm$ 2 & 207 \\
        \hline
        SRA 564984FB & 2025-11-20 07:25:30.188 $\pm$ 2 & 895 \\
        \hline
        SRA 564A83FB & 2025-11-21 01:32:43.713 $\pm$ 2 & 229 \\
        \hline
        SRA 564D5034 & 2025-11-23 04:30:11.333 $\pm$ 2 & 58 \\
        \hline
        SRA 565E4D7D & 2025-12-06 01:46:24.309 $\pm$ 2 & 158 \\
        \hline
        SRA 5662AAFB & 2025-12-09 09:15:13.265 $\pm$ 2 & 900 \\
        \hline
        SRA 5662C0FB & 2025-12-09 10:49:14.183 $\pm$ 2 & 900 \\
        \hline
        SRA 5662F1FB & 2025-12-09 14:16:33.670 $\pm$ 2 & 29 \\
        \hline
        SRA 5665D0FF & 2025-12-11 18:34:17.096 $\pm$ 2 & 900 \\
        \hline
        SRA 56665FFB & 2025-12-12 04:45:15.345 $\pm$ 2 & 410 \\
        \hline
        SRA 566669FF & 2025-12-12 05:26:46.582 $\pm$ 2 & 556 \\
        \hline
        SRA 566672FF & 2025-12-12 06:06:17.476 $\pm$ 2 & 147 \\
        \hline
        SRA 566675FB & 2025-12-12 06:16:39.696 $\pm$ 2 & 345 \\
        \hline \hline
    \end{tabular}
\end{table}

\begin{table}[]
    \centering
    \setcounter{table}{3}
    \caption{continued.} 
    \begin{tabular}{| c | c | c |}
        \hline
        SRA Filename & Start Time [UTC] $\pm$ Uncertainty [s] & Duration [s] \\
        \hline
        SRA 56667FFB & 2025-12-12 06:59:43.843 $\pm$ 2 & 357 \\
        \hline
        SRA 566689FB & 2025-12-12 07:42:52.170 $\pm$ 2 & 616 \\
        \hline
        SRA 56668DFB & 2025-12-12 07:58:36.381 $\pm$ 2 & 12 \\
        \hline
        SRA 566694FF & 2025-12-12 08:30:47.080 $\pm$ 2 & 313 \\
        \hline
        SRA 566696FB & 2025-12-12 08:39:53.551 $\pm$ 2 & 279 \\
        \hline
        SRA 56669EFF & 2025-12-12 09:11:47.589 $\pm$ 2 & 199 \\
        \hline
        SRA 5666A0FB & 2025-12-12 09:22:01.622 $\pm$ 2 & 186 \\
        \hline
        SRA 5666BFFF & 2025-12-12 11:34:48.700 $\pm$ 2 & 900 \\
        \hline
        SRA 566EBEAB & *2025-12-18 13:05:47.000 $\pm$ 255 & 379 \\
        \hline
        SRA 566EC1B5 & *2025-12-18 13:18:45.000 $\pm$ 255 & 207 \\
        \hline
        SRA 566EC9CB & 2025-12-18 13:53:16.000 $\pm$ 2 & 377 \\
        \hline
        SRA 566EEA24 & 2025-12-18 16:11:17.000 $\pm$ 2 & 593 \\
        \hline
        SRA 566EED35 & 2025-12-18 16:24:22.000 $\pm$ 2 & 342 \\
        \hline
        SRA 566EF654 & 2025-12-18 17:03:17.000 $\pm$ 2 & 75 \\
        \hline
        SRA 566EF75E & 2025-12-18 17:07:43.000 $\pm$ 2 & 200 \\
        \hline
        SRA 566EFFF0 & 2025-12-18 17:44:17.000 $\pm$ 2 & 605 \\
        \hline
        SRA 566F030C & 2025-12-18 17:57:33.000 $\pm$ 2 & 40 \\
        \hline
        SRA 566F03F5 & 2025-12-18 18:01:26.000 $\pm$ 2 & 187 \\
        \hline
        SRA 566F0C01 & 2025-12-18 18:35:46.000 $\pm$ 2 & 219 \\
        \hline
        SRA 566F1581 & 2025-12-18 19:16:17.050 $\pm$ 2 & 375 \\
        \hline
        SRA 56701AC9 & 2025-12-19 13:51:06.000 $\pm$ 2 & 168 \\
        \hline
        SRA 56701E12 & 2025-12-19 14:05:06.000 $\pm$ 2 & 16 \\
        \hline
        SRA 56701EE0 & 2025-12-19 14:08:33.000 $\pm$ 2 & 149 \\
        \hline
        SRA 5670263B & 2025-12-19 14:39:56.000 $\pm$ 2 & 239 \\
        \hline
        SRA 56705319 & 2025-12-19 17:51:21.020 $\pm$ 2 & 15 \\
        \hline \hline
    \end{tabular}
    \label{tab: SRA Table}
\end{table}

\end{document}